\documentclass[intlimits,twoside,a4paper]{article}

\usepackage[utf8]{inputenc}
\usepackage{color,soul}
\usepackage[eqsecnum]{cmpj3}

\issue{2026}{29}{4}{43506}
\doinumber{10.5488/CMP.29.43506}

\title[On the theory of relaxation processes in low-temperature gases interacting with radiation (photons)]%
{On the theory of relaxation processes in low-temperature gases interacting with radiation (photons)%
	}
\author[M. S.~Bulakhov,	A.~S.~Peletminskii,	P.~P.~Kostrobij, I.~A.~Ryzha, Yu.~V.~Slyusarenko]{M.~S.~Bulakhov\orcid{0000-0002-8409-5558}\refaddr{label1},
	A.~S.~Peletminskii\orcid{0000-0001-6352-4838}\refaddr{label1},
	P.~P.~Kostrobij\orcid{0000-0002-4428-1647}\refaddr{label2},
	I.~A.~Ryzha\orcid{0000-0001-6647-0521}\refaddr{label2},
	Yu.~V.~Slyusarenko\orcid{0000-0001-5298-0731}\refaddr{label1,label2,label3}\thanks{Corresponding author: \email{slusarenko@kipt.kharkov.ua}.}
}
\addresses{
	\addr{label1} Akhiezer Institute for Theoretical Physics, NSC Kharkiv Institute of Physics and Technology, 1 Akademichna Str., 61108 Kharkiv, Ukraine
	\addr{label2} Lviv Polytechnic National University, 12 S. Bandera Str., 79013 Lviv, Ukraine
	\addr{label3} V.~N.~Karazin National University of Kharkiv, 4 Svobody Sq., 61022 Kharkiv  Ukraine
}


\date{Received 1 October 2026; revised 22 November 2026; accepted 29 November 2026; published 30 December 2026}

\begin{document}
	
	\maketitle
	
	\begin{abstract}
		A coupled system of kinetic equations for hydrogen-like excited atoms of a quantum gas and photons interacting with them is derived.
		For the derivation, we employ the method of reduced description of irreversible processes pioneered by M.~M.~Bogoliubov and S.~V.~Peletminskii.
		For clarity and convenience of physical analysis, the obtained system of equations is reduced to a coupled system of evolution equations for a spatially homogeneous and isotropic medium formed by hydrogen-like atoms interacting with radiation --- photons.
		An expression is obtained for the relaxation time of the photonic subsystem, which is related to the processes of photon absorption and reemission by the gas atoms.
		Considerations regarding the influence of photon-atom scattering and atom-atom scattering on the system's relaxation times are presented.
		Directions for studying the dispersion laws of elementary excitations that may exist in the system under consideration are discussed.

	\printkeywords 
		%
	\end{abstract}

	\section*{Introduction}
	
	Interest in studying the influence of photons on thermodynamic and relaxation processes in low-temperature (quantum) gases stems from various aspects and has, in essence, never waned.
	However, the resurgence of this interest is --- perhaps surprisingly --- linked to the phenomenon of Bose--Einstein condensation (BEC).
	Indeed, the BEC phenomenon was first realized in alkali metal vapors \cite{1,2,3}.
	Almost immediately, the question arose as to whether this phenomenon could be realized in photon systems, given that photons are also bosons.
	Yet, photons are very special bosons because they have no mass in a vacuum.
	However, the influence of a medium can lead to a significant change in the dispersion law of photons in the medium, being responsible for the appearance of the so-called ``cut-off frequency'' in it.
	In turn, the cut-off frequency forms the effective mass of the photon \cite{4,5}.
	Here we should emphasise right away that we are talking about the effective mass of the photon, since in the medium the photon should already be considered, rather, as a quasiparticle, something similar to a polariton \cite{6,7}.

	It is precisely this phenomenon of acquiring an effective mass in matter that is associated with the possibility of realizing in the medium such an exotic phenomenon (from a usual perspective) as Bose--Einstein condensation of photons, see \cite{4,5,6,7,8}.
	We emphasise once again that in a ``pure'' gas of photons (i.e., without a medium), such a phenomenon is entirely impossible due to the absence of photon mass and the impossibility of thermalizing the gas of photons, since the cross sections for photon-photon scattering are extremely small \cite{9,10}.
	As we can see, the mentioned obstacles to BEC are overcome precisely through the acquisition of an effective mass by the photon, while thermalization of photons occurs due to the thermalization of the medium, with which equilibrium is established following a temperature change.
	
	Let us consider another aspect of the mutual influence between the photonic component and the atoms of a low-temperature gas.
	This aspect relates to the magnetic properties of the medium --- a quantum gas in equilibrium with radiation.
	It turns out that the presence of the photonic component can significantly affect the magnetic properties of such a medium \cite{11}.
	Under certain conditions, the influence of photons on the system can lead to either an increase or a decrease in the system's magnetization.
	Moreover, a priori, such an influence is not obvious, as the photon is generally considered to have no magnetic moment.
	Here, it is worth emphasizing that one can speak with certainty about the absence of a magnetic moment only for a photon in a vacuum, where, as noted, it also has no mass.
	Under what conditions a photon can acquire a magnetic moment, and whether this can occur in a medium, remains an open question at the moment \cite{12,13,14}.
	As in the two previous aspects (consequences) of the mutual influence of photonic and atomic components, in this case, the existence of an effective mass of photons (or the acquisition of a cut-off frequency in the dispersion law) in a medium should also play an important role.

	Finally, let us recall the most exotic example, in our view, of the mutual influence between an ultracold gas and the photons within it.
	We are referring to the so-called photonic molecules.
	Again, the formation of such molecules is impossible in a vacuum due to the extremely weak interaction between photons and the absence of an attractive force between them.
	However, the formation of two- and three-photon molecules in ultracold gases has been experimentally demonstrated \cite{15}.
	The presence of such a wide range of exotic phenomena in quantum gases, associated with the interaction between atoms and radiation, naturally stimulates research into the features of relaxation processes in these systems.
	First and foremost, this applies to the features of evolutionary processes driven by the influence of the aforementioned atom-photon interaction on the system.
	
	Thus, the task of constructing a kinetic theory for such systems --- i.e., formulating a coupled set of kinetic equations for all possible system components, including radiation (photons) --- comes to the forefront.
	Such a theory must be microscopic, i.e., built from first principles of quantum statistics, and account for the possible effect of an external electromagnetic field on the system.
	A significant part of the problems associated with constructing a kinetic theory has  been solved previously with the participation of one of the present authors within an approach developed based on formulations of the second quantization method in the presence of bound states of particles \cite{17}.
	It is assumed that the bound state (a hydrogen-like alkali metal atom) is formed by two charged fermions of different species: a valence electron and an ion core.
	The derivation of the kinetic equations was based on the method of reduced description of relaxation processes \cite{18-1,18}.
	In \cite{6}, within the framework of the developed approach and using first-order perturbation theory for weak interaction, a system of kinetic equations was obtained for the Wigner distribution functions of free fermions of both species and their bound states --- hydrogen-like atoms. 
	The kinetic equations were used to study the spectra of elementary excitations in the system under investigation (essentially a quantum plasma).
	For this purpose, the equations were linearized around a spatially homogeneous equilibrium state characterized by the system components being far from degeneracy.
	It was demonstrated that the conditions of the low-temperature approximation, gas non-degeneracy, and the weak-interaction approximation are realistic and can be satisfied across a wide range of temperatures and densities of the system under study.
	A dispersion equation was obtained to determine wave frequencies and damping coefficients in a dilute weakly ionized gas of hydrogen atoms near the described equilibrium state.
	In the two-level atom approximation, it was shown that the system under study supports longitudinal matter-polarization waves and transverse waves exhibiting behaviour characteristic of plasmon polaritons.
	Expressions were obtained for the dependences of frequencies and Landau damping coefficients on the wave vector for all identified oscillation branches. 
	Numerical estimates of the characteristics of elementary excitations in the system were presented, using the example of a dilute weakly ionized gas of $^{23}$Na atoms.
	
	In \cite{19}, a microscopic approach was proposed for constructing a kinetic theory of low-temperature hydrogen-like gases in an external electromagnetic field.
	This approach was also based on the formulation of the second quantisation method in the presence of bound states of particles \cite{17}.
	It was assumed that a bound state (e.g., a hydrogen-like alkali metal atom) is formed by two charged fermions of different species: a valence electron and an ion core.
	A reduced description of relaxation processes \cite{18-1, 18} served as the basis for formulating the kinetic equations.
	Within this theoretical framework, a system of kinetic equations was derived for the Wigner distribution functions of free fermions of both species and their bound states (hydrogen-like atoms), accounting for the external and self-consistent (mean) fields acting on the system.
	The resulting equations of motion for the Wigner distribution functions provided a basis for analyzing non-equilibrium effects and phenomena associated with the influence of an external electromagnetic field on low-temperature alkali metal gases.
	
	However, neither \cite{6} nor \cite{19} considered the possible presence of photons in the system, thereby disregarding the influence of radiation on kinetic processes in these systems.
	In the cited works, this approximation was justified by the need to simplify calculations, which were already complex and cumbersome even without accounting for photons.
	
	The task of describing the mutual influence of atoms and photons on the system's kinetics is the central focus of this article.
	Let us immediately note that both the gas of cold hydrogen-like bosonic atoms (one of the system's components) and the gas of photons are assumed to be above their respective degeneracy temperatures. This implies that there is no Bose--Einstein condensate fraction in either component of the system.

	\section{General principles of the reduced description method for gases and gaseous systems with weak interaction between structural units}\label{Sec1}
	
	In this work, the necessary microscopic approach to constructing the kinetic theory of weakly excited gases is also proposed to be built upon the method of reduced description of relaxation processes in many-particle systems.
	The method of reduced description for non-equilibrium processes in classical (non-quantum) many-particle systems was proposed by M.~M.~Bogoliubov \cite{20}.
	S.~V.~Peletminskii generalised this method to the case of the quantum kinetic theory of systems of many identical particles, see \cite{18}.
	In addition to the examples mentioned above, this method has proven its effectiveness in describing irreversible processes in systems with spontaneously broken symmetry (solids, magnets, superfluid and superconducting systems).
	The method has shown promise in describing the specific features of relaxation processes in systems with long-range non-equilibrium fluctuations \cite{21}, systems of neutrons interacting with hydrodynamic media \cite{22}, and even prototypes of active media \cite{23, 24}.
	Here, we demonstrate its effectiveness in deriving kinetic equations for a system of quantum gases and photons interacting with them.
	It is worth noting that the kinetic theory of photons interacting with a medium within the framework of the reduced description method was already constructed in \cite{18}.
	However, the medium was treated there as an abstraction and was assumed to be in equilibrium; in essence, the problem solved was that of the influence of an equilibrium medium on neutron kinetics.
	
	To introduce the principles of the reduced description method, one could refer to earlier works, for instance, \cite{18} in the case of quantum systems.
	However, for the sake of a consistent and integral presentation of the content of this work, and to facilitate the understanding of its results, we consider it necessary to briefly outline these principles in this section, closely following \cite{18}.
	
	The method of reduced description is effective when the Hamiltonian of the system can be split into two terms, ${{\mathcal{\hat{H}}}_{0}}$ and $\mathcal{\hat{V}}$, where ${{\mathcal{\hat{H}}}_{0}}$ includes the principal interactions, while $\mathcal{\hat{V}}$ describes relatively weak interactions and may --- generally speaking, and under certain conditions --- include interactions with external fields \cite{18}.
	
	The approaches of the reduced description method formulated in \cite{18} are based on the hypothesis that, when considering the evolution of a system with a ``truncated'' or incomplete Hamiltonian ${{\mathcal{\hat{H}}}_{0}}$ (as already noted, this Hamiltonian includes the main interactions), after a certain characteristic time its statistical operator $\rho \left( t \right)$ acquires some universal form for sufficiently large times $t\gg {{\tau }_{0}}$ (where  ${\tau }_{0}$ is the so-called randomization time).
	In this case, the universal expression for the statistical operator is characterised by a set of operators ${{\hat{\gamma }}_{a}}$ determined by the structure of the Hamiltonian ${{\mathcal{\hat{H}}}_{0}}$ and its symmetry properties \cite{18}. This latter statement can be expressed by the relation:
	\begin{equation}\label{eq1}
		{{\re}^{-\ri{{{\mathcal{\hat{H}}}}_{0}}t}}\rho {{\re}^{\ri{{{\mathcal{\hat{H}}}}_{0}}t}}\underset{t\to \infty }{\mathop{\to }}\,{{\rho }^{(0)}}\left( {{\re}^{\ri at}}\operatorname{Sp}\rho {{{\hat{\gamma }}}_{a}} \right),
	\end{equation}
	where $\rho$ is the initial value of the system's statistical operator, and the statistical operator ${{\rho }^{(0)}}$ is defined by the formula:
	\begin{equation}\label{eq2}
		{\rho ^{(0)}}\left( \gamma  \right) = \exp \left\{ {\Omega \left( \gamma  \right) - {{\hat \gamma }_a}{Y_a}\left( \gamma  \right)} \right\},
	\end{equation}
	in which the thermodynamic potential $\Omega \left( \gamma  \right)$ and the thermodynamic forces ${Y_a}\left( \gamma  \right)$ are determined from the equations
	\begin{equation}\label{eq3}
		\operatorname{Sp} {\rho ^{(0)}} = 1,	\quad \operatorname{Sp} {\rho ^{(0)}}{\hat \gamma _a} = {\gamma _a}.
	\end{equation}
	Quantities ${\gamma _a}$, whose operators appear in \eqref{eq1}--\eqref{eq3}, serve as the parameters of the reduced description of the system; the equations of motion for them represent the system's evolution equations for times $t \gg {\tau _0}$.
	These equations are to be derived from the Liouville equation for the statistical operator.
	The index `$a$' labels the entire set of reduced-description parameters ${\gamma _a}$.
	The operators ${\hat \gamma _a}$ depend on the symmetry properties of the Hamiltonian ${\mathcal{\hat H}_0}$; this is reflected in \eqref{eq1}, which includes the matrix $\left\| a \right\|$, determined by the structure and symmetry of the Hamiltonian ${\mathcal{\hat H}_0}$:
	\begin{equation}\label{eq4}
		\left[ {{{\mathcal{\hat H}}_0},{{\hat \gamma }_a}} \right] = {a_{ab}}{\hat \gamma _b}.
	\end{equation}
	In formulas \eqref{eq2}, \eqref{eq4}, summation over the repeated indices $a$, $b$ is implied.
	Note that determining the set of operators ${\hat \gamma _a}$ for a given Hamiltonian ${\mathcal{\hat H}_0}$ can be a rather complex task.
	In general formulations of the reduced description method, this problem is assumed to be solved, and the primary focus is placed on the procedure for deriving the evolution equations for these reduced description parameters.
	
	In \cite{18}, it is shown that for quantum gases with the Hamiltonian
	\begin{equation}\label{eq5}
		\mathcal{\hat H} = {\mathcal{\hat H}_0} + \mathcal{\hat V},
	\end{equation}
	where the operators ${\mathcal{\hat H}_0}$ and $\hat V$ are defined by the expressions:
	\begin{equation}\label{eq6}
		{\mathcal{\hat H}_0} = \sum\limits_i {{\varepsilon _i}\hat a_i^ + {{\hat a}_i}}, \quad \mathcal{\hat V} = \frac{1}{{4V}}\sum\limits_{{i_1}{i_2}{i_3}{i_4}} {\Phi \left( {{i_1}{i_2};{i_3}{i_4}} \right)\hat a_{{i_1}}^ + \hat a_{{i_2}}^ + {{\hat a}_{{i_3}}}{{\hat a}_{{i_4}}}},
	\end{equation}
	the reduced description parameters ${\gamma_a}$ mentioned above can be chosen as the single-particle density matrix ${f_{i,i'}}$, corresponding to the operators:
	\begin{equation}\label{eq7}
		{\hat f_{i,i'}} = \hat a_{i'}^ + {\hat a_i},
	\end{equation}
	where $\hat a_i^ + $, ${\hat a_i}$ are the particle creation and annihilation operators, respectively, and the index $i$ labels the set of quantum numbers characterizing the particle state (e.g., momentum ${ \mathbf{p}}$, spin projection $s$).
	The quantity ${\varepsilon _i}$ in \eqref{eq6} is the energy of a free particle (or quasiparticle), $\Phi \left( {{i_1}{i_2};{i_3}{i_4}} \right)$ characterizes the interaction between the structural units of the system, and the symbol $V$ in the denominator of the second formula in~\eqref{eq6} denotes the volume of the system.
	
	For the single-particle density matrix ${f_{i,i'}}$ as a reduced description parameter, the evolution equation was derived in \cite{18} to the second order of perturbation theory with respect to the weak interaction $\mathcal{\hat V}$ [see \eqref{eq5}, \eqref{eq6}]:
	\begin{equation}\label{eq8}
		\frac{\partial}{\partial t}{ f_{i,i'}} = \mathcal{L}_{i,i'}^{(0)}(f) + L_{i,i'}^{(1)}(f) + L_{i,i'}^{(2)}(f),
	\end{equation}
	\begin{equation*}
		\mathcal{L}_{i,i'}^{(0)}(f) = \ri \operatorname{Sp} {\rho ^{(0)}}(f)\left[ {{{\mathcal{\hat H}}_0},\hat a_{i'}^ + {{\hat a}_i}} \right], \quad	L_{i,i'}^{(1)}(f) = \ri \operatorname{Sp} {\rho ^{(0)}}(f)\left[ {\mathcal{\hat V},\hat a_{i'}^ + {{\hat a}_i}} \right],
	\end{equation*}
	\begin{equation*}
		L_{i,i'}^{(2)}(f) =  - \int\limits_{ - \infty }^0 {\rd\tau } {\re^{\eta \tau }} \operatorname{Sp} {\rho ^{(0)}}(f)\left[ {\mathcal{\hat V}\left( \tau  \right),\left[ {\mathcal{\hat V},\hat a_{i'}^ + {{\hat a}_i}} \right] + \ri\sum\limits_{{i_1}{{i}_1'}} {\hat a_{i_{1}'}^ + {{\hat a}_{{i_1}}}} \frac{{\partial L_{i,i'}^{(1)}\left( f  \right)}}{{\partial {f_{{i_1},{{i}_1'}}}}}} \right], \quad \eta \to +0,
	\end{equation*}
	\begin{equation*}
		\mathcal{\hat V}\left( \tau  \right) \equiv {\re^{\ri{{\mathcal{\hat H}}_0}\tau }}\hat V{\re^{ - \ri{{\mathcal{\hat H}}_0}\tau }},
	\end{equation*}
	where the statistical operator $\rho ^{(0)}(f)$ [see also \eqref{eq1}, \eqref{eq2}] is given by the expression:
	\begin{equation}\label{eq9}
		\rho ^{(0)}(f) = \exp \left\{ {\Omega (f) - \sum\limits_{i i'} {{Y_{i,i'}}(f)\hat a_{i'}^ + {{\hat a}_i}} } \right\},
	\end{equation}
	in which $\Omega (f)$ and ${Y_{i,i'}}(f)$, as functionals of the one-particle density matrix, must be determined from the equations in accordance with \eqref{eq3}:
	\begin{equation}\label{eq10}
		\operatorname{Sp} \rho ^{(0)}(f) = 1, \quad \operatorname{Sp} {\rho ^{(0)}}(f)\hat a_{i'}^ + {\hat a_i} = {f_{i,i'}}.
	\end{equation}
	After calculating the commutators and traces in \eqref{eq8}, taking into account formulas \eqref{eq5}--\eqref{eq10}, these equations can be reduced to a closed form \cite{18}:
	\begin{equation}\label{eq11}
		\frac{{\partial f}}{{\partial t}} + \ri\left[ {\varepsilon ,f} \right] = L^{\left( 2\right) }(f),
	\end{equation}
	where the matrix ${\varepsilon _{i,i'}}$ is defined by the formula:
	\begin{equation}\label{eq12}
		{\varepsilon _{i,i'}} = {\varepsilon _i}{\delta _{i i'}} + \frac{1}{V}\sum\limits_{{i_1}{{i}_1'}} {\Phi \left( {i{i_1};{{i}_1'}i'} \right)} {f_{{{i}_1'},{i_1}}},
	\end{equation}
	and the collision integral $L(f)$ for bosons is given by the expression:
	\begin{align}
		{L_{i,i'}^{\left( 2\right) }}(f) = \sum\limits_{{i_1}{i_2}{i_3}{i_4}} {\sum\limits_{{i}_1' {{i}_2'} {{i}_3'} {{i}_4'} } {\Phi \left( {{i_1}{i_2};{i_3}{i_4}} \right)\Phi \left( {{i}_1' {{i}_2'} ;{i}_3' {i}_4' } \right)} } {\delta _ - }\left( {{\varepsilon _{{i}_1' }} + {\varepsilon _{{i}_2' }} - {\varepsilon _{{i}_3' }} - {\varepsilon _{{i}_4' }}} \right)  \nonumber\\
		\times \left\{ {{f_{{i}_4' ,{i_2}}}{f_{{{i}_3'} ,{i_1}}}\left( {{\delta _{{i_3} {i}_1' }} + {f_{{i_3},{i}_1' }}} \right)\left( {{\delta _{i {i}_2' }} + {f_{i,{i}_2' }}} \right) - {f_{{i_3},{i}_1' }}{f_{i,{i}_2' }}\left( {{\delta _{{i_1} {i}_3' }} + {f_{{i}_3' ,{i}_1' }}} \right)\left( {{\delta _{{i}_4'  {i_2}}} + {f_{{i}_4' ,{i_2}}}} \right)} \right\}{\delta _{{i_4} i'}} + \mathrm{h.c.},\label{eq13}
	\end{align}
	where 
	\begin{equation}\label{eq14}
		{\delta _ - }\left( x \right) \equiv \frac{1}{\piup }\mathop {\lim }\limits_{\eta  \to 0} \int\limits_{ - \infty }^0 {\rd\tau {\re^{\ri\tau x + \eta \tau }}}.
	\end{equation}
	For the case of fermions, the plus sign inside the parentheses in the bottom line of expression \eqref{eq13} must be replaced by a minus sign.
	It should also be noted that the left-hand side of equation \eqref{eq11} includes the quantity ${\varepsilon _{i,i'}}$ [see \eqref{eq12}], which contains corrections to the free particle energy associated with the interaction and the single-particle density matrix ${f_{i,i'}}$ (distribution function).
	Thus, the quantity ${\varepsilon _{i,i'}}$ accounts for mean-field effects.
	Therefore, equation \eqref{eq11}, taking into account the self-consistent field \eqref{eq12} and the collision integral \eqref{eq13}, \eqref{eq14}, is, in fact, the kinetic equation of the system, characterized by the Hamiltonians \eqref{eq5}, \eqref{eq6}.
	 
	To illustrate this clearly, in equations \eqref{eq11}--\eqref{eq13} it is worth switching to the momentum representation, as was done in \cite{18}; that is, quantities characterized by sets of indices $i$ should be considered as a set of momenta ${ \mathbf{p}}$ with the corresponding numbering.
	In this case, instead of the single-particle density matrix ${f_{{ \mathbf{p}},{ \mathbf{p'}}}} \equiv \operatorname {Sp} {\rho ^{(0)}}(f)\hat a_{{ \mathbf{p'}}}^ + {\hat a_{ \mathbf{p}}}$ [see \eqref{eq7}, \eqref{eq10}], it is convenient to introduce the Wigner distribution function $f\left( {{ \mathbf{x}},{ \mathbf{p}}} \right)$:
	\begin{equation}\label{eq15}
		f\left( {{ \mathbf{x}},{ \mathbf{p}}} \right) \equiv \sum\limits_{ \mathbf{k}} {{\re^{ - \ri{ \mathbf{kx}}}}} {f_{{ \mathbf{p}} - \frac{{ \mathbf{k}}}{2},{ \mathbf{p}} + \frac{{ \mathbf{k}}}{2}}} = \frac{\mathcal{V}}{{{{\left( {2\piup } \right)}^3}}}\int {{\rd^3}k} {\re^{ - \ri{ \mathbf{kx}}}}{f_{{ \mathbf{p}} - \frac{{ \mathbf{k}}}{2},{ \mathbf{p}} + \frac{{ \mathbf{k}}}{2}}}.
	\end{equation}
	It should be noted that in the spatially homogeneous case, the quantity ${f_{{ \mathbf{p}} - \frac{{ \mathbf{k}}}{2},{ \mathbf{p}} + \frac{{ \mathbf{k}}}{2}}}$ takes the form ${f_{ \mathbf{p}}}{\delta _{{ \mathbf{k}},0}}$. 
	Thus, ${f_{{ \mathbf{p}} - \frac{{ \mathbf{k}}}{2},{ \mathbf{p}} + \frac{{ \mathbf{k}}}{2}}}$ should have a sharp maximum at ${ \mathbf{k}} = 0$.
	Based on equations \eqref{eq11}--\eqref{eq14}, within perturbation theory in small spatial gradients, we arrive at the following evolution kinetic equation for the Wigner distribution function \cite{18}:
	\begin{equation}\label{eq16}
		\frac{{\partial f\left( {{ \mathbf{x}},{ \mathbf{p}}} \right)}}{{\partial t}} + \frac{{\partial \varepsilon \left( {{ \mathbf{x}},{ \mathbf{p}}} \right)}}{{\partial { \mathbf{p}}}}\frac{{\partial f\left( {{ \mathbf{x}},{ \mathbf{p}}} \right)}}{{\partial { \mathbf{x}}}} - \frac{{\partial \varepsilon \left( {{ \mathbf{x}},{ \mathbf{p}}} \right)}}{{\partial { \mathbf{x}}}}\frac{{\partial f\left( {{ \mathbf{x}},{ \mathbf{p}}} \right)}}{{\partial { \mathbf{p}}}} = L\left( {{ \mathbf{p}};f} \right),
	\end{equation}
	where the particle (or quasiparticle) energy $\varepsilon \left( {{ \mathbf{x}},{ \mathbf{p}}} \right)$ and the collision integral $L\left( {{ \mathbf{p}};f} \right)$ are defined by the expressions:
	\begin{align}
		&\varepsilon \left(  \mathbf{x}, \mathbf{p} \right) \equiv \sum\limits_{ \mathbf{k}} {{\re^{ - \ri{ \mathbf{kx}}}}} {\varepsilon _{{ \mathbf{p}} - \frac{{ \mathbf{k}}}{2},{ \mathbf{p}} + \frac{{ \mathbf{k}}}{2}}} = \frac{\mathcal{V}}{{{{\left( {2\piup } \right)}^3}}}\int {{\rd^3}k} {\re^{ - \ri{ \mathbf{kx}}}}{\varepsilon _{{ \mathbf{p}} - \frac{{ \mathbf{k}}}{2},{ \mathbf{p}} + \frac{{ \mathbf{k}}}{2}}}, \nonumber\\
	&	L\left( {{ \mathbf{p}};f} \right) \equiv \frac{\piup }{{{\mathcal{V}^2}}}\sum\limits_{{{ \mathbf{p}}_1}{{ \mathbf{p}}_2}{{ \mathbf{p}}_3}{{ \mathbf{p}}_4}} {{{\left| {\Phi \left( {{{ \mathbf{p}}_1}{{ \mathbf{p}}_2};{{ \mathbf{p}}_3}{{ \mathbf{p}}_4}} \right)} \right|}^2}} \delta \left( {\varepsilon \left( {{{ \mathbf{p}}_1}} \right) + \varepsilon \left( {{{ \mathbf{p}}_2}} \right) - \varepsilon \left( {{{ \mathbf{p}}_3}} \right) - \varepsilon \left( {{{ \mathbf{p}}_4}} \right)} \right)  \nonumber\\
	&	\times {\delta _{{{ \mathbf{p}}_4},{ \mathbf{p}}}}\left\{ {f\left( {{{ \mathbf{p}}_1}} \right)f\left( {{{ \mathbf{p}}_2}} \right)\left[ {1 + f\left( {{{ \mathbf{p}}_3}} \right)} \right]\left[ {1 + f\left( {{{ \mathbf{p}}_4}} \right)} \right] - f\left( {{{ \mathbf{p}}_3}} \right)f\left( {{{ \mathbf{p}}_4}} \right)\left[ {1 + f\left( {{{ \mathbf{p}}_1}} \right)} \right]\left[ {1 + f\left( {{{ \mathbf{p}}_2}} \right)} \right]} \right\},\label{eq17}
	\end{align}
	in which $\varepsilon \left(  \mathbf{p} \right)$ is the energy of a free particle (or quasiparticle).
	Note that a similar expression for the collision integral in \eqref{eq17} is also valid for fermions, provided the plus sign in the square brackets in \eqref{eq17} is replaced by a minus sign.
	The quantity $\Phi \left( {{{\mathbf{p}}_1}{{\mathbf{p}}_2};{{\mathbf{p}}_3}{{\mathbf{p}}_4}} \right)$ in \eqref{eq17} is the potential energy of pair interaction between particles in the momentum representation.
	It is evident that the kinematic part of equation \eqref{eq16} has the same form as the kinematic part of the classical kinetic equation if the energy $\varepsilon \left( {{\mathbf{x}},{\mathbf{p}}} \right)$ is interpreted as the particle Hamiltonian   $\varepsilon \left( { \mathbf{p}} \right)$.
	The collision integral in \eqref{eq17}, however, differs significantly from that in the classical case, as it reflects the influence of the statistics governing the particles.
	
	In the following sections, the procedure outlined above is applied to construct a kinetic theory of quantum gases composed of hydrogen-like atoms interacting with radiation (photons).
	As previously noted, constructing such a kinetic theory requires first specifying the explicit form of the Hamiltonian for the system that we intend to describe.

	\section{Hamiltonian of a low-temperature gas of hydrogen-like atoms interacting with radiation (photons)}
	
	Note that when discussing quantum gases of hydrogen-like atoms in the presence of photons, whether an external electromagnetic field is present or not, one is essentially dealing with a quantum plasma.
	Indeed, such a system is multicomponent, since as structural units it contains two subsystems of oppositely charged fermions --- electrons and ion cores --- as well as their bound states, namely, neutral hydrogen-like atoms, which can nonetheless be in excited states.
	Photons can be considered a distinct component of the system \cite{17}.
	As for photons, their existence in the system is ``justified'' either by the infinite size of the system or by special mirrors around it somewhere at distant boundaries.
	These mirrors, whose influence on the processes is negligible, should prevent photons from leaving the system.
	Thus, the number of photons in the system will depend only on the relaxation processes occurring within it.
	
	The problem of constructing the Hamiltonian for a weakly ionized plasma in an external electromagnetic field has, in fact, already been solved \cite{17}.
	As previously mentioned, these Hamiltonians were used in \cite{6}  to construct a kinetic theory of weakly ionized, dilute gases of hydrogen atoms from first principles of quantum statistics, without accounting for an external electromagnetic field.
	It was explained therein that the developed second quantization method is most appropriately applied at low temperatures.
	The reason for this is that the formulation of reference~\cite{17} is valid when the average kinetic energy of the system's particles is small compared to the energies of bound states (atoms).
	In systems near equilibrium, this condition is ensured precisely by low temperatures.
	In reference~\cite{19}, the results obtained in~\cite{17} were used  to develop a microscopic approach for constructing a kinetic theory of low-temperature hydrogen-like gases in an external electromagnetic field.
	We emphasize once again that in \cite{6, 19}, the presence of a photonic component in the system was not taken into account --- primarily to simplify calculations and facilitate the understanding of the obtained results.
	We also note that the importance of considering the influence of photons on the behaviour of the systems described in \cite{6, 19} was not disputed.
	
	It is worth noting that the formulation of the second quantization method proposed in \cite{17} was successfully applied in \cite{25} to describe the states of low-temperature gases consisting of two different species of Fermi atoms in thermodynamic equilibrium with a gas of heteronuclear molecules formed by these fermions.
	The circumstances listed above enable the Hamiltonians of \cite{17} to be used as well for addressing the problems posed in the present work.
	
	Once again, to simplify calculations and facilitate the interpretation of the results when solving the outlined problems of this work, we employ certain simplifying assumptions.
	Namely, among the large number of constituent terms of the general total Hamiltonian, we isolate only those describing the interactions of quantum-gas atoms with each other and with photons, neglecting the other terms.
	This approach ``finds justification'' in the descriptions of various aspects of the low-temperature gas kinetics in \cite{6, 19}, where, as previously noted, the presence of photons was not taken into account.
	Here, on the contrary, we propose to account only for the effects associated with atoms and photons, neglecting the presence of charged free fermions (those not incorporated into bound states) or an external electromagnetic field.
	For this reason, in view of the above, we do not present here the expressions for the general total Hamiltonian of the system; instead, we refer the reader to \cite{6, 19}, where all Hamiltonian components are given in detail and justified.
	Although the Hamiltonians of the system were originally formulated in \cite{17}, as already noted above, for the problems of this study, we use their expressions from the works \cite{6, 19}.
	
	We recall that when constructing the creation and annihilation operators of bound states (hydrogen-like atoms --- bosons) with mass $M = {m_1} + {m_2}$ in \cite{17}, it is assumed that they are formed by oppositely charged fermions with charge $ - e$ and mass ${m_1}$ (an electron) and charge $e$ and mass ${m_2}$ (an ion core).
	Note that to simplify the derivations in \cite{17}, the presence of spin variables as individual quantum characteristics of the particles composing the subsystems was not taken into account.
	We do not account for the spin variables in this paper for the same reason.
	
	The creation $\hat \eta _\alpha ^ + \left( {\mathbf{p}} \right)$ and annihilation  ${\hat \eta _\alpha }\left( {\mathbf{p}} \right)$ operators in the momentum representation (${\mathbf{p}}$ is the momentum of the bound state) satisfy the standard bosonic commutation relations:
	\begin{equation}\label{eq18}
		\left[ {{{\hat \eta }_\alpha }\left( {\mathbf{p}} \right),\hat \eta _\beta ^ {+} \left( {{\mathbf{p'}}} \right)} \right] \equiv {\hat \eta _\alpha }\left( {\mathbf{p}} \right)\hat \eta _\beta ^ {+} \left( {{\mathbf{p'}}} \right) - \hat \eta _\beta ^ {+} \left( {{\mathbf{p'}}} \right){\hat \eta _\alpha }\left( {\mathbf{p}} \right) = \Delta \left( {{\mathbf{p}} - {\mathbf{p'}}} \right){\delta _{\alpha \beta }},
	\end{equation}
	where the index `$\alpha $' (or `$\beta $') denotes the set of quantum numbers characterizing the quantum-mechanical state of a hydrogen-like atom.
	The quantity ${\delta _{\alpha \beta }}$ is the Kronecker symbol.
	The quantity $\Delta \left( {{\mathbf{p}} - {\mathbf{p'}}} \right)$ is also a Kronecker symbol; it is more convenient to introduce it as a separate symbol for momentum variables, given the large number of particle momenta appearing as terms in its argument --- a point that will become clearer below.
	
	For photons with the dispersion law $\omega \left( {\mathbf{k}} \right)$ ($\omega $ is the frequency, ${\mathbf{k}}$ is the wave vector), we introduced the creation operators $\hat C_\lambda ^ {+} \left( {\mathbf{k}} \right)$ for a photon with a wave vector ${\mathbf{k}}$ and polarization $\lambda  = 1,2$, as well as the annihilation operators  ${\hat C_\lambda }\left( {\mathbf{k}} \right)$,
	\begin{equation}\label{eq19}
		\omega \left( k \right) = ck,	\quad \left[ {{{\hat C}_\lambda }\left( {\mathbf{k}} \right),\hat C_{\lambda '}^ {+} \left( {{\mathbf{k'}}} \right)} \right] = \delta_{\lambda  \lambda '} \Delta \left( {{\mathbf{k}} - {\mathbf{k'}}} \right).
	\end{equation}
	We emphasize once again that in this work, the consideration of processes and phenomena is restricted to precisely these system components.
	Hereafter, we take into account  that the creation and annihilation operators for atoms and photons commute with each other.
	
	In terms of the introduced particle creation and annihilation operators \eqref{eq18}, \eqref{eq19}, the Hamiltonian of a low-temperature gas of excited hydrogen-like atoms in the absence of an external electromagnetic field can be written in the momentum representation, in accordance with \cite{17, 6, 19}, as:
	\begin{equation}\label{eq20}
		\mathcal{\hat H = }{\mathcal{\hat H}_0} + \mathcal{\hat V} + \hat V,
	\end{equation}
	where ${\mathcal{\hat H}_0}$ is the Hamiltonian of free particles:
	\begin{equation}\label{eq21}
		{\mathcal{\hat H}_0} = \sum\limits_\alpha  {\sum\limits_{\mathbf{p}} {{\varepsilon _\alpha }\left( {\mathbf{p}} \right)\hat \eta _\alpha ^ {+} \left( {\mathbf{p}} \right){{\hat \eta }_\alpha }\left( {\mathbf{p}} \right)} }  + \sum\limits_{\lambda ,{\mathbf{k}}} {\omega \left( {\mathbf{k}} \right)\hat C_\lambda ^ {+} \left( {\mathbf{k}} \right){{\hat C}_\lambda }\left( {\mathbf{k}} \right)} , 
	\end{equation}
	\begin{equation*}
		{\varepsilon _\alpha }\left( {\mathbf{p}} \right) = {\varepsilon _\alpha } + \frac{{{{\mathbf{p}}^{2}}}}{{2M}},\quad	M = {m_1} + {m_2},
	\end{equation*}
	with the quantity ${\varepsilon _\alpha } < 0$ representing the energy of a bound state (of a hydrogen-like atom) characterized by the set of quantum numbers $\alpha$.
	In \eqref{eq21} and subsequent calculations, as is customary, we formally set the Planck constant $\hbar $ equal to unity, $\hbar  \equiv 1$; the dependence of the results on $\hbar $ can easily be restored if necessary.

	The interaction Hamiltonian $\mathcal{\hat V}$ of the system of particles with photons can be written in the form:
	\begin{equation}\label{eq22}
		\mathcal{\hat{V}}=  - \frac{1}{c}\int {\rd{\mathbf{x\hat A}}\left( {\mathbf{x}} \right)} {\mathbf{\hat j}}\left( {\mathbf{x}} \right) + \frac{1}{{2{c^2}}}\int {\rd{\mathbf{x}}{{{\mathbf{\hat A}}}^2}\left( {\mathbf{x}} \right)\hat I\left( {\mathbf{x}} \right)},
	\end{equation}
	where the vector potential operator of the radiation field ${\mathbf{\hat A}}\left( {\mathbf{x}} \right)$ in terms of the photon creation and annihilation operators is given by the formula (see, e.g., \cite{18}):
	\begin{equation}\label{eq23}
		{\mathbf{\hat A}}\left( {\mathbf{x}} \right) = \left( {\frac{2\piup }{V}} \right)^{{1/2}}c\sum\limits_{\mathbf{k}} {\sum\limits_{\lambda  = 1}^{2} {{\omega ^{ - {1 / 2}}}\left( k \right){{\mathbf{e}}_\lambda }\left( {\mathbf{k}} \right)\left\{ {\hat C_\lambda ^ + \left( {\mathbf{k}} \right){\re^{ - \ri{\mathbf{kx}}}} + {{\hat C}_\lambda }\left( {\mathbf{k}} \right){\re^{\ri{\mathbf{kx}}}}} \right\}} }, \quad	{\mathbf{k}}{{\mathbf{e}}_\lambda }\left( {\mathbf{k}} \right) = 0,
	\end{equation}
	${{\mathbf{e}}_\lambda }\left( {\mathbf{k}} \right)$ is the photon polarization vector in the state ${\mathbf{k}}$  and $\lambda  = 1,2$.
	Note that the Coulomb gauge is chosen for the radiation field.
	
	The current density operator ${\mathbf{\hat j}}\left( {\mathbf{x}} \right)$ in  \eqref{eq22} is defined by the formula:
	\begin{equation}\label{eq24}
		{\mathbf{\hat j}}\left( {\mathbf{x}} \right) = \frac{1}{V}\sum\limits_{{\mathbf{p}},{\mathbf{p'}}} {\sum\limits_{\alpha ,\beta } {{\re^{\ri{\mathbf{x}}\left( {{\mathbf{p'}} - {\mathbf{p}}} \right)}}} \left[ {\frac{{\left( {{\mathbf{p}} + {\mathbf{p'}}} \right)}}{{2M}}{\sigma _{\alpha \beta }}\left( {{\mathbf{p}} - {\mathbf{p'}}} \right) + {{\mathbf{j}}_{\alpha \beta }}\left( {{\mathbf{p}} - {\mathbf{p'}}} \right)} \right]\hat \eta _\alpha ^ + \left( {\mathbf{p}} \right){{\hat \eta }_\beta }\left( {{\mathbf{p'}}} \right)},
	\end{equation}
	in which $V$ is the volume of the system, and the quantities ${\sigma _{\alpha \beta }}\left( {\mathbf{k}} \right)$ and ${{\mathbf{j}}_{\alpha \beta }}\left( {\mathbf{k}} \right)$ are given by the expressions:
	\begin{equation}\label{eq25}
		{\sigma _{\alpha \beta }}\left( {\mathbf{k}} \right) \equiv e\int {\rd{\mathbf{y}}\varphi _\alpha ^*} \left( {\mathbf{y}} \right){\varphi _\beta }\left( {\mathbf{y}} \right)\left[ {\exp \left( { - \ri\frac{{{m_1}}}{M}{\mathbf{ky}}} \right) - \exp \left( {\ri\frac{{{m_2}}}{M}{\mathbf{ky}}} \right)} \right],\quad	M \equiv {m_1} + {m_2},
	\end{equation}
	\begin{equation*}
		{{\mathbf{j}}_{\alpha \beta }}\left( {\mathbf{k}} \right) \equiv e \frac{i}{2}\int {\rd{\mathbf{y}}\left( {\varphi _\alpha ^*\left( {\mathbf{y}} \right)\frac{{\partial {\varphi _\beta }\left( {\mathbf{y}} \right)}}{{\partial {\mathbf{y}}}} - \frac{{\partial \varphi _\alpha ^*\left( {\mathbf{y}} \right)}}{{\partial {\mathbf{y}}}}{\varphi _\beta }\left( {\mathbf{y}} \right)} \right)} \left[ {\frac{1}{{{m_1}}}\exp \left( {\ri\frac{{{m_2}}}{M}{\mathbf{ky}}} \right) + \frac{1}{{{m_2}}}\exp \left( { - \ri\frac{{{m_1}}}{M}{\mathbf{ky}}} \right)} \right],
	\end{equation*}
	where  $M$ is the mass of an atom and ${\varphi _\alpha }\left( {\mathbf{y}} \right)$ is the wave function of a hydrogen-like atom in state $\alpha $, which is assumed to be known.
	
	The quantity $\hat \sigma \left( {\mathbf{x}} \right)$ is the atomic charge density operator (the atomic polarization density operator)
	\begin{equation}\label{eq26}
		\hat \sigma \left( {\mathbf{x}} \right) = \frac{1}{V}\sum\limits_{{\mathbf{p}},{\mathbf{p'}}} {\sum\limits_{\alpha ,\beta } {{\re^{\ri{\mathbf{x}}\left( {{\mathbf{p'}} - {\mathbf{p}}} \right)}}{\sigma _{\alpha \beta }}\left( {{\mathbf{p}} - {\mathbf{p'}}} \right)} } \hat \eta _\alpha ^ + \left( {\mathbf{p}} \right){\hat \eta _\beta }\left( {{\mathbf{p'}}} \right).
	\end{equation}
	Finally, the operator $\hat I\left( {\mathbf{x}} \right)$ appearing in \eqref{eq22} can, according to \cite{17}, be written in the form
	\begin{equation}\label{eq27}
		\hat I\left( {\mathbf{x}} \right) \equiv \frac{1}{V}\sum\limits_{{\mathbf{p}},{\mathbf{p'}}} {\sum\limits_{\alpha ,\beta } {{\re^{\ri{\mathbf{x}}\left( {{\mathbf{p'}} - {\mathbf{p}}} \right)}}} } {I_{\alpha \beta }}\left( {{\mathbf{p}} - {\mathbf{p'}}} \right)\hat \eta _\alpha ^ + \left( {\mathbf{p}} \right){\hat \eta _\beta }\left( {{\mathbf{p'}}} \right),
	\end{equation} 
	where the tensor ${I_{\alpha \beta }}\left( {\mathbf{k}} \right)$ is defined by the formula:
	\begin{equation}\label{eq28}
		{I_{\alpha \beta }}\left( {\mathbf{k}} \right) \equiv e^2\int {\rd{\mathbf{y}}\varphi _\alpha ^*} \left( {\mathbf{y}} \right){\varphi _\beta }\left( {\mathbf{y}} \right)\left[ {\frac{1}{{{m_1}}}\exp \left( {\ri\frac{{{m_2}}}{M}{\mathbf{ky}}} \right) + \frac{1}{{{m_2}}}\exp \left( { - \ri\frac{{{m_1}}}{M}{\mathbf{ky}}} \right)} \right].
	\end{equation}
	Thus, expressions  \eqref{eq22}--\eqref{eq28} completely determine the interaction Hamiltonian between the atomic component of the system and the photons.
	
	It remains to present the explicit form of the last term in formula \eqref{eq20} --- the Hamiltonian describing the interaction between atoms in different quantum-mechanical states --- which, according to \cite{6, 19}, can be written as:
	\begin{equation}\label{eq29}
		\hat V = \frac{1}{{4V}}\sum\limits_{{{\mathbf{p}}_1}{{\mathbf{p}}_2}{{\mathbf{p}}_3}{{\mathbf{p}}_4}} {{\Phi _{{\alpha _1}{\alpha _2};{\alpha _3}{\alpha _4}}}\left( {{{\mathbf{p}}_1},{{\mathbf{p}}_2};{{\mathbf{p}}_3},{{\mathbf{p}}_4}} \right)} \hat \eta _{{\alpha _1}}^ + \left( {{{\mathbf{p}}_1}} \right)\hat \eta _{{\alpha _2}}^ + \left( {{{\mathbf{p}}_2}} \right){\hat \eta _{{\alpha _3}}}\left( {{{\mathbf{p}}_3}} \right){\hat \eta _{{\alpha _4}}}\left( {{{\mathbf{p}}_4}} \right),
	\end{equation}
	\begin{align*}
	&	{\Phi _{{\alpha _1}{\alpha _2};{\alpha _3}{\alpha _4}}}\left( {{{\mathbf{p}}_1},{{\mathbf{p}}_2};{{\mathbf{p}}_3},{{\mathbf{p}}_4}} \right) \equiv \Delta \left( {{{\mathbf{p}}_4} + {{\mathbf{p}}_3} - {{\mathbf{p}}_1} - {{\mathbf{p}}_2}} \right)  \\
	&	\times \left\{ {\nu \left( {{{\mathbf{p}}_3} - {{\mathbf{p}}_2}} \right){\sigma _{{\alpha _1}{\alpha _4}}}\left( {{{\mathbf{p}}_3} - {{\mathbf{p}}_2}} \right){\sigma _{{\alpha _2}{\alpha _3}}}\left( {{{\mathbf{p}}_2} - {{\mathbf{p}}_3}} \right) + \nu \left( {{{\mathbf{p}}_3} - {{\mathbf{p}}_1}} \right){\sigma _{{\alpha _2}{\alpha _4}}}\left( {{{\mathbf{p}}_3} - {{\mathbf{p}}_1}} \right){\sigma _{{\alpha _1}{\alpha _3}}}\left( {{{\mathbf{p}}_1} - {{\mathbf{p}}_3}} \right) } \right. \\
	&	\left. { + \nu \left( {{{\mathbf{p}}_4} - {{\mathbf{p}}_2}} \right){\sigma _{{\alpha _1}{\alpha _3}}}\left( {{{\mathbf{p}}_4} - {{\mathbf{p}}_2}} \right){\sigma _{{\alpha _2}{\alpha _4}}}\left( {{{\mathbf{p}}_2} - {{\mathbf{p}}_4}} \right) + \nu \left( {{{\mathbf{p}}_4} - {{\mathbf{p}}_1}} \right){\sigma _{{\alpha _2}{\alpha _3}}}\left( {{{\mathbf{p}}_4} - {{\mathbf{p}}_1}} \right){\sigma _{{\alpha _1}{\alpha _4}}}\left( {{{\mathbf{p}}_1} - {{\mathbf{p}}_4}} \right)} \right\}.
	\end{align*}
	The quantity $\nu \left( {\mathbf{p}} \right)$ in formula \eqref{eq29} is the Fourier transform of the Coulomb potential divided by ${e^2}$ --- the square of the elementary charge:
	\begin{equation}\label{eq30}
		\nu \left( {\mathbf{p}} \right) = \frac{{4\piup}}{{{{\mathbf{p}}^2}}}.
	\end{equation}
	Thus, expressions \eqref{eq20}--\eqref{eq30} determine all types of interactions between hydrogen-like atoms in various quantum-mechanical states of a low-temperature gas and photons.
	Note that, under the conditions of current real-world experiments with quantum gases of alkali metals, atom-atom interactions \eqref{eq29}, \eqref{eq30} are typically characterized by $s$-wave scattering lengths \cite{1,27}. These references provide a detailed derivation of the contact interaction in terms of the Fermi pseudopotential and the $s$-scattering length~$a_{s}$. Work \cite{11}, where the interaction Hamiltonian \eqref{eq29} is obtained from first principles of quantum mechanics, shows how expressions \eqref{eq29}, \eqref{eq30} lead to the Hamiltonians of the dipole-dipole interaction and van der Waals forces, which are standard in the theory of low-temperature gases of alkali metal atoms. Furthermore, the Appendix of work \cite{28} demonstrates how the interaction Hamiltonians obtained in \cite{11} relate to the pseudopotentials presented in \cite{1,27}.	
	
	For convenience in further use, we write the Hamiltonian $\mathcal{\hat V}$ of the atom-photon interaction in the following form:
	\begin{equation}\label{eq31}
		\mathcal{\hat V} = {\mathcal{\hat V}_1} + {\mathcal{\hat V}_2},
	\end{equation}	
	where the operator ${\mathcal{\hat V}_1}$ is given by the expression:
	\begin{align}
		{\mathcal{\hat V}_1} = \sum\limits_{\alpha ,\beta ,\lambda } \sum\limits_{{\mathbf{p}},{\mathbf{k}}} \left\{ {F_{\alpha ,\beta ,\lambda }}\left( {{\mathbf{p}},{\mathbf{k}}} \right)\hat \eta _\alpha ^ + \left( {\mathbf{p}} \right){{\hat \eta }_\beta }\left( {{\mathbf{p}} - {\mathbf{k}}} \right){{\hat C}_\lambda }\left( {\mathbf{k}} \right)  \right. \nonumber\\
		\left. +F_{\beta ,\alpha ,\lambda }^*\left( {{\mathbf{p}},{\mathbf{k}}} \right)\hat \eta _\beta ^ + \left( {{\mathbf{p}} - {\mathbf{k}}} \right)\hat C_\lambda ^ + \left( {\mathbf{k}} \right){{\hat \eta }_\alpha }\left( {\mathbf{p}} \right) \right\} ,\label{eq32}
	\end{align}
	or
	\begin{equation}
		{\mathcal{\hat V}_1} = \sum\limits_{\alpha ,\beta ,\lambda } {\sum\limits_{{\mathbf{p}},{\mathbf{p'}},{\mathbf{k}}} {\left\{ {{F_{\alpha ,\beta ,\lambda }}\left( {{\mathbf{p}},{\mathbf{k}}} \right)\hat \eta _\alpha ^ + \left( {\mathbf{p}} \right){{\hat \eta }_\beta }\left( {{\mathbf{p'}}} \right){{\hat C}_\lambda }\left( {\mathbf{k}} \right)\Delta \left( {{\mathbf{p'}} - {\mathbf{p}} + {\mathbf{k}}} \right) + \mathrm{h.c.}} \right\}} }, \tag{2.15a} \label{eq32a}
	\end{equation}
	in which  the following function is introduced:
	\begin{equation}\label{eq33}
		{F_{\alpha ,\beta ,\lambda }}\left( {{\mathbf{p}},{\mathbf{k}}} \right) \equiv  - \sqrt {\frac{{2\piup }}{{\omega \left( {\mathbf{k}} \right)V}}} {{\mathbf{e}}_\lambda }\left( {\mathbf{k}} \right){{\mathbf{J}}_{\alpha ,\beta }}\left( {{\mathbf{p}},{\mathbf{k}}} \right),
	\end{equation}
	and the tensor function ${{\mathbf{J}}_{\alpha ,\beta }}\left( {{\mathbf{p}},{\mathbf{k}}} \right)$ is defined by the expression:
	\begin{equation}\label{eq34}
		{{\mathbf{J}}_{\alpha ,\beta }}\left( {{\mathbf{p}},{\mathbf{k}}} \right) \equiv \frac{{2{\mathbf{p}} - {\mathbf{k}}}}{M}{\sigma _{\alpha \beta }}\left( {\mathbf{k}} \right) + {{\mathbf{j}}_{\alpha \beta }}\left( {\mathbf{k}} \right)
	\end{equation}
	and satisfies, as can be readily verified from definitions \eqref{eq22}--\eqref{eq25}, the following condition:
	\begin{equation}\label{eq35}
		{\mathbf{J}}_{\beta ,\alpha }^*\left( {{\mathbf{p}},{\mathbf{k}}} \right) = \frac{{2{\mathbf{p}} - {\mathbf{k}}}}{M}{\sigma _{\beta \alpha }}\left( { - {\mathbf{k}}} \right) + {{\mathbf{j}}_{\beta \alpha }}\left( { - {\mathbf{k}}} \right).
	\end{equation}
	The Kronecker symbol $\Delta \left( {{\mathbf{p'}} - {\mathbf{p}} + {\mathbf{k}}} \right)$ in expression \eqref{eq32a} reflects the law of conservation of momentum  in the processes of photon absorption and emission by an atom.
	
	It is worth noting that in the ``point-like'' approximation for the atom ($k a_{0} \ll 1$, $a_{0}$ is the Bohr radius), the expression for ${{\mathbf{J}}_{\alpha ,\beta }}\left( {{\mathbf{p}},{\mathbf{k}}} \right)$ simplifies significantly, taking the form (see \cite{17, 6, 19}):
	\begin{equation}\label{eq36}
		{{\mathbf{J}}_{\alpha, \beta }}\left( {{\mathbf{p}},{\mathbf{k}}} \right) \approx \ri\left\{ {\left( {{\varepsilon _\alpha } - {\varepsilon _\beta }} \right){{\mathbf{d}}_{\alpha \beta }} + \frac{{\mathbf{p}}}{M}\left( {{\mathbf{k}}{{\mathbf{d}}_{\alpha \beta }}} \right)} \right\},
	\end{equation}
	where ${{\mathbf{d}}_{\alpha \beta }}$ is the dipole moment tensor, defined according to \eqref{eq25} by the formulas:
	\begin{equation}\label{eq37}
		{\sigma _{\alpha \beta }}\left( {\mathbf{k}} \right) \approx  - \ri{\mathbf{k}}{{\mathbf{d}}_{\alpha \beta }},\quad	{{\mathbf{d}}_{\alpha \beta }} = e\int {\rd{\mathbf{y}}\varphi _\alpha ^*} \left( {\mathbf{y}} \right){\mathbf{y}}{\varphi _\beta }\left( {\mathbf{y}} \right).
	\end{equation}
	Note that the Hamiltonian ${\mathcal{\hat V}_1}$ is responsible for the processes of photon absorption and emission by atoms, accounting for the change in the quantum-mechanical state of the atom while satisfying the law of conservation of momentum.
	
	As for the interaction operator ${\mathcal{\hat V}_2}$ [see \eqref{eq31}], it can be written in a form that is more convenient for subsequent purposes:
	\begin{align}
		{\mathcal{\hat V}_2} &= \sum\limits_{{\lambda _1},{\lambda _2},{{\mathbf{k}}_1},{{\mathbf{k}}_2}} {\sum\limits_{{\mathbf{p}},{\mathbf{p'}}} {\sum\limits_{\alpha ,\beta } {{G_{\alpha ,\beta ,{\lambda _1},{\lambda _2}}}\left( {{\mathbf{p}} - {\mathbf{p'}},{{\mathbf{k}}_1},{{\mathbf{k}}_2}} \right)\hat \eta _\alpha ^ + \left( {\mathbf{p}} \right){{\hat \eta }_\beta }\left( {{\mathbf{p'}}} \right)} } } \label{eq38}\\
		&\times \left\{ {{{\hat C}_{{\lambda _1}}}\left( {{{\mathbf{k}}_1}} \right){{\hat C}_{{\lambda _2}}}\left( {{{\mathbf{k}}_2}} \right)\Delta \left( {{{\mathbf{k}}_1} + {{\mathbf{k}}_2} + {\mathbf{p'}} - {\mathbf{p}}} \right) + \hat C_{{\lambda _1}}^ + \left( {{{\mathbf{k}}_1}} \right)\hat C_{{\lambda _2}}^ + \left( {{{\mathbf{k}}_2}} \right)\Delta \left( {{{\mathbf{k}}_1} + {{\mathbf{k}}_2} - {\mathbf{p'}} + {\mathbf{p}}} \right)} \right. \nonumber\\
		&+ \left. {\hat C_{{\lambda _2}}^ + \left( {{{\mathbf{k}}_2}} \right){{\hat C}_{{\lambda _1}}}\left( {{{\mathbf{k}}_1}} \right)\Delta \left( {{{\mathbf{k}}_1} - {{\mathbf{k}}_2} + {\mathbf{p'}} - {\mathbf{p}}} \right) + \hat C_{{\lambda _1}}^ + \left( {{{\mathbf{k}}_1}} \right){{\hat C}_{{\lambda _2}}}\left( {{{\mathbf{k}}_2}} \right)\Delta \left( {{{\mathbf{k}}_1} - {{\mathbf{k}}_2} - {\mathbf{p'}} + {\mathbf{p}}} \right)} \right\},\nonumber
	\end{align}
	where
	\begin{align}
		{G_{\alpha ,\beta ,{\lambda _1},{\lambda _2}}}\left( {{\mathbf{p}} - {\mathbf{p'}},{{\mathbf{k}}_1},{{\mathbf{k}}_2}} \right) &\equiv \frac{\piup }{V}{\left( {\frac{1}{{\omega \left( {{{\mathbf{k}}_1}} \right)\omega \left( {{{\mathbf{k}}_2}} \right)}}} \right)^{1/2}}{{\mathbf{e}}_{{\lambda _1}}}\left( {{{\mathbf{k}}_1}} \right){{\mathbf{e}}_{{\lambda _2}}}\left( {{{\mathbf{k}}_2}} \right){I_{\alpha \beta }}\left( {{\mathbf{p}} - {\mathbf{p'}}} \right) \nonumber\\
	&	={G_{\alpha ,\beta ,{\lambda _2},{\lambda _1}}}\left( {{\mathbf{p}} - {\mathbf{p'}},{{\mathbf{k}}_2},{{\mathbf{k}}_1}} \right).\label{eq39}
	\end{align}
	It should be noted here that the quantity ${I_{\alpha \beta }}\left( {{\mathbf{p}} - {\mathbf{p'}}} \right)$ is also simplified in the leading point-like atom approximation, becoming completely momentum-independent:
	\begin{equation}\label{eq40}
		{I_{\alpha \beta }}\left( {{\mathbf{p}} - {\mathbf{p'}}} \right) \approx \frac{{{e^2}}}{{\tilde m}}{\delta _{\alpha \beta }} = {I_{\alpha \beta }}(0),\quad	\tilde m \equiv \frac{{{m_1}{m_2}}}{{{m_1} + {m_2}}},
	\end{equation}
	where $\tilde m$ is the reduced mass of the two fermions forming the bound state.
	It should be emphasized that the Hamiltonian ${\mathcal{\hat V}_2}$ is responsible for the processes of photon scattering by atoms, accompanied by changes in the quantum-mechanical states of the participating particles while satisfying the law of conservation of momentum.

	\section{Parameters of the reduced description of a quantum gas of hydrogen-like atoms interacting with photons}
	
	To construct a kinetic theory for the system under study, the approach presented in section~\ref{Sec1} requires some modification, primarily accounting for the fact that in the case of a weakly ionised gas of hydrogen atoms, one is dealing with a multicomponent system.
	As previously mentioned, this description is based on the Hamiltonians of the system defined by formulas \eqref{eq5}, \eqref{eq6} (see also \cite{17}).
	In our case, these Hamiltonians must be specified in accordance with formulas \eqref{eq20}--\eqref{eq40}, similarly to how it was done in \eqref{eq15}--\eqref{eq20}.
	
	For the system under study, this means that single-particle density matrices of the type \eqref{eq7} or \eqref{eq15} --- defined for each component of the system --- can be chosen as the parameters of its reduced description.
	It is precisely the full set of such density matrices that will serve as the parameters of the reduced description of the system at its kinetic stage.
	Their evolution equations should be regarded as systems of kinetic equations for quantum gases interacting with a medium (see also \cite{6}, \cite{19} in this context).
	
	Thus, to derive such equations, we introduce single-particle density matrices ${f_{\alpha \beta }}\left( {{\mathbf{p}},{\mathbf{p'}}} \right)$ for atoms in various quantum-mechanical states characterized by indices $\alpha$, $\beta $, as well as a density matrix ${n_{\lambda \lambda '}}\left( {{\mathbf{k}},{\mathbf{k'}}} \right)$ for photons whose states are characterized by a wave vector ${\mathbf{k}}$ and a polarization index $\lambda $, defined by the following formulas:
	\begin{equation}\label{eq41}
		{f_{\alpha \beta }}\left( {{\mathbf{p}},{\mathbf{p'}}} \right) \equiv \operatorname {Sp} {\rho ^{(0)}}\left( {f,n} \right){\hat f_{\alpha \beta }}\left( {{\mathbf{p}},{\mathbf{p'}}} \right),\quad	{\hat f_{\alpha \beta }}\left( {{\mathbf{p}},{\mathbf{p'}}} \right) \equiv \hat \eta _\beta ^ + \left( {{\mathbf{p'}}} \right){\hat \eta _\alpha }\left( {\mathbf{p}} \right),
	\end{equation}
	\begin{equation}\label{eq42}
		{n_{\lambda \lambda '}}\left( {{\mathbf{k}},{\mathbf{k'}}} \right) \equiv \operatorname {Sp} {\rho ^{(0)}}\left( {f,n} \right){\hat n_{\lambda \lambda '}}\left( {{\mathbf{k}},{\mathbf{k'}}} \right),\quad	{\hat n_{\lambda \lambda '}}\left( {{\mathbf{k}},{\mathbf{k'}}} \right) = \hat C_{\lambda '}^ + \left( {{\mathbf{k'}}} \right){\hat C_\lambda }\left( {\mathbf{k}} \right),
	\end{equation}
	where the statistical operator $\rho ^{(0)}\left( {f,n} \right)$, in the leading  approximation of perturbation theory for weak interactions, must be determined by the formulas in accordance with \eqref{eq9}:
	\begin{equation}\label{eq43}
		{\rho ^{(0)}}\left( {f,n} \right) = \rho _{\mathrm{part}}^{(0)}(f)\rho _{\mathrm{ph}}^{(0)}\left( n \right),
	\end{equation}
	\begin{equation*}
		\rho _{\mathrm{part}}^{(0)}(f) = \exp \left\{ {\Omega (f) - \sum\limits_{{\mathbf{p}},{\mathbf{p'}}} {\sum\limits_{\alpha ,\beta } {{Y_{\alpha \beta }}\left( {{\mathbf{p}},{\mathbf{p'}};f} \right){{\hat f}_{\alpha \beta }}\left( {{\mathbf{p}},{\mathbf{p'}}} \right)} } } \right\},
	\end{equation*}
	\begin{equation*}
		\rho _{\mathrm{ph}}^{(0)}\left( n \right) = \exp \left\{ {\Omega \left( n \right) - \sum\limits_{{\mathbf{k}},{\mathbf{k'}}} {\sum\limits_{\lambda ,\lambda '} {{Y_{\lambda \lambda '}}\left( {{\mathbf{k}},{\mathbf{k'}};n} \right){{\hat n}_{\lambda \lambda '}}\left( {{\mathbf{k}},{\mathbf{k'}}} \right)} } } \right\},
	\end{equation*}
	in which the functionals $\Omega (f)$, $\Omega \left( n \right)$, as well as the relation between the thermodynamic forces ${Y_{\alpha \beta }}\left( {{\mathbf{p}},{\mathbf{p'}};f} \right)$, ${Y_{\lambda \lambda '}}\left( {{\mathbf{k}},{\mathbf{k'}};n} \right)$ and the introduced single-particle density matrices \eqref{eq41}, \eqref{eq42}, are determined in accordance with \eqref{eq10} by the following expressions:
	\begin{align}
	&	\operatorname {Sp} \rho _{\mathrm{part}}^{(0)}(f) = 1,\quad \operatorname {Sp} \rho _{\mathrm{ph}}^{(0)}\left( n \right) = 1,\nonumber\\
	&	\operatorname {Sp} \rho _{\mathrm{part}}^{(0)}(f){\hat f_{\alpha \beta }}\left( {{\mathbf{p}},{\mathbf{p'}}} \right) = {f_{\alpha \beta }}\left( {{\mathbf{p}},{\mathbf{p'}}} \right),\quad \operatorname {Sp} \rho _{\mathrm{ph}}^{(0)}\left( n \right){\hat n_{\lambda \lambda '}}\left( {{\mathbf{k}},{\mathbf{k'}}} \right) = {n_{\lambda \lambda '}}\left( {{\mathbf{k}},{\mathbf{k'}}} \right).\label{eq44}
	\end{align}
	It should be emphasized that the factorization of the general statistical operator of the system ${\rho ^{(0)}}\left( {f,n} \right)$ [see \eqref{eq43}] into the product of the statistical operator of the atomic component $\rho _{\mathrm{part}}^{(0)}(f)$ and the statistical operator of the photonic component $\rho _{\mathrm{ph}}^{(0)}\left( n \right)$ reflects the fact that, in accordance with the principles of the reduced description method, the statistical operator ${\rho ^{(0)}}\left( {f,n} \right)$ must be taken in the leading approximation of weak-interaction perturbation theory.
	The method of reduced description is constructed in such a way that the exact values of the reduced description parameters are determined by the leading approximation of the interaction perturbation theory, or, for instance, by the gradients of the reduced description parameters or a weak external field; in this context, see \cite{17, 6, 19}.
	Equations \eqref{eq44} mathematically reflect this statement.
	Specifically, the atom-photon interaction, although weak, serves as a coupling between the components which determines their mutual evolution.
	Within the framework of perturbation theory, this coupling manifests itself in coupled kinetic equations, as we shall see below.
	
	Next, for each of the single-particle density matrices introduced by expressions \eqref{eq41}--\eqref{eq44}, it is necessary to write down the evolution equations, following the methodology used in \cite{17} (see also~\cite{6, 19}) to derive formulas of the type \eqref{eq8}, \eqref{eq11}--\eqref{eq13}.
	In this work, we derive kinetic equations for the system under study up to the second order in perturbation theory with respect to the weak interaction between photons and atoms, subject to certain reservations in this regard.
	
	Thus, in accordance with formulas \eqref{eq8}, the evolution equations for the single-particle density matrices ${f_{{\alpha _1}{\alpha _2}}}\left( {{{\mathbf{p}}_1},{{\mathbf{p}}_2}} \right)$, ${n_{{\lambda _1}{\lambda _2}}}\left( {{{\mathbf{k}}_1},{{\mathbf{k}}_2}} \right)$ of hydrogen-like atoms and photons can be written in the following form:
	\begin{align}
		\frac{\partial }{{\partial t}}{f_{{\alpha _1}{\alpha _2}}}\left( {{{\mathbf{p}}_1},{{\mathbf{p}}_2}} \right)& = \mathcal{L}_{{\alpha _1},{\alpha _2}}^{(0)}\left( {{{\mathbf{p}}_1},{{\mathbf{p}}_2};f,n} \right) + \mathcal{L}_{{\alpha _1},{\alpha _2}}^{(1)}\left( {{{\mathbf{p}}_1},{{\mathbf{p}}_2};f,n} \right)  \nonumber\\
		&+L_{{\alpha _1},{\alpha _2}}^{(1)}\left( {{{\mathbf{p}}_1},{{\mathbf{p}}_2};f,n} \right) + L_{{\alpha _1},{\alpha _2}}^{(2)}\left( {{{\mathbf{p}}_1},{{\mathbf{p}}_2};f,n} \right),\label{eq45}
	\end{align}
	\begin{align*}
		\mathcal{L}_{{\alpha _1},{\alpha _2}}^{(0)}\left( {{{\mathbf{p}}_1},{{\mathbf{p}}_2};f,n} \right) &= \ri \operatorname {Sp} {\rho ^{(0)}(f,n)}\left[ {{{\mathcal{\hat H}}_0},{{\hat f}_{{\alpha _1}{\alpha _2}}}\left( {{{\mathbf{p}}_1},{{\mathbf{p}}_2}} \right)} \right],\\
		\mathcal{L}_{{\alpha _1},{\alpha _2}}^{(1)}\left( {{{\mathbf{p}}_1},{{\mathbf{p}}_2};f,n} \right) &= \ri \operatorname {Sp} {\rho ^{(0)}}(f,n)\left[ {\hat V,{{\hat f}_{{\alpha _1}{\alpha _2}}}\left( {{{\mathbf{p}}_1},{{\mathbf{p}}_2}} \right)} \right],\\
		L_{{\alpha _1},{\alpha _2}}^{(1)}\left( {{{\mathbf{p}}_1},{{\mathbf{p}}_2};f,n} \right) &= \ri \operatorname {Sp} {\rho ^{(0)}}(f,n)\left[ {{{\mathcal{\hat V}}_1} + {{\mathcal{\hat V}}_2},{{\hat f}_{{\alpha _1}{\alpha _2}}}\left( {{{\mathbf{p}}_1},{{\mathbf{p}}_2}} \right)} \right],\\
		L_{{\alpha _1},{\alpha _2}}^{(2)}\left( {{{\mathbf{p}}_1},{{\mathbf{p}}_2};f,n} \right) &=  - \int\limits_{ - \infty }^0 {\rd\tau } {\re^{\eta \tau }}\operatorname {Sp} {\rho ^{(0)}}(f,n)\left[ {{{\mathcal{\hat V}}_1}\left( \tau  \right) + {{\mathcal{\hat V}}_2}\left( \tau  \right) + \hat V\left( \tau  \right),\left[ {{{\mathcal{\hat V}}_1}\mathcal{ + }{{\mathcal{\hat V}}_2} + \hat V,{{\hat f}_{{\alpha _1}{\alpha _2}}}\left( {{{\mathbf{p}}_1},{{\mathbf{p}}_2}} \right)} \right] }\right. \\
		&+\left. { \ri\sum\limits_{{\mathbf{p}},{\mathbf{p'}}} {\sum\limits_{\alpha ,\beta } {{{\hat f}_{\alpha \beta }}\left( {{\mathbf{p}},{\mathbf{p'}}} \right)} } \frac{{\delta L_{{\alpha _1},{\alpha _2}}^{(1)}\left( {{{\mathbf{p}}_1},{{\mathbf{p}}_2};f,n} \right)}}{{\delta {f_{\alpha \beta }}\left( {{\mathbf{p}},{\mathbf{p'}}} \right)}}} \right];
	\end{align*}
	\begin{equation}\label{eq46}
		\frac{\partial }{{\partial t}}{n_{{\lambda _1}{\lambda _2}}}\left( {{{\mathbf{k}}_1},{{\mathbf{k}}_2}} \right) = L_{{\lambda _1},{\lambda _2}}^{(1)}\left( {{{\mathbf{k}}_1},{{\mathbf{k}}_2};f,n} \right) + L_{{\lambda _1},{\lambda _2}}^{(2)}\left( {{{\mathbf{k}}_1},{{\mathbf{k}}_2};f,n} \right),	
	\end{equation}
	\begin{align*}
		L_{{\lambda _1},{\lambda _2}}^{(1)}\left( {{{\mathbf{k}}_1},{{\mathbf{k}}_2};f,n} \right) &= \ri \operatorname {Sp} {\rho ^{(0)}}(f,n)\left[ {{{\mathcal{\hat V}}_1} + {{\mathcal{\hat V}}_2},{{\hat n}_{\lambda_{1} \lambda_{2}}}\left( {{\mathbf{k}_{1}},{\mathbf{k}_{2}}} \right)} \right],\\
		L_{{\lambda _1},{\lambda _2}}^{(2)}\left( {{{\mathbf{k}}_1},{{\mathbf{k}}_2};f,n} \right) &=  - \int\limits_{ - \infty }^0 {\rd\tau } {\re^{\eta \tau }}\operatorname {Sp} {\rho ^{(0)}}(f,n)\left[ {{{\mathcal{\hat V}}_1}\left( \tau  \right) + {{\mathcal{\hat V}}_2}\left( \tau  \right),\left[ {{{\mathcal{\hat V}}_1}\mathcal{ + }{{\mathcal{\hat V}}_2},{{\hat n}_{{\lambda _1}{\lambda _2}}}\left( {{{\mathbf{k}}_1},{{\mathbf{k}}_2}} \right)} \right] }\right. \\
		&+\left.{ \ri\sum\limits_{{\mathbf{k}},{\mathbf{k'}}} {\sum\limits_{\lambda ,\lambda '} {{{\hat n}_{\lambda \lambda '}}\left( {{\mathbf{k}},{\mathbf{k'}}} \right)} } \frac{{\delta L_{{\lambda _1},{\lambda _2}}^{(1)}\left( {{{\mathbf{k}}_1},{{\mathbf{k}}_2};f,n} \right)}}{{\delta {n_{\lambda \lambda '}}\left( {{\mathbf{k}},{\mathbf{k'}}} \right)}}} \right],\\
		{\mathcal{\hat V}_1}\left( \tau  \right) &= {\re^{\ri{{\mathcal{\hat H}}_0}\tau }}{\mathcal{\hat V}_1}{\re^{ - \ri{{\mathcal{\hat H}}_0}\tau }},\quad
		{\mathcal{\hat V}_2}\left( \tau  \right) = {\re^{\ri{{\mathcal{\hat H}}_0}\tau }}{\mathcal{\hat V}_2}{\re^{ - \ri{{\mathcal{\hat H}}_0}\tau }},\quad \hat V\left( \tau  \right) = {\re^{\ri{{\mathcal{\hat H}}_0}\tau }}{\hat V}{\re^{ - \ri{{\mathcal{\hat H}}_0}\tau }},
	\end{align*}
	where the Hamiltonians ${\mathcal{\hat H}_0}$, ${\mathcal{\hat V}_1}$, ${\mathcal{\hat V}_2}$ and $\hat {V}$ are defined by expressions \eqref{eq21} and \eqref{eq31}--\eqref{eq40}, \eqref{eq29}, \eqref{eq30}.
	In the evolution equation \eqref{eq46}, it is taken into account that $\mathcal{L}_{{\lambda _1},{\lambda _2}}^{(0)}\left( {{{\mathbf{k}}_1},{{\mathbf{k}}_2};f,n} \right) = 0$, since the density matrix operator ${\hat n_{\lambda \lambda '}}\left( {{\mathbf{k}},{\mathbf{k'}}} \right)$ commutes with the Hamiltonian ${\mathcal{\hat H}_0}$.
	
	Thus, the problem of deriving kinetic equations for the system of photons and atoms of low-temperature gases is reduced to calculating traces in expressions \eqref{eq45}, \eqref{eq46}, taking into account definitions \eqref{eq41}, \eqref{eq42}.

	\section{Coupled system of kinetic equations for a low-temperature gas of hydrogen-like atoms and photons}
	
	However, before proceeding directly to the calculation of the collision integrals \eqref{eq45}, \eqref{eq46}, we should draw attention to the individual terms that comprise them.
	So far, we have spoken generally about weak-interaction perturbation theory --- referring to the leading, first, or second order perturbation theory --- thereby implicitly assuming that the matrix elements of the Hamiltonians ${\mathcal{\hat V}_1}$, ${\mathcal{\hat V}_2}$ and $\hat V$ are of the same order of smallness.
	That is, we have not yet compared the characteristic parameters of their smallness with one another.
	A formal measure of smallness in quantum electrodynamics can be the elementary charge $e$.
	In fact, we refer to the fine-structure constant $\alpha  = \frac{e^2}{\hbar c} \sim \frac{1}{137}$.
	However, it is standard practice in quantum electrodynamics calculations to set both the Planck constant $\hbar $ and the speed of light in vacuum $c$ equal to unity, $\hbar  = 1$, $c = 1$ --- given that the actual dependence on these quantities can easily be restored in the final results; hence it follows that the elementary charge can be regarded as the smallness parameter.
	We have also noted that we set $\hbar = 1$ in our calculations.
	Therefore, we could also treat the elementary charge as the smallness parameter.
	With respect to this parameter, the components of the Hamiltonian of the system ${\mathcal{\hat V}_1}$, ${\mathcal{\hat V}_2}$ and $\hat V$ are different.
	Indeed, it follows from expressions \eqref{eq22}--\eqref{eq40} that the Hamiltonians ${\mathcal{\hat V}_2}$ and $\hat V$ are proportional to ${e^2}$, whereas ${\mathcal{\hat V}_1}$ is proportional to $e$.
	That is, we could implement a formal perturbation theory with respect to this parameter $e$.
	In fact, such a perturbation theory would be fully justified.
	Incidentally, it was applied in \cite{18} to a similar problem of establishing the equilibrium between photons and atoms, as mentioned above.
	We also use this perturbation theory in what follows.
	A specific justification for the validity of this theory, which is more transparent from a physical perspective, is provided in Appendix~\ref{appendixB}.
	
	Thus if, in deriving the kinetic equations, we are interested in the first order of the aforementioned formal perturbation theory, then we must calculate the components $\mathcal{L}_{{\alpha _1},{\alpha _2}}^{(0)}\left( {{{\mathbf{p}}_1},{{\mathbf{p}}_2};f,n} \right)$, $\mathcal{L}_{{\alpha _1},{\alpha _2}}^{(1)}\left( {{{\mathbf{p}}_1},{{\mathbf{p}}_2};f,n} \right)$, $L_{{\alpha _1},{\alpha _2}}^{(1)}\left( {{{\mathbf{p}}_1},{{\mathbf{p}}_2};f,n} \right)$, $L_{{\lambda _1},{\lambda _2}}^{(1)}\left( {{{\mathbf{k}}_1},{{\mathbf{k}}_2};f,n} \right)$ using the formulas given in \eqref{eq45}, \eqref{eq46}. 
	As for the collision integrals $L_{{\alpha _1},{\alpha _2}}^{(2)}\left( {{{\mathbf{p}}_1},{{\mathbf{p}}_2};f,n} \right)$, $L_{{\lambda _1},{\lambda _2}}^{(2)}\left( {{{\mathbf{k}}_1},{{\mathbf{k}}_2};f,n} \right)$, to obtain them within the same perturbation theory approximation (first order in the fine-structure constant), it is sufficient to retain in \eqref{eq45}, \eqref{eq46} only the terms quadratic in ${\mathcal{\hat V}_1}$; see also \cite{18-1,18}.
	\begin{equation}\label{eq47}
		L_{{\alpha _1},{\alpha _2}}^{(2)}\left( {{{\mathbf{p}}_1},{{\mathbf{p}}_2};f,n} \right) =  - \int\limits_{ - \infty }^0 {\rd\tau } {\re^{\eta \tau }}\operatorname {Sp} {\rho ^{(0)}}(f,n)\left[ {{{\mathcal{\hat V}}_1}\left( \tau  \right),\left[ {{{\mathcal{\hat V}}_1},{{\hat f}_{{\alpha _1}{\alpha _2}}}\left( {{{\mathbf{p}}_1},{{\mathbf{p}}_2}} \right)} \right]} \right], \quad \eta \to 0,
	\end{equation}
	\begin{equation}\label{eq48}
		L_{{\lambda _1},{\lambda _2}}^{(2)}\left( {{{\mathbf{k}}_1},{{\mathbf{k}}_2};f,n} \right) =  - \int\limits_{ - \infty }^0 {\rd\tau } {\re^{\eta \tau }}\operatorname {Sp} {\rho ^{(0)}}(f,n)\left[ {{{\mathcal{\hat V}}_1}\left( \tau  \right),\left[ {{{\mathcal{\hat V}}_1},{{\hat n}_{{\lambda _1}{\lambda _2}}}\left( {{{\mathbf{k}}_1},{{\mathbf{k}}_2}} \right)} \right]} \right].
	\end{equation}
	
	The reason why the terms containing $L_{{\alpha _1},{\alpha _2}}^{(1)}\left( {{{\mathbf{p}}_1},{{\mathbf{p}}_2};f,n} \right)$, $L_{{\lambda _1},{\lambda _2}}^{(1)}\left( {{{\mathbf{k}}_1},{{\mathbf{k}}_2};f,n} \right)$ must be neglected in $L_{{\alpha _1},{\alpha _2}}^{(2)}\left( {{{\mathbf{p}}_1},{{\mathbf{p}}_2};f,n} \right)$, $L_{{\lambda _1},{\lambda _2}}^{(2)}\left( {{{\mathbf{k}}_1},{{\mathbf{k}}_2};f,n} \right)$ within this approximation when proceeding to \eqref{eq47} and \eqref{eq48} will become clearer shortly.
	
	Let us now return to the calculation of quantities $\mathcal{L}_{{\alpha _1},{\alpha _2}}^{(0)}\left( {{{\mathbf{p}}_1},{{\mathbf{p}}_2};f,n} \right)$, $\mathcal{L}_{{\alpha _1},{\alpha _2}}^{(1)}\left( {{{\mathbf{p}}_1},{{\mathbf{p}}_2};f,n} \right)$, and $L_{{\alpha _1},{\alpha _2}}^{(1)}\left( {{{\mathbf{p}}_1},{{\mathbf{p}}_2};f,n} \right)$, $L_{{\alpha _1},{\alpha _2}}^{(2)}\left( {{{\mathbf{p}}_1},{{\mathbf{p}}_2};f,n} \right)$, $L_{{\lambda _1},{\lambda _2}}^{(2)}\left( {{{\mathbf{k}}_1},{{\mathbf{k}}_2};f,n} \right)$.
	The fundamental mechanisms, techniques, and details for calculating traces of double commutators of particle creation and annihilation operators using Wick's rules for single-component systems are presented in \cite{18}.
	However, for the multicomponent system studied in the present work, the methodology outlined in \cite{18}  cannot be directly applied to calculate the average values of the commutators in all expressions \eqref{eq46}--\eqref{eq48}.
	We provide the details and specific features of such calculations in Appendix~\ref{appendixA}.
	
	Let us start by calculating the quantities $\mathcal{L}_{{\alpha _1},{\alpha _2}}^{(0)}\left( {{{\mathbf{p}}_1},{{\mathbf{p}}_2};f,n} \right)$, $\mathcal{L}_{{\alpha _1},{\alpha _2}}^{(1)}\left( {{{\mathbf{p}}_1},{{\mathbf{p}}_2};f,n} \right)$, $L_{{\alpha _1},{\alpha _2}}^{(1)}\left( {{{\mathbf{p}}_1},{{\mathbf{p}}_2};f,n} \right)$.
	First of all, note that $\mathcal{L}_{{\alpha _1},{\alpha _2}}^{(0)}\left( {{{\mathbf{p}}_1},{{\mathbf{p}}_2};f,n} \right)$, $\mathcal{L}_{{\alpha _1},{\alpha _2}}^{(1)}\left( {{{\mathbf{p}}_1},{{\mathbf{p}}_2};f,n} \right)$ have already been calculated several times, see \cite{6, 18, 19}, as well as formulas \eqref{eq11}, \eqref{eq12}.
	Their sum can be written in the following form
	\begin{equation}\label{eq49}
		\mathcal{L}_{{\alpha _1},{\alpha _2}}^{(0)}\left( {{{\mathbf{p}}_1},{{\mathbf{p}}_2};f,n} \right) + \mathcal{L}_{{\alpha _1},{\alpha _2}}^{(1)}\left( {{{\mathbf{p}}_1},{{\mathbf{p}}_2};f,n} \right) =  - \ri{\left[ {\varepsilon \left( {f,n} \right),f} \right]_{{\alpha _1}{\alpha _2}}}\left( {{{\mathbf{p}}_1},{{\mathbf{p}}_2}} \right),
	\end{equation}
	where
	\begin{align}
		{\varepsilon _{{\alpha _1},{\alpha _2}}}\left( {{{\mathbf{p}}_1},{{\mathbf{p}}_2};f,n} \right) &\equiv {\varepsilon _{{\alpha _1},{\alpha _2}}}\left( {{{\mathbf{p}}_1},{{\mathbf{p}}_2};f} \right) = {\varepsilon _{{\alpha _1}}}\left( {{{\mathbf{p}}_1}} \right){\delta _{{\alpha _1} {\alpha _2}}}\Delta \left( {{{\mathbf{p}}_1} - {{\mathbf{p}}_2}} \right) \nonumber \\
	&	+ \frac{1}{V}\sum\limits_{{{\alpha '}_1}{{\alpha '}_2}} {\sum\limits_{{{{\mathbf{p'}}}_1}{{{\mathbf{p'}}}_2}} {{\Phi _{{\alpha _1}{{\alpha '}_1};{{\alpha '}_2}{\alpha _2}}}\left( {{{\mathbf{p}}_1},{{{\mathbf{p'}}}_1};{{{\mathbf{p'}}}_2},{{\mathbf{p}}_2}} \right)} } {f_{{{\alpha '}_2}{{\alpha '}_1}}}\left( {{{{\mathbf{p'}}}_2},{{{\mathbf{p'}}}_1}} \right),\nonumber\\
	&	{\left[ {\varepsilon \left( {f,n} \right),f} \right]_{{\alpha _1}{\alpha _2}}}\left( {{{\mathbf{p}}_1},{{\mathbf{p}}_2}} \right)  \nonumber\\
	&=\sum\limits_\alpha  {\sum\limits_{\mathbf{p}} {\left\{ {{\varepsilon _{{\alpha _1},\alpha }}\left( {{{\mathbf{p}}_1},{\mathbf{p}};f} \right){f_{\alpha {\alpha _2}}}\left( {{\mathbf{p}},{{\mathbf{p}}_2}} \right) - {f_{{\alpha _1}\alpha }}\left( {{{\mathbf{p}}_1},{\mathbf{p}}} \right){\varepsilon _{\alpha, {\alpha _2}}}\left( {{\mathbf{p}},{{\mathbf{p}}_2};f} \right)} \right\}} },\label{eq50}
	\end{align}
	and the single-particle density functions ${f_{{\alpha _1},{\alpha _2}}}\left( {{{\mathbf{p}}_1},{{\mathbf{p}}_2}} \right)$ are defined by expressions \eqref{eq41}.
	
	It is easy to see that the quantity ${\varepsilon _{{\alpha _1},{\alpha _2}}}\left( {{{\mathbf{p}}_1},{{\mathbf{p}}_2};f,n} \right)$ in \eqref{eq49}, \eqref{eq50} is the quasiparticle energy tensor in the mean-field approximation in the momentum representation.
	That is, this refers to a field representing the average influence of all other atoms in the system on an atom in a certain quantum-mechanical state.
	As previously noted, this mean field, being of the first order in the interatomic interaction, is of the first order in the fine-structure constant; that is, it is proportional to the square of the elementary charge (see above).
	Therefore, the contribution to the integrand of $L_{{\alpha _1},{\alpha _2}}^{(2)}\left( {{{\mathbf{p}}_1},{{\mathbf{p}}_2};f,n} \right)$ in equation \eqref{eq45} can be neglected compared to the contributions from the operator ${\mathcal{\hat V}_1}$. 
	This point was already addressed above during the justification of formula \eqref{eq47}.
	
	Let us now turn to the calculation of the quantity $L_{{\alpha _1},{\alpha _2}}^{(1)}\left( {{{\mathbf{p}}_1},{{\mathbf{p}}_2};f,n} \right)$ from \eqref{eq45}.
	As can be easily verified, the contribution of the operator ${\mathcal{\hat V}_1}$ to this quantity is zero, since the commutator $\left[ {{{\mathcal{\hat V}}_1},{{\hat f}_{{\alpha _1}{\alpha _2}}}\left( {{{\mathbf{p}}_1},{{\mathbf{p}}_2}} \right)} \right]$ contains, in accordance with definitions \eqref{eq32} and \eqref{eq41}, single operators $\hat C_\lambda ^ + \left( {\mathbf{k}} \right)$ or ${\hat C_\lambda }\left( {\mathbf{k}} \right)$, the average value of each with the density operator $\rho _{\mathrm{ph}}^{(0)}\left( n \right)$ is equal to zero; see, in this context, e.g., \cite{18}:
	\begin{equation}\label{eq51}
		\operatorname {Sp}\rho _{\mathrm{ph}}^{(0)}\left( n \right)\hat C_\lambda ^ + \left( {\mathbf{k}} \right) = 0,\quad		\operatorname {Sp}\rho _{\mathrm{ph}}^{(0)}\left( n \right){\hat C_\lambda }\left( {\mathbf{k}} \right) = 0.
	\end{equation}
	
	Thus, it remains to calculate the quantity $L_{{\alpha _1},{\alpha _2}}^{(1)}\left( {{{\mathbf{p}}_1},{{\mathbf{p}}_2};f,n} \right)$ based on the following expression
	\begin{equation}\label{eq52}
		L_{{\alpha _1},{\alpha _2}}^{(1)}\left( {{{\mathbf{p}}_1},{{\mathbf{p}}_2};f,n} \right) = \ri\operatorname {Sp} {\rho ^{(0)}}\left( {f,n} \right)\left[ {{{\mathcal{\hat V}}_2},{{\hat f}_{{\alpha _1}{\alpha _2}}}\left( {{{\mathbf{p}}_1},{{\mathbf{p}}_2}} \right)} \right].
	\end{equation}
	
	The result of the calculations can be presented in the form:
	\begin{align}
	&	L_{{\alpha _1}, {\alpha _2}}^{(1)}\left( {{{\mathbf{p}}_1},{{\mathbf{p}}_2};f} \right) = \ri\operatorname {Sp} {\rho ^{(0)}}\left( {f,n} \right)\left[ {{{\mathcal{\hat V}}_2},\hat \eta _{{\alpha _2}}^ + \left( {{{\mathbf{p}}_2}} \right){{\hat \eta }_{{\alpha _1}}}\left( {{{\mathbf{p}}_1}} \right)} \right] \nonumber\\
		&= \ri\sum\limits_{\lambda ,\lambda ',{\mathbf{k}},{\mathbf{k'}}} {\sum\limits_{{\mathbf{p}},{\mathbf{p'}}} {\sum\limits_{\alpha ,\alpha '} {{G_{\alpha ,\alpha ',\lambda ,\lambda '}}\left( {{\mathbf{p}} - {\mathbf{p'}},{\mathbf{k}},{\mathbf{k'}}} \right)} } }  \nonumber\\
		&\times \left\{ {{f_{{\alpha _1}\alpha }}\left( {{{\mathbf{p}}_1},{\mathbf{p}}} \right){\delta _{\alpha '{\alpha _2}}}\Delta \left( {{\mathbf{p'}} - {{\mathbf{p}}_2}} \right) - {f_{\alpha '{\alpha _2}}}\left( {{\mathbf{p'}},{{\mathbf{p}}_2}} \right){\delta _{{\alpha _1}\alpha }}\Delta \left( {{{\mathbf{p}}_1} - {\mathbf{p}}} \right)} \right\} \nonumber\\
	&	\times \left\{ {{n_{\lambda \lambda '}}\left( {{\mathbf{k}},{\mathbf{k'}}} \right)\Delta \left( {{\mathbf{k}} - {\mathbf{k'}} + {\mathbf{p'}} - {\mathbf{p}}} \right) + {n_{\lambda '\lambda }}\left( {{\mathbf{k'}},{\mathbf{k}}} \right)\Delta \left( {{\mathbf{k}} - {\mathbf{k'}} - {\mathbf{p'}} + {\mathbf{p}}} \right)} \right\},\label{eq53}
	\end{align}
	where the quantity ${G_{\alpha ,\alpha ',\lambda ,\lambda '}}\left( {{\mathbf{p}} - {\mathbf{p'}},{\mathbf{k}},{\mathbf{k'}}} \right)$ is defined by the expression \eqref{eq39}.
	In deriving \eqref{eq53}, it was taken into account that, similarly to \eqref{eq51}, the average values of operators of the type $\hat C_\lambda ^ + \left( {\mathbf{k}} \right)\hat C_{\lambda '}^ + \left( {{\mathbf{k'}}} \right)$, ${\hat C_\lambda }\left( {\mathbf{k}} \right){\hat C_{\lambda '}}\left( {{\mathbf{k'}}} \right)$ with the density operator $\rho _{\mathrm{ph}}^{(0)}\left( n \right)$ are equal to zero
	\begin{equation}\label{eq54}
		\operatorname {Sp}\rho _{\mathrm{ph}}^{(0)}\left( n \right)\hat C_\lambda ^ + \left( {\mathbf{k}} \right)\hat C_{\lambda '}^ + \left( {{\mathbf{k'}}} \right) = 0,\quad	\operatorname {Sp}\rho _{\mathrm{ph}}^{(0)}\left( n \right){\hat C_\lambda }\left( {\mathbf{k}} \right){\hat C_{\lambda '}}\left( {{\mathbf{k'}}} \right) = 0
	\end{equation}
	(see, in this context, e.g., \cite{18}).
	Recall that according to \eqref{eq39}, the quantity ${G_{\alpha ,\alpha ',\lambda ,\lambda '}}\left( {{\mathbf{p}} - {\mathbf{p'}},{\mathbf{k}},{\mathbf{k'}}} \right)$ is also quadratic in the elementary charge, i.e., in the fine-structure constant.
	This is precisely what allows us to neglect this term in \eqref{eq46} when proceeding to expression \eqref{eq48}.
	Furthermore, additional justification for this can be found in Appendix~\ref{appendixB}.
	
	Let us now turn to the expression for $L_{{\lambda _1},{\lambda _2}}^{(1)}\left( {{{\mathbf{k}}_1},{{\mathbf{k}}_2};f,n} \right)$ in formulas  \eqref{eq46}.
	One can verify by direct calculation that
	\begin{equation}\label{eq55}
		\operatorname {Sp} {\rho ^{(0)}}(f,n)\left[ {{{\mathcal{\hat V}}_1},{{\hat n}_{\lambda \lambda '}}\left( {{\mathbf{k}},{\mathbf{k'}}} \right)} \right] = 0
	\end{equation}
	for reasons given in formulas \eqref{eq54}, since, after calculating the commutator in \eqref{eq55}, the photon creation and annihilation operators remain only in combinations of the type $\hat C_\lambda ^ + \left( {\mathbf{k}} \right)\hat C_{\lambda '}^ + \left( {{\mathbf{k'}}} \right)$ or ${\hat C_\lambda }\left( {\mathbf{k}} \right){\hat C_{\lambda '}}\left( {{\mathbf{k'}}} \right)$.
	Then the calculation of the term $L_{{\lambda _1},{\lambda _2}}^{(1)}\left( {{{\mathbf{k}}_1},{{\mathbf{k}}_2};f,n} \right)$ in \eqref{eq46} is reduced to calculating the expression
	\begin{equation}\label{eq56}
	 	L_{{\lambda _1},{\lambda _2}}^{(1)}\left( {{{\mathbf{k}}_1},{{\mathbf{k}}_2};f,n} \right) = \ri\operatorname {Sp} {\rho ^{(0)}}(f,n)\left[ {{{\mathcal{\hat V}}_2},{{\hat n}_{\lambda_{1} \lambda _{2}}}\left( {{\mathbf{k}_{1}},{\mathbf{k}_{2}}} \right)} \right].
	\end{equation}
	 
	The result of such calculations can be written in the form:
	\begin{align}
	 &	L_{{\lambda _1}, {\lambda _2}}^{(1)}\left( {{{\mathbf{k}}_1},{{\mathbf{k}}_2};f,n} \right) = \ri\operatorname {Sp} {\rho ^{(0)}}\left( {f,n} \right)\left[ {{{\mathcal{\hat V}}_2},\hat C_{{\lambda _2}}^ + \left( {{{\mathbf{k}}_2}} \right){{\hat C}_{{\lambda _1}}}\left( {{{\mathbf{k}}_1}} \right)} \right]  \nonumber\\
	 &	= \ri\sum\limits_{\lambda ,\lambda ',{\mathbf{k}},{\mathbf{k'}}} {\sum\limits_{{\mathbf{p}},{\mathbf{p'}}} {\sum\limits_{\alpha ,\alpha '} {{G_{\alpha ,\alpha ',\lambda ,\lambda '}}\left( {{\mathbf{p}} - {\mathbf{p'}},{\mathbf{k}},{\mathbf{k'}}} \right){f_{\alpha '\alpha }}\left( {{\mathbf{p'}},{\mathbf{p}}} \right)} } } \nonumber\\
	 &	\times \left\{ {\left( {{n_{{\lambda _1}\lambda '}}\left( {{{\mathbf{k}}_1},{\mathbf{k'}}} \right){\delta _{\lambda {\lambda _2}}}\Delta \left( {{\mathbf{k}} - {{\mathbf{k}}_2}} \right) - {n_{\lambda {\lambda _2}}}\left( {{\mathbf{k}},{{\mathbf{k}}_2}} \right){\delta _{{\lambda _1}\lambda '}}\Delta \left( {{{\mathbf{k}}_1} - {\mathbf{k'}}} \right)} \right)} \right.\Delta \left( {{\mathbf{k}} - {\mathbf{k'}} - {\mathbf{p'}} + {\mathbf{p}}} \right)  \nonumber\\
	 &	\left. { + \left( {{n_{{\lambda _1}\lambda }}\left( {{{\mathbf{k}}_1},{\mathbf{k}}} \right){\delta _{\lambda '{\lambda _2}}}\Delta \left( {{\mathbf{k'}} - {{\mathbf{k}}_2}} \right) - {n_{\lambda '{\lambda _2}}}\left( {{\mathbf{k'}},{{\mathbf{k}}_2}} \right){\delta _{\lambda {\lambda _1}}}\Delta \left( {{\mathbf{k}} - {{\mathbf{k}}_1}} \right)} \right)\Delta \left( {{\mathbf{k}} - {\mathbf{k'}} + {\mathbf{p'}} - {\mathbf{p}}} \right)} \right\}.\label{eq57}
	\end{align}
	 
	As can be seen from \eqref{eq57}, this quantity is proportional to $e^{2}$, which, in turn, follows from the explicit form of the tensor function ${G_{\alpha ,\alpha ',\lambda ,\lambda '}}\left( {{\mathbf{p}} - {\mathbf{p'}},{\mathbf{k}},{\mathbf{k'}}} \right)$.
	This fact allows us to neglect the term $L_{{\lambda _1}{\lambda _2}}^{(1)}\left( {{{\mathbf{k}}_1},{{\mathbf{k}}_2};f} \right)$ in the integrand of \eqref{eq46} and proceed to \eqref{eq48} (see also Appendix~\ref{appendixB}).
	 
	To obtain the final form of the coupled system of equations for quantum-gas atoms and radiation within interaction perturbation theory, accurate to first order in the fine-structure constant, it remains to calculate the collision integrals $L_{{\alpha _1},{\alpha _2}}^{(2)}\left( {{{\mathbf{p}}_1},{{\mathbf{p}}_2};f,n} \right)$, $L_{{\lambda _1},{\lambda _2}}^{(2)}\left( {{{\mathbf{k}}_1},{{\mathbf{k}}_2};f,n} \right)$ in the form given by formulas \eqref{eq47}, \eqref{eq48}.
	 
	First of all, we note that due to the relations
	\begin{align}
	 	{\re^{\ri{{\mathcal{\hat H}}_0}\tau }}\hat \eta _\alpha ^ + \left( {\mathbf{p}} \right){\re^{ - \ri{{\mathcal{\hat H}}_0}\tau }} = {\re^{\ri {\varepsilon _\alpha}\left( {\mathbf{p}} \right)\tau }}\hat \eta _\alpha ^ + \left( {\mathbf{p}} \right),\quad	{\re^{\ri{{\mathcal{\hat H}}_0}\tau }}{\hat \eta _\alpha }\left( {\mathbf{p}} \right){\re^{ - \ri{{\mathcal{\hat H}}_0}\tau }} = {\re^{ - \ri{\varepsilon _\alpha}\left( {\mathbf{p}} \right)\tau }}{\hat \eta _\alpha }\left( {\mathbf{p}} \right),\nonumber\\
	 	{\re^{\ri{{\mathcal{\hat H}}_0}\tau }}\hat C_\lambda ^ + \left( {\mathbf{k}} \right){\re^{ - \ri{{\mathcal{\hat H}}_0}\tau }} = {\re^{\ri\omega \left( k \right)\tau }}\hat C_\lambda ^ + \left( {\mathbf{k}} \right),\quad	{\re^{\ri{{\mathcal{\hat H}}_0}\tau }}{\hat C_\lambda }\left( {\mathbf{k}} \right)\re^{-\ri{{\mathcal{\hat H}}_0}\tau } = {\re^{ - \ri\omega \left( k \right)\tau }}{\hat C_\lambda }\left( {\mathbf{k}} \right),\label{eq58}
	\end{align}
	the Hamiltonian ${\mathcal{\hat V}_1}\left( \tau  \right) = {\re^{\ri{{\mathcal{\hat H}}_0}\tau }}{\mathcal{\hat V}_1}{\re^{ - \ri{{\mathcal{\hat H}}_0}\tau }}$ can be expressed, using definition \eqref{eq32}, in the form:
	\begin{align}
	 	&{\mathcal{\hat V}_1}\left( \tau  \right) = \sum\limits_{\lambda ' = 1}^2 {\sum\limits_{{\mathbf{k'}},{\mathbf{p'}}} {\sum\limits_{\alpha ',\beta '} {\left\{ {{\re^{\ri\tau \left( {{\varepsilon _{\alpha '}}\left( {{\mathbf{p'}}} \right) - {\varepsilon _{\beta '}}\left( {{\mathbf{p'}} + {\mathbf{k'}}} \right) + \omega \left( {{\mathbf{k'}}} \right)} \right)}}{F_{\alpha ',\beta ',\lambda '}}\left( {{\mathbf{p'}},{\mathbf{k'}}} \right)\hat \eta _{\alpha '}^ + \left( {{\mathbf{p'}}} \right){{\hat \eta }_{\beta '}}\left( {{\mathbf{p'}} + {\mathbf{k'}}} \right)\hat C_{\lambda '}^ + \left( {{\mathbf{k'}}} \right)  } \right.} } } \nonumber\\
	 &	+ {\re^{ - \ri\tau \left( {{\varepsilon _{\alpha '}}\left( {{\mathbf{p'}}} \right) - {\varepsilon _{\beta '}}\left( {{\mathbf{p'}} + {\mathbf{k'}}} \right) + \omega \left( {{\mathbf{k'}}} \right)} \right)}}\left. {{F_{\beta ',\alpha ',\lambda '}}\left( {{\mathbf{p'}}, - {\mathbf{k'}}} \right)\hat \eta _{\beta '}^ + \left( {{\mathbf{p'}} + {\mathbf{k'}}} \right){{\hat \eta }_{\alpha '}}\left( {{\mathbf{p'}}} \right){{\hat C}_{\lambda '}}\left( {{\mathbf{k'}}} \right)} \right\}.\label{eq59}
	\end{align}
	 
	Using the expressions \eqref{eq32}, \eqref{eq59}, the definitions \eqref{eq41}, \eqref{eq42}, as well as the commutation relations \eqref{eq18}, \eqref{eq19}, we arrive at the following representation for the double commutator in \eqref{eq47}:
	\begin{align}
	 	&\left[ {{{\mathcal{\hat V}}_1}\left( \tau  \right),\left[ {{{\mathcal{\hat V}}_1},{{\hat f}_{{\alpha _1}{\alpha _2}}}\left( {{{\mathbf{p}}_1},{{\mathbf{p}}_2}} \right)} \right]} \right] \equiv \left[ {{{\mathcal{\hat V}}_1}\left( \tau  \right),\left[ {{{\mathcal{\hat V}}_1},\hat \eta _{{\alpha _2}}^ + \left( {{{\mathbf{p}}_2}} \right){{\hat \eta }_{{\alpha _1}}}\left( {{{\mathbf{p}}_1}} \right)} \right]} \right] \nonumber\\
	 	&\Rightarrow \sum\limits_{\lambda  = 1}^2 {\sum\limits_{\mathbf{k}} {\sum\limits_\alpha  {\sum\limits_{\lambda ' = 1}^2 {\sum\limits_{{\mathbf{k'}},{\mathbf{p'}}} {\sum\limits_{\alpha ',\beta '} {{\re^{\ri\tau \left( {{\varepsilon _{\alpha '}}\left( {{\mathbf{p'}}} \right) - {\varepsilon _{\beta '}}\left( {{\mathbf{p'}} + {\mathbf{k'}}} \right) + \omega \left( {{\mathbf{k'}}} \right)} \right)}}{F_{\alpha ,{\alpha _2},\lambda }}\left( {{{\mathbf{p}}_2}, - {\mathbf{k}}} \right){F_{\alpha ',\beta ',\lambda '}}\left( {{\mathbf{p'}},{\mathbf{k'}}} \right)} } } } } }  \nonumber\\
	 	&\times \left[ {\hat \eta _{\alpha '}^ + \left( {{\mathbf{p'}}} \right){{\hat \eta }_{\beta '}}\left( {{\mathbf{p'}} + {\mathbf{k'}}} \right)\hat C_{\lambda '}^ + \left( {{\mathbf{k'}}} \right),\hat \eta _\alpha ^ + \left( {{{\mathbf{p}}_2} + {\mathbf{k}}} \right){{\hat \eta }_{{\alpha _1}}}\left( {{{\mathbf{p}}_1}} \right){{\hat C}_\lambda }\left( {\mathbf{k}} \right)} \right] \nonumber\\
	 &	- \sum\limits_{\lambda  = 1}^2 {\sum\limits_{{\mathbf{k}},{\mathbf{p}}} {\sum\limits_\alpha  {\sum\limits_{\lambda ' = 1}^2 {\sum\limits_{{\mathbf{k'}},{\mathbf{p'}}} {\sum\limits_{\alpha ',\beta '} {{\re^{\ri\tau \left( {{\varepsilon _{\alpha '}}\left( {{\mathbf{p'}}} \right) - {\varepsilon _{\beta '}}\left( {{\mathbf{p'}} + {\mathbf{k'}}} \right) + \omega \left( {{\mathbf{k'}}} \right)} \right)}}{F_{{\alpha _1},\alpha ,\lambda }}\left( {{{\mathbf{p}}_1} - {\mathbf{k}}, - {\mathbf{k}}} \right){F_{\alpha ',\beta ',\lambda '}}\left( {{\mathbf{p'}},{\mathbf{k'}}} \right)  } } } } } }\nonumber\\
	 &	\times \left[ {\hat \eta _{\alpha '}^ + \left( {{\mathbf{p'}}} \right){{\hat \eta }_{\beta '}}\left( {{\mathbf{p'}} + {\mathbf{k'}}} \right)\hat C_{\lambda '}^ + \left( {{\mathbf{k'}}} \right),\hat \eta _{{\alpha _2}}^ + \left( {{{\mathbf{p}}_2}} \right){{\hat \eta }_\alpha }\left( {{{\mathbf{p}}_1} - {\mathbf{k}}} \right){{\hat C}_\lambda }\left( {\mathbf{k}} \right)} \right]\nonumber\\
	 	&+ \sum\limits_{\lambda  = 1}^2 {\sum\limits_{\mathbf{k}} {\sum\limits_\alpha  {\sum\limits_{\lambda ' = 1}^2 {\sum\limits_{{\mathbf{k'}},{\mathbf{p'}}} {\sum\limits_{\alpha ',\beta '} {{\re^{ - \ri\tau \left( {{\varepsilon _{\alpha '}}\left( {{\mathbf{p'}}} \right) - {\varepsilon _{\beta '}}\left( {{\mathbf{p'}} + {\mathbf{k'}}} \right) + \omega \left( {{\mathbf{k'}}} \right)} \right)}}{F_{\alpha ,{\alpha _2},\lambda }}\left( {{{\mathbf{p}}_2} - {\mathbf{k}},{\mathbf{k}}} \right){F_{\beta ',\alpha ',\lambda '}}\left( {{\mathbf{p'}}, - {\mathbf{k'}}} \right)  } } } } } }\nonumber\\
	 &	\times \left[ {\hat \eta _{\beta '}^ + \left( {{\mathbf{p'}} + {\mathbf{k'}}} \right){{\hat \eta }_{\alpha '}}\left( {{\mathbf{p'}}} \right){{\hat C}_{\lambda '}}\left( {{\mathbf{k'}}} \right),\hat \eta _\alpha ^ + \left( {{{\mathbf{p}}_2} - {\mathbf{k}}} \right){{\hat \eta }_{{\alpha _1}}}\left( {{{\mathbf{p}}_1}} \right)\hat C_\lambda ^ + \left( {\mathbf{k}} \right)} \right] \nonumber\\
	 &	- \sum\limits_{\lambda  = 1}^2 {\sum\limits_{\mathbf{k}} {\sum\limits_\alpha  {\sum\limits_{\lambda ' = 1}^2 {\sum\limits_{{\mathbf{k'}},{\mathbf{p'}}} {\sum\limits_{\alpha ',\beta '} {{\re^{ - \ri\tau \left( {{\varepsilon _{\alpha '}}\left( {{\mathbf{p'}}} \right) - {\varepsilon _{\beta '}}\left( {{\mathbf{p'}} + {\mathbf{k'}}} \right) + \omega \left( {{\mathbf{k'}}} \right)} \right)}}{F_{{\alpha _1},\alpha ,\lambda }}\left( {{{\mathbf{p}}_1},{\mathbf{k}}} \right){F_{\beta ',\alpha ',\lambda '}}\left( {{\mathbf{p'}}, - {\mathbf{k'}}} \right)  } } } } } }\nonumber\\
	 &	\times \left[ {\hat \eta _{\beta '}^ + \left( {{\mathbf{p'}} + {\mathbf{k'}}} \right){{\hat \eta }_{\alpha '}}\left( {{\mathbf{p'}}} \right){{\hat C}_{\lambda '}}\left( {{\mathbf{k'}}} \right),\hat \eta _{{\alpha _2}}^ + \left( {{{\mathbf{p}}_2}} \right){{\hat \eta }_\alpha }\left( {{{\mathbf{p}}_1} + {\mathbf{k}}} \right)\hat C_\lambda ^ + \left( {\mathbf{k}} \right)} \right]\label{eq60}
	\end{align}
	and the following expression for the double commutator in \eqref{eq48}:
	\begin{align}
	 &	\left[ {{{\mathcal{\hat V}}_1}\left( \tau  \right),\left[ {{{\mathcal{\hat V}}_1},{{\hat n}_{{\lambda _1}{\lambda _2}}}\left( {{{\mathbf{k}}_1},{{\mathbf{k}}_2}} \right)} \right]} \right] \equiv \left[ {{{\mathcal{\hat V}}_1}\left( \tau  \right),\left[ {{{\mathcal{\hat V}}_1},\hat C_{{\lambda _2}}^ + \left( {{{\mathbf{k}}_2}} \right){{\hat C}_{{\lambda _1}}}\left( {{{\mathbf{k}}_1}} \right)} \right]} \right] \nonumber\\
	 &	\Rightarrow \sum\limits_{\lambda ' = 1}^2 {\sum\limits_{{\mathbf{k'}},{\mathbf{p}},{\mathbf{p'}}} {\sum\limits_{\alpha ',\beta ',\alpha ,\beta } {{\re^{\ri\tau \left( {{\varepsilon _{\alpha '}}\left( {{\mathbf{p'}}} \right) - {\varepsilon _{\beta '}}\left( {{\mathbf{p'}} + {\mathbf{k'}}} \right) + \omega \left( {{\mathbf{k'}}} \right)} \right)}}{F_{\alpha ',\beta ',\lambda '}}\left( {{\mathbf{p'}},{\mathbf{k'}}} \right){F_{\beta ,\alpha ,{\lambda _2}}}\left( {{\mathbf{p}}, - {{\mathbf{k}}_2}} \right)  } } }\nonumber\\
	 	&\times \left[ {\hat \eta _{\alpha '}^ + \left( {{\mathbf{p'}}} \right){{\hat \eta }_{\beta '}}\left( {{\mathbf{p'}} + {\mathbf{k'}}} \right)\hat C_{\lambda '}^ + \left( {{\mathbf{k'}}} \right),\hat \eta _\beta ^ + \left( {{\mathbf{p}} + {{\mathbf{k}}_2}} \right){{\hat \eta }_\alpha }\left( {\mathbf{p}} \right){{\hat C}_{{\lambda _1}}}\left( {{{\mathbf{k}}_1}} \right)} \right] \nonumber\\
	 	&- \sum\limits_{\lambda ' = 1}^2 {\sum\limits_{{\mathbf{k'}},{\mathbf{p}},{\mathbf{p'}}} {\sum\limits_{\alpha ',\beta ',\alpha ,\beta } {{\re^{ - \ri\tau \left( {{\varepsilon _{\alpha '}}\left( {{\mathbf{p'}}} \right) - {\varepsilon _{\beta '}}\left( {{\mathbf{p'}} + {\mathbf{k'}}} \right) + \omega \left( {{\mathbf{k'}}} \right)} \right)}}} } } {F_{\beta ',\alpha ',\lambda '}}\left( {{\mathbf{p'}}, - {\mathbf{k'}}} \right){F_{\alpha ,\beta ,{\lambda _1}}}\left( {{\mathbf{p}},{{\mathbf{k}}_1}} \right) \nonumber\\
	 	&\times \left[ {\hat \eta _{\beta '}^ + \left( {{\mathbf{p'}} + {\mathbf{k'}}} \right){{\hat \eta }_{\alpha '}}\left( {{\mathbf{p'}}} \right){{\hat C}_{\lambda '}}\left( {{\mathbf{k'}}} \right),\hat \eta _\alpha ^ + \left( {\mathbf{p}} \right){{\hat \eta }_\beta }\left( {{\mathbf{p}} + {{\mathbf{k}}_1}} \right)\hat C_{{\lambda _2}}^ + \left( {{{\mathbf{k}}_2}} \right)} \right].\label{eq61}
	\end{align}
	 
	Thus, it is evident that to obtain expressions for the collision integrals $L_{{\alpha _1},{\alpha _2}}^{(2)}\left( {{{\mathbf{p}}_1},{{\mathbf{p}}_2};f,n} \right)$ and  $L_{{\lambda _1},{\lambda _2}}^{(2)}\left( {{{\mathbf{k}}_1},{{\mathbf{k}}_2};f,n} \right)$, one must calculate the average values of the commutators in \eqref{eq60}, \eqref{eq61} with the statistical operator ${\rho ^{(0)}}(f,n) = \rho _{\mathrm{ph}}^{(0)}\left( n \right)\rho _{\mathrm{part}}^{(0)}(f)$, see \eqref{eq46}, \eqref{eq47}, \eqref{eq48}.
	In the above expressions \eqref{eq60}, \eqref{eq61}, terms containing creation and annihilation operators in combinations of the type $\hat C_\lambda ^ + \left( {\mathbf{k}} \right)\hat C_{\lambda '}^ + \left( {{\mathbf{k'}}} \right)$, ${\hat C_\lambda }\left( {\mathbf{k}} \right){\hat C_{\lambda '}}\left( {{\mathbf{k'}}} \right)$ have been omitted, as their average values with $\rho _{\mathrm{ph}}^{(0)}\left( n \right)$ are equal to zero, see \eqref{eq54}.
	To highlight this fact, the arrow symbol `$ \Rightarrow $' is used in these expressions instead of the equality sign.
	Examples of calculating averages of the type
	\begin{equation}\label{eq62}
	 	\operatorname{Sp} \rho _{\mathrm{part}}^{(0)}\left(f \right)\rho _{\mathrm{ph}}^{(0)}\left( n \right) \left[ {\hat \eta _{\alpha '}^ + \left( {{\mathbf{p'}}} \right){{\hat \eta }_{\beta '}}\left( {{\mathbf{p'}} + {\mathbf{k'}}} \right)\hat C_{\lambda '}^ + \left( {{\mathbf{k'}}} \right),\hat \eta _\alpha ^ + \left( {{{\mathbf{p}}_2} + {\mathbf{k}}} \right){{\hat \eta }_{{\alpha _1}}}\left( {{{\mathbf{p}}_1}} \right){{\hat C}_\lambda }\left( {\mathbf{k}} \right)} \right]
	\end{equation}
	from \eqref{eq60} or
	\begin{equation}\label{eq63}
	 	\operatorname{Sp} \rho _{\mathrm{part}}^{(0)}(f)\rho _{\mathrm{ph}}^{(0)}\left( n \right)\left[ {\hat \eta _{\alpha '}^ + \left( {{\mathbf{p'}}} \right){{\hat \eta }_{\beta '}}\left( {{\mathbf{p'}} + {\mathbf{k'}}} \right)\hat C_{\lambda '}^ + \left( {{\mathbf{k'}}} \right),\hat \eta _\beta ^ + \left( {{\mathbf{p}} + {{\mathbf{k}}_2}} \right){{\hat \eta }_\alpha }\left( {\mathbf{p}} \right){{\hat C}_{{\lambda _1}}}\left( {{{\mathbf{k}}_1}} \right)} \right]
	\end{equation}
	from \eqref{eq61} are considered in Appendix~\ref{appendixA} [see \eqref{eqA1}--\eqref{eqA12}].
	Here we present the results for \linebreak $L_{{\alpha _1},{\alpha _2}}^{(2)}( {{{\mathbf{p}}_1},{{\mathbf{p}}_2};f,n} )$, $L_{{\lambda _1},{\lambda _2}}^{(2)}\left( {{{\mathbf{k}}_1},{{\mathbf{k}}_2};f,n} \right)$ as functionals of the single-particle density matrices of atoms and photons.
	We begin with the collision integral $L_{{\lambda _1},{\lambda _2}}^{(2)}\left( {{{\mathbf{k}}_1},{{\mathbf{k}}_2};f,n} \right)$, which has a less cumbersome form (see Appendix~\ref{appendixA}):
	\begin{align}
	 &	L_{{\lambda _1},{\lambda _2}}^{(2)}\left( {{{\mathbf{k}}_1},{{\mathbf{k}}_2};f} \right) \nonumber\\
	 &	- \piup \sum\limits_{\lambda ' = 1}^2 {\sum\limits_{{\mathbf{k'}},{\mathbf{p}},{\mathbf{p'}}} {\sum\limits_{\alpha ',\beta ',\alpha ,\beta } {\delta \left( {{\varepsilon _{\alpha '}}\left( {{\mathbf{p'}}} \right) - {\varepsilon _{\beta '}}\left( {{\mathbf{p'}} + {\mathbf{k'}}} \right) + \omega \left( {{\mathbf{k'}}} \right)} \right){F_{\alpha ',\beta ',\lambda '}}\left( {{\mathbf{p'}},{\mathbf{k'}}} \right){F_{\beta ,\alpha ,{\lambda _2}}}\left( {{\mathbf{p}}, - {{\mathbf{k}}_2}} \right)  } } }\nonumber\\
	 	&\times \left\{ {{n_{{\lambda _1}\lambda '}}\left( {{{\mathbf{k}}_1},{\mathbf{k'}}} \right)\left\{ {{f_{\alpha \alpha '}}\left( {{\mathbf{p}},{\mathbf{p'}}} \right){\delta _{\beta \beta '}}\Delta \left( {{\mathbf{p'}} + {\mathbf{k'}} - {\mathbf{p}} - {{\mathbf{k}}_2}} \right) - {\delta _{\alpha \alpha '}}\Delta \left( {{\mathbf{p}} - {\mathbf{p'}}} \right){f_{\beta '\beta }}\left( {{\mathbf{p'}} + {\mathbf{k'}},{\mathbf{p}} + {{\mathbf{k}}_2}} \right)} \right\}} \right. \nonumber\\
	 &	\left. { - {\delta _{\lambda \lambda '}}\Delta \left( {{{\mathbf{k}}_1} - {\mathbf{k'}}} \right){f_{\beta '\beta }}\left( {{\mathbf{p'}} + {\mathbf{k'}},{\mathbf{p}} + {{\mathbf{k}}_2}} \right)\left\{ {{\delta _{\alpha \alpha '}}\Delta \left( {{\mathbf{p}} - {\mathbf{p'}}} \right) + {f_{\alpha \alpha '}}\left( {{\mathbf{p}},{\mathbf{p'}}} \right)} \right\}} \right\} \nonumber\\
	 &	+ \piup \sum\limits_{\lambda ' = 1}^2 {\sum\limits_{{\mathbf{k'}},{\mathbf{p}},{\mathbf{p'}}} {\sum\limits_{\alpha ',\beta ',\alpha ,\beta } {\delta \left( {{\varepsilon _{\alpha '}}\left( {{\mathbf{p'}}} \right) - {\varepsilon _{\beta '}}\left( {{\mathbf{p'}} + {\mathbf{k'}}} \right) + \omega \left( {{\mathbf{k'}}} \right)} \right){F_{\beta ',\alpha ',\lambda '}}\left( {{\mathbf{p'}}, - {\mathbf{k'}}} \right){F_{\alpha ,\beta ,{\lambda _1}}}\left( {{\mathbf{p}},{{\mathbf{k}}_1}} \right)  } } }\nonumber\\
	 	&\times \left\{ {{n_{\lambda '{\lambda _2}}}\left( {{\mathbf{k'}},{{\mathbf{k}}_2}} \right)\left\{ {{f_{\beta \beta '}}\left( {{\mathbf{p}} + {{\mathbf{k}}_1},{\mathbf{p'}} + {\mathbf{k'}}} \right){\delta _{\alpha '\alpha }}\Delta \left( {{\mathbf{p'}} - {\mathbf{p}}} \right) - {f_{\alpha '\alpha }}\left( {{\mathbf{p'}},{\mathbf{p}}} \right){\delta _{\beta \beta '}}\Delta \left( {{\mathbf{p}} + {{\mathbf{k}}_1} - {\mathbf{p'}} - {\mathbf{k'}}} \right)} \right\} } \right.\nonumber\\
	 	&\left. { + {\delta _{\lambda '{\lambda _2}}}\Delta \left( {{\mathbf{k'}} - {{\mathbf{k}}_2}} \right){f_{\beta \beta '}}\left( {{\mathbf{p}} + {{\mathbf{k}}_1},{\mathbf{p'}} + {\mathbf{k'}}} \right)\left\{ {{\delta _{\alpha '\alpha }}\Delta \left( {{\mathbf{p'}} - {\mathbf{p}}} \right) + {f_{\alpha '\alpha }}\left( {{\mathbf{p'}},{\mathbf{p}}} \right)} \right\}} \right\},
	 	\label{eq64}
	\end{align}
	where 
	\allowdisplaybreaks
	\begin{align}
		\delta \left( {{\varepsilon _{\alpha '}}\left( {{\mathbf{p'}}} \right) - {\varepsilon _{\beta '}}\left( {{\mathbf{p'}} + {\mathbf{k'}}} \right) + \omega \left( {{\mathbf{k'}}} \right)} \right) &= \frac{{{{\left( {2\piup \hbar } \right)}^3}}}{V}\Delta \left( {{\varepsilon _{\alpha '}}\left( {{\mathbf{p'}}} \right) - {\varepsilon _{\beta '}}\left( {{\mathbf{p'}} + {\mathbf{k'}}} \right) + \omega \left( {{\mathbf{k'}}} \right)} \right)  \nonumber\\
	 &	= {\dfrac{1}{2\piup}}\int\limits_{ - \infty }^\infty  {\rd\tau {\re^{ \pm \ri\tau \left( {{\varepsilon _{\alpha '}}\left( {{\mathbf{p'}}} \right) - {\varepsilon _{\beta '}}\left( {{\mathbf{p'}} + {\mathbf{k'}}} \right) + \omega \left( {{\mathbf{k'}}} \right)} \right)}}}\label{eq65}
	\end{align}
	is a Dirac delta function.
	To arrive at the delta function \eqref{eq65} in the expressions for collision integrals, one must perform the following operations in expressions \eqref{eq47}, \eqref{eq48}, which can be symbolically represented as follows:
	\begin{equation*}
		\int\limits_{ - \infty }^0 {\rd\tau } {\re^{\eta \tau }}A\left( \tau  \right) \to \frac{1}{2}\left( {\int\limits_{ - \infty }^0 {\rd\tau } {\re^{\eta \tau }}A\left( \tau  \right) + \int\limits_0^\infty  {\rd\tau } {\re^{ - \eta \tau }}A\left( { - \tau } \right)} \right).
	\end{equation*}
	 
	Then, arriving at the following expressions
	\begin{align}
	 &	L_{{\lambda _1},{\lambda _2}}^{(2)}\left( {{{\mathbf{k}}_1},{{\mathbf{k}}};f,n} \right) =  - \frac{1}{2}\int\limits_{ - \infty }^0 {\rd\tau } {\re^{\eta \tau }}\operatorname {Sp} {\rho ^{(0)}}(f,n)\left[ {{{\mathcal{\hat V}}_1}\left( \tau  \right),\left[ {{{\mathcal{\hat V}}_1},{{\hat n}_{{\lambda _1}{\lambda _2}}}\left( {{{\mathbf{k}}_1},{{\mathbf{k}}_2}} \right)} \right]} \right] \nonumber\\
	 &	- \frac{1}{2}\int\limits_0^\infty  {\rd\tau } {\re^{ - \eta \tau }}\operatorname {Sp} {\rho ^{(0)}}(f,n)\left[ {{{\mathcal{\hat V}}_1}\left( { - \tau } \right),\left[ {{{\mathcal{\hat V}}_1},{{\hat n}_{{\lambda _1}{\lambda _2}}}\left( {{{\mathbf{k}}_1},{{\mathbf{k}}_2}} \right)} \right]} \right],\nonumber\\
	 &	L_{{\alpha _1}{\alpha _2}}^{(2)}\left( {{{\mathbf{p}}_1},{{\mathbf{p}}_2};f,n} \right) =  - \frac{1}{2}\int\limits_{ - \infty }^0 {\rd\tau } {\re^{\eta \tau }}\operatorname {Sp} {\rho ^{(0)}}(f,n)\left[ {{{\mathcal{\hat V}}_1}\left( \tau  \right),\left[ {{{\mathcal{\hat V}}_1},{{\hat f}_{{\alpha _1}{\alpha _2}}}\left( {{{\mathbf{p}}_1},{{\mathbf{p}}_2}} \right)} \right]} \right] \nonumber\\
	 &	- \frac{1}{2}{\int\limits_{ 0 }^{\infty}} {\rd\tau } {\re^{ - \eta \tau }}\operatorname {Sp} {\rho ^{(0)}}(f,n)\left[ {{{\mathcal{\hat V}}_1}\left( { - \tau } \right),\left[ {{{\mathcal{\hat V}}_1},{{\hat f}_{{\alpha _1}{\alpha _2}}}\left( {{{\mathbf{p}}_1},{{\mathbf{p}}_2}} \right)} \right]} \right]\label{eq66}
	\end{align}
	and using the explicit form of the commutators \eqref{eq60}, \eqref{eq61}, we will understand how the Dirac delta function \eqref{eq65} arises naturally.
	 
	Let us now write down the expression for $L_{{\alpha _1},{\alpha _2}}^{(2)}\left( {{{\mathbf{p}}_1},{{\mathbf{p}}_2};f,n} \right)$ (see Appendix~\ref{appendixA}):
	\begin{align}
	 &	L_{{\alpha _1},{\alpha _2}}^{(2)}\left( {{{\mathbf{p}}_1},{{\mathbf{p}}_2};f,n} \right)  \nonumber\\
	 	&=  - \piup \sum\limits_{\lambda ,\lambda ' = 1}^2 {\sum\limits_{\mathbf{k}} {\sum\limits_\alpha  {\sum\limits_{{\mathbf{k'}},{\mathbf{p'}}} {\sum\limits_{\alpha ',\beta '} {\delta \left( {{\varepsilon _{\alpha '}}\left( {{\mathbf{p'}}} \right) - {\varepsilon _{\beta '}}\left( {{\mathbf{p'}} + {\mathbf{k'}}} \right) + \omega \left( {{\mathbf{k'}}} \right)} \right){F_{\alpha ,{\alpha _2},\lambda }}\left( {{{\mathbf{p}}_2}, - {\mathbf{k}}} \right){F_{\alpha ',\beta ',\lambda '}}\left( {{\mathbf{p'}},{\mathbf{k'}}} \right)} } } } }  \nonumber\\
	 	&\times \left\{ {{f_{\lambda \lambda '}}\left( {{\mathbf{k}},{\mathbf{k'}}} \right)\left\{ {{\delta _{\beta '\alpha }}\Delta \left( {{\mathbf{p'}} + {\mathbf{k'}} - {{\mathbf{p}}_2} - {\mathbf{k}}} \right){f_{{\alpha _1}\alpha '}}\left( {{{\mathbf{p}}_1},{\mathbf{p'}}} \right) - {\delta _{{\alpha _1}\alpha '}}\Delta \left( {{{\mathbf{p}}_1} - {\mathbf{p'}}} \right){f_{\beta '\alpha }}\left( {{\mathbf{p'}} + {\mathbf{k'}},{{\mathbf{p}}_2} + {\mathbf{k}}} \right)} \right\}} \right. \nonumber\\
	 	&\left. { - {\delta _{\lambda \lambda '}}\Delta \left( {{\mathbf{k}} - {\mathbf{k'}}} \right){f_{\beta '\alpha }}\left( {{\mathbf{p'}} + {\mathbf{k'}},{{\mathbf{p}}_2} + {\mathbf{k}}} \right)\left\{ {{\delta _{{\alpha _1}\alpha '}}\Delta \left( {{{\mathbf{p}}_1} - {\mathbf{p'}}} \right) + {f_{{\alpha _1}\alpha '}}\left( {{{\mathbf{p}}_1},{\mathbf{p'}}} \right)} \right\}} \right\} 
	 	\nonumber\\
	 	&+ \piup \sum\limits_{\lambda ,\lambda ' = 1}^2 {\sum\limits_{{\mathbf{k}},{\mathbf{p}}} {\sum\limits_\alpha  {\sum\limits_{{\mathbf{k'}},{\mathbf{p'}}} {\sum\limits_{\alpha ',\beta '} {\delta \left( {{\varepsilon _{\alpha '}}\left( {{\mathbf{p'}}} \right) - {\varepsilon _{\beta '}}\left( {{\mathbf{p'}} + {\mathbf{k'}}} \right) + \omega \left( {{\mathbf{k'}}} \right)} \right){F_{{\alpha _1},\alpha ,\lambda }}\left( {{{\mathbf{p}}_1} - {\mathbf{k}}, - {\mathbf{k}}} \right){F_{\alpha ',\beta ',\lambda '}}\left( {{\mathbf{p'}},{\mathbf{k'}}} \right)  } } } } }\nonumber\\
	 	&\times {f_{\lambda \lambda '}}\left( {{\mathbf{k}},{\mathbf{k'}}} \right)\left\{ {{\delta _{\beta '{\alpha _2}}}\Delta \left( {{\mathbf{p'}} + {\mathbf{k'}} - {{\mathbf{p}}_2}} \right){f_{a\alpha '}}\left( {{{\mathbf{p}}_1} - {\mathbf{k}},{\mathbf{p'}}} \right) - {\delta _{\alpha \alpha '}}\Delta \left( {{{\mathbf{p}}_1} - {\mathbf{k}} - {\mathbf{p'}}} \right){f_{\beta '{\alpha _2}}}\left( {{\mathbf{p'}} + {\mathbf{k'}},{{\mathbf{p}}_2}} \right)} \right\} \nonumber\\
	 &	\left. { - {\delta _{\lambda \lambda '}}\Delta \left( {{\mathbf{k}} - {\mathbf{k'}}} \right){f_{\beta '{\alpha _2}}}\left( {{\mathbf{p'}} + {\mathbf{k'}},{{\mathbf{p}}_2}} \right)\left\{ {{\delta _{\alpha \alpha '}}\Delta \left( {{{\mathbf{p}}_1} - {\mathbf{k}} - {\mathbf{p'}}} \right) + {f_{\alpha \alpha '}}\left( {{{\mathbf{p}}_1} - {\mathbf{k}},{\mathbf{p'}}} \right)} \right\}} \right\} \nonumber\\
	 	&- \piup \sum\limits_{\lambda ,\lambda ' = 1}^2 {\sum\limits_{\mathbf{k}} {\sum\limits_\alpha  {\sum\limits_{{\mathbf{k'}},{\mathbf{p'}}} {\sum\limits_{\alpha ',\beta '} {\delta \left( {{\varepsilon _{\alpha '}}\left( {{\mathbf{p'}}} \right) - {\varepsilon _{\beta '}}\left( {{\mathbf{p'}} + {\mathbf{k'}}} \right) + \omega \left( {{\mathbf{k'}}} \right)} \right){F_{\alpha ,{\alpha _2},\lambda }}\left( {{{\mathbf{p}}_2} - {\mathbf{k}},{\mathbf{k}}} \right){F_{\beta ',\alpha ',\lambda '}}\left( {{\mathbf{p'}}, - {\mathbf{k'}}} \right)  } } } } }\nonumber\\
	 &	\times \left\{ {\left\{ {{\delta _{a'\alpha }}\Delta \left( {{\mathbf{p'}} - {{\mathbf{p}}_2} + {\mathbf{k}}} \right){f_{{\alpha _1}\beta '}}\left( {{{\mathbf{p}}_1},{\mathbf{p'}} + {\mathbf{k'}}} \right) - {\delta _{{\alpha _1}\beta '}}\Delta \left( {{{\mathbf{p}}_1} - {\mathbf{p'}} - {\mathbf{k'}}} \right){f_{\alpha '\alpha }}\left( {{\mathbf{p'}},{{\mathbf{p}}_2} - {\mathbf{k}}} \right)} \right\}{f_{\lambda '\lambda }}\left( {{\mathbf{k'}},{\mathbf{k}}} \right)} \right. \nonumber\\
	 &\left. { + {\delta _{\lambda '\lambda }}\Delta \left( {{\mathbf{k'}} - {\mathbf{k}}} \right){f_{{\alpha _1}\beta '}}\left( {{{\mathbf{p}}_1},{\mathbf{p'}} + {\mathbf{k'}}} \right)\left\{ {{\delta _{a'\alpha }}\Delta \left( {{\mathbf{p'}} - {{\mathbf{p}}_2} + {\mathbf{k}}} \right) + {f_{a'\alpha }}\left( {{\mathbf{p'}},{{\mathbf{p}}_2} - {\mathbf{k}}} \right)} \right\}} \right\} \nonumber\\
	 	&+ \piup \sum\limits_{\lambda ,\lambda ' = 1}^2 {\sum\limits_{\mathbf{k}} {\sum\limits_\alpha  {\sum\limits_{{\mathbf{k'}},{\mathbf{p'}}} {\sum\limits_{\alpha ',\beta '} {\delta \left( {{\varepsilon _{\alpha '}}\left( {{\mathbf{p'}}} \right) - {\varepsilon _{\beta '}}\left( {{\mathbf{p'}} + {\mathbf{k'}}} \right) + \omega \left( {{\mathbf{k'}}} \right)} \right){F_{{\alpha _1},\alpha ,\lambda }}\left( {{{\mathbf{p}}_1},{\mathbf{k}}} \right){F_{\beta ',\alpha ',\lambda '}}\left( {{\mathbf{p'}}, - {\mathbf{k'}}} \right)  } } } } }\nonumber\\
	 &	\times \left\{ {\left\{ {{\delta _{\alpha '{\alpha _2}}}\Delta \left( {{\mathbf{p'}} - {{\mathbf{p}}_2}} \right){f_{\alpha \beta '}}\left( {{{\mathbf{p}}_1} + {\mathbf{k}} - {\mathbf{p'}} - {\mathbf{k'}}} \right) - {\delta _{\alpha \beta '}}\Delta \left( {{{\mathbf{p}}_1} + {\mathbf{k}} - {\mathbf{p'}} - {\mathbf{k'}}} \right){f_{\alpha '{\alpha _2}}}\left( {{\mathbf{p'}},{{\mathbf{p}}_2}} \right)} \right\}{f_{\lambda '\lambda }}\left( {{\mathbf{k'}},{\mathbf{k}}} \right)} \right. \nonumber\\
	 &	\left. { + {\delta _{\lambda '\lambda }}\Delta \left( {{\mathbf{k'}} - {\mathbf{k}}} \right){f_{\alpha \beta '}}\left( {{{\mathbf{p}}_1} + {\mathbf{k}} - {\mathbf{p'}} - {\mathbf{k'}}} \right)\left\{ {{\delta _{\alpha '{\alpha _2}}}\Delta \left( {{\mathbf{p'}} - {{\mathbf{p}}_2}} \right) + {f_{\alpha '{\alpha _2}}}\left( {{\mathbf{p'}},{{\mathbf{p}}_2}} \right)} \right\}} \right\}\label{eq67}.
	 \end{align}
	 
	 Recall that expressions \eqref{eq64}, \eqref{eq67} were obtained under the assumption that atoms are bosons, that is, their creation and annihilation operators satisfy the commutation relations \eqref{eq18}.
	 
	 Expressions \eqref{eq44}--\eqref{eq48}, \eqref{eq52}, \eqref{eq53}, \eqref{eq57}, \eqref{eq64}--\eqref{eq67} define the general form of the coupled system of kinetic equations for hydrogen-like excited atoms of a quantum gas and the photons interacting with them.
	 As can be seen, the general form of the system of kinetic equations is quite cumbersome to analyze and offers little insight regarding physical interpretation.
	 However, the form of these kinetic equations simplifies significantly in the spatially homogeneous and isotropic case, which is obtained by imposing the following conditions on the single-particle density matrices ${f_{\alpha \beta }}({\mathbf{p}},{\mathbf{p'}})$ and ${n_{\lambda \lambda '}}\left( {{\mathbf{k}},{\mathbf{k'}}} \right)$:
	 \begin{equation}\label{eq68}
	 	{f_{\alpha \beta }}({\mathbf{p}},{\mathbf{p'}}) = {f_{\alpha \beta }}(p)\Delta ({\mathbf{p}} - {\mathbf{p'}}),	\quad{n_{\lambda \lambda '}}\left( {{\mathbf{k}},{\mathbf{k'}}} \right) = {n_{\lambda \lambda '}}\left( k \right)\Delta \left( {{\mathbf{k}} - {\mathbf{k'}}} \right).
	 \end{equation}
	  
	 This simplification is primarily due to the fact that the quantities $\mathcal{L}_{{\alpha _1},{\alpha _2}}^{(0)}\left( {{{\mathbf{p}}_1},{{\mathbf{p}}_2};f,n} \right) + \mathcal{L}_{{\alpha _1},{\alpha _2}}^{(1)}\\\left( {{{\mathbf{p}}_1},{{\mathbf{p}}_2};
	 	f,n} \right)$, $L_{{\alpha _1}{\alpha _2}}^{(1)}\left( {{{\mathbf{p}}_1},{{\mathbf{p}}_2};f,n} \right)$, $L_{{\lambda _1}{\lambda _2}}^{(1)}\left( {{{\mathbf{k}}_1},{{\mathbf{k}}_2};f,n} \right)$, [see \eqref{eq49}, \eqref{eq50}, \eqref{eq53}, \eqref{eq57}] vanish in the spatially homogeneous case.
	 As for the collision integrals $L_{{\alpha _1},{\alpha _2}}^{(2)}\left( {{{\mathbf{p}}_1},{{\mathbf{p}}_2};f,n} \right)$, $L_{{\lambda _1},{\lambda _2}}^{(2)}\left( {{{\mathbf{k}}_1},{{\mathbf{k}}_2};f} \right)$, the expressions for them also simplify somewhat compared to \eqref{eq64}, \eqref{eq67}.
	 Thus, the collision integral $L_{{\lambda _1},{\lambda _2}}^{(2)}\left( {{{\mathbf{k}}_1},{{\mathbf{k}}_2};f,n} \right)$ in the spatially homogeneous and isotropic case takes the following form (see also \cite{18}):
	 \begin{equation}\label{eq69}
	  	L_{{\lambda _1},{\lambda _2}}^{(2)}\left( {{{\mathbf{k}}_1},{{\mathbf{k}}_2};f,n} \right) = \Delta \left( {{{\mathbf{k}}_1} - {{\mathbf{k}}_2}} \right)L_{{\lambda _1},{\lambda _2}}^{(2)}\left( {{k_1};f,n} \right),
	 \end{equation}
 
	 \begin{align*}
	  &	L_{{\lambda _1},{\lambda _2}}^{(2)}\left( {{k_1};f,n} \right) \\
	  &	- \piup \sum\limits_{\lambda ' = 1}^2 {\sum\limits_{\mathbf{p}} {\sum\limits_{\alpha ',\beta ',\alpha ,\beta } {\delta \left( {{\varepsilon _{\alpha '}}\left( \mathbf{p} \right) - {\varepsilon _{\beta '}}\left( {{\mathbf{p}} + {{\mathbf{k}}_1}} \right) + \omega \left( {{\mathbf{k}_1}} \right)} \right){F_{\alpha ',\beta ',\lambda '}}\left( {{\mathbf{p}},{{\mathbf{k}}_1}} \right){F_{\beta ,\alpha ,\lambda '}}\left( {{\mathbf{p}}, - {{\mathbf{k}}_1}} \right)  } } }\\
	  &	\times \left\{ {{n_{{\lambda _1}{\lambda _2}}}\left( {{k_1}} \right)\left\{ {{f_{\beta \beta '}}\left( {{\mathbf{p}} + {{\mathbf{k}}_1}} \right){\delta _{\alpha '\alpha }} - {f_{\alpha \alpha '}}\left( \mathbf{p} \right){\delta _{\beta \beta '}}} \right\} - {\delta _{{\lambda _1}{\lambda _2}}}{f_{\beta '\beta }}\left( {{\mathbf{p}} + {{\mathbf{k}}_1}} \right)\left\{ {{\delta _{\alpha \alpha '}} + {f_{\alpha '\alpha }}\left( \mathbf{p} \right)} \right\}} \right\}  \\
	  	&+ \piup \sum\limits_{\lambda ' = 1}^2 {\sum\limits_{\mathbf{p}} {\sum\limits_{\alpha ',\beta ',\alpha ,\beta } {\delta \left( {{\varepsilon _{\alpha '}}\left( {\mathbf{p}} \right) - {\varepsilon _{\beta '}}\left( {{\mathbf{p}} + {{\mathbf{k}}_1}} \right) + \omega \left( {{\mathbf{k}_1}} \right)} \right){F_{\beta ',\alpha ',\lambda '}}\left( {{\mathbf{p}}, - {{\mathbf{k}}_1}} \right){F_{\alpha ,\beta ,\lambda '}}\left( {{\mathbf{p}},{{\mathbf{k}}_1}} \right)  } } }\\
	  &	\times \left\{ {{n_{{\lambda _1}{\lambda _2}}}\left( {{k_1}} \right)\left\{ {{f_{\beta \beta '}}\left( {{\mathbf{p}} + {{\mathbf{k}}_1}} \right){\delta _{\alpha '\alpha }} - {f_{\alpha '\alpha }}\left( {\mathbf{p}} \right){\delta _{\beta \beta '}}} \right\} + {\delta _{{\lambda _1}{\lambda _2}}}{f_{\beta \beta '}}\left( {{\mathbf{p}} + {{\mathbf{k}}_1}} \right)\left\{ {{\delta _{\alpha '\alpha }} + {f_{\alpha '\alpha }}\left( {\mathbf{p}} \right)} \right\}} \right\}.
	 \end{align*}
	 \allowdisplaybreaks 
	 For the collision integral $L_{{\alpha _1},{\alpha _2}}^{(2)}\left( {{{\mathbf{p}}_1},{{\mathbf{p}}_2};f,n} \right)$, in the spatially homogeneous and isotropic case, we obtain an expression simpler than \eqref{eq67}:
	 \begin{equation}\label{eq70}
	  	L_{{\alpha _1},{\alpha _2}}^{(2)}\left( {{{\mathbf{p}}_1},{{\mathbf{p}}_2};f,n} \right) = \Delta \left( {{{\mathbf{p}}_1} - {{\mathbf{p}}_2}} \right)L_{{\alpha _1},{\alpha _2}}^{(2)}\left( {{{p}_1};f,n} \right),
	 \end{equation} 
	 \begin{align*}
	  	&L_{{\alpha _1},{\alpha _2}}^{(2)}\left( {{{p}_1};f,n} \right)  \\
	  	&=  - \piup \sum\limits_{\lambda ,\lambda ' = 1}^2 {\sum\limits_{\mathbf{k}} {\sum\limits_{\alpha ,\alpha ',\beta '} {\delta \left( {{\varepsilon _{\alpha '}}\left( {{{\mathbf{p}}_1}} \right) - {\varepsilon _{\beta '}}\left( {{{\mathbf{p}}_1} + {\mathbf{k}}} \right) + \omega \left( {\mathbf{k}} \right)} \right){F_{\alpha ,{\alpha _2},\lambda }}\left( {{{\mathbf{p}}_1}, - {\mathbf{k}}} \right){F_{\alpha ',\beta ',\lambda '}}\left( {{{\mathbf{p}}_1},{\mathbf{k}}} \right)} } }  \\
	  	&\times \left\{ {{n_{\lambda \lambda '}}\left( {\mathbf{k}} \right)\left\{ {{\delta _{\beta '\alpha }}{f_{{\alpha _1}\alpha '}}\left( {{{\mathbf{p}}_1}} \right) - {\delta _{{\alpha _1}\alpha '}}{f_{\beta '\alpha }}\left( {{{\mathbf{p}}_1} + {\mathbf{k}}} \right)} \right\}} \right. - \left. {{\delta _{\lambda \lambda '}}{f_{\beta '\alpha }}\left( {{{\mathbf{p}}_1} + {\mathbf{k}}} \right)\left\{ {{\delta _{{\alpha _1}\alpha '}} + {f_{{\alpha _1}\alpha '}}\left( {{{\mathbf{p}}_1}} \right)} \right\}} \right\}  \\ 
	  	&+ \piup \sum\limits_{\lambda ,\lambda ' = 1}^2 {\sum\limits_{\mathbf{k}} {\sum\limits_{\alpha ,\alpha ',\beta '} {\delta \left( {{\varepsilon _{\alpha '}}\left( {{{\mathbf{p}}_1}} \right) - {\varepsilon _{\beta '}}\left( {{{\mathbf{p}}_1} + {\mathbf{k}}} \right) + \omega \left( {\mathbf{k}} \right)} \right){F_{{\alpha _1},\alpha ,\lambda }}\left( {{{\mathbf{p}}_1} - {\mathbf{k}}, - {\mathbf{k}}} \right){F_{\alpha ',\beta ',\lambda '}}\left( {{{\mathbf{p}}_1},{\mathbf{k}}} \right)  } } } \\
	  	&\times \left\{ {{n_{\lambda \lambda '}}\left( {\mathbf{k}} \right)\left\{ {{\delta _{\beta '{\alpha _2}}}{f_{a\alpha '}}\left( {{{\mathbf{p}}_1} - {\mathbf{k}}} \right) - {\delta _{\alpha \alpha '}}{f_{\beta '{\alpha _2}}}\left( {{{\mathbf{p}}_1}} \right)} \right\} - {\delta _{\lambda \lambda '}}{f_{\beta '{\alpha _2}}}\left( {{{\mathbf{p}}_1}} \right)\left\{ {{\delta _{\alpha \alpha '}} + {f_{\alpha \alpha '}}\left( {{{\mathbf{p}}_1} - {\mathbf{k}}} \right)} \right\}} \right\}\\ 
	  	&- \piup \sum\limits_{\lambda ,'\lambda  = 1}^2 {\sum\limits_{\mathbf{k}} {\sum\limits_{\alpha ,\alpha ',\beta '} {\delta \left( {{\varepsilon _{\alpha '}}\left( {{{\mathbf{p}}_1}} \right) - {\varepsilon _{\beta '}}\left( {{{\mathbf{p}}_1} + {\mathbf{k}}} \right) + \omega \left( {\mathbf{k}} \right)} \right){F_{\alpha ,{\alpha _2},\lambda }}\left( {{{\mathbf{p}}_1} - {\mathbf{k}},{\mathbf{k}}} \right){F_{\beta ',\alpha ',\lambda '}}\left( {{{\mathbf{p}}_1}, - {\mathbf{k}}} \right)  } } } \\
	  	&\times \left\{ {{n_{\lambda '\lambda }}\left( {\mathbf{k}} \right)\left\{ {{\delta _{a'\alpha }}{f_{{\alpha _1}\beta '}}\left( {{{\mathbf{p}}_1}} \right) - {\delta _{{\alpha _1}\beta '}}{f_{\alpha '\alpha }}\left( {{{\mathbf{p}}_1} - {\mathbf{k}}} \right)} \right\} + {\delta _{\lambda '\lambda }}{f_{{\alpha _1}\beta '}}\left( {{{\mathbf{p}}_1}} \right)\left\{ {{\delta _{a'\alpha }} + {f_{a'\alpha }}\left( {{{\mathbf{p}}_1} - {\mathbf{k}}} \right)} \right\}} \right\}\\
	  	&+ \piup \sum\limits_{\lambda ,\lambda ' = 1}^2 {\sum\limits_{\mathbf{k}} {\sum\limits_{\alpha ,\alpha ',\beta '} {\delta \left( {{\varepsilon _{\alpha '}}\left( {{{\mathbf{p}}_1}} \right) - {\varepsilon _{\beta '}}\left( {{{\mathbf{p}}_1} + {\mathbf{k}}} \right) + \omega \left( {\mathbf{k}} \right)} \right){F_{{\alpha _1},\alpha ,\lambda }}\left( {{{\mathbf{p}}_1},{\mathbf{k}}} \right){F_{\beta ',\alpha ',\lambda '}}\left( {{{\mathbf{p}}_1}, - {\mathbf{k}}} \right) } } } \\
	  &	\times \left\{ {{n_{\lambda '\lambda }}\left( {\mathbf{k}} \right)\left\{ {{\delta _{\alpha '{\alpha _2}}}{f_{\alpha \beta '}}\left( {{{\mathbf{p}}_1} + {\mathbf{k}}} \right) - {\delta _{\alpha \beta '}}{f_{\alpha '{\alpha _2}}}\left( {{{\mathbf{p}}_1}} \right)} \right\} + {\delta _{\lambda '\lambda }}{f_{\alpha \beta '}}\left( {{{\mathbf{p}}_1} + {\mathbf{k}}} \right)\left\{ {{\delta _{\alpha '{\alpha _2}}} + {f_{\alpha '{\alpha _2}}}\left( {{{\mathbf{p}}_1}} \right)} \right\}} \right\}.
	 \end{align*}
	  
	 However, the greatest simplification of the expressions for the collision integrals \eqref{eq69}, \eqref{eq70} occurs when a spatially homogeneous and isotropic system approaches a state close to equilibrium, in which the single-particle density matrices of excited atoms must take the form (see \cite{6}):
	 \begin{equation}\label{eq71}
	  	{f_{\alpha \beta }}({\mathbf{p}},{\mathbf{p'}}) = {\delta _{\alpha \beta }}\Delta ({\mathbf{p}} - {\mathbf{p'}}){f_\alpha }(p),
	 \end{equation}
	 where ${f_\alpha }(p)$ is the the distribution function of boson atoms in a quantum-mechanical state characterized by the energy [see \eqref{eq21}]:
	 \begin{equation}\label{eq72}
	  	{f_\alpha }(p) = {\left\{ {\exp \left( \frac{{{\varepsilon _\alpha }(p) - \mu }}{T}\right)  - 1} \right\}^{ - 1}},
	 \end{equation}
	 where $T$  is the temperature of the system in energy units, and $\mu $ is the chemical potential, which is to be determined from the condition of conservation of the total number of atoms $N$ in the system:
	 \begin{equation}\label{eq73}
	  	N = \sum\limits_\alpha  {\sum\limits_{\mathbf{p}} {{{\left\{ {\exp \left( \frac{{{\varepsilon _\alpha }(p) - \mu }}{T}\right)  - 1} \right\}}^{ - 1}}} }.
	 \end{equation}
	  
	 In this case, the kinetic equation for photons, taking into account the expression for the collision integral $L_{{\lambda _1},{\lambda _2}}^{(2)}\left( {{k_1};f,n} \right)$, simplified in accordance with \eqref{eq71}--\eqref{eq73}, can be written in the following form [Appendix~\ref{appendixA}, \eqref{eqA11}--\eqref{eqA21}]:
	 \begin{equation}\label{eq74}
	  	\frac{\partial}{\partial t}{ n_{{\lambda _1}{\lambda _2}}}\left( k \right) = L_{{\lambda _1},{\lambda _2}}^{(2)}\left( {k;f,n} \right) =  - \frac{1}{{\tau _\mathrm{r}^{\mathrm{ph}}\left( k \right)}}\left\{ {{n_{{\lambda _1}{\lambda _2}}}\left( k \right) - \delta _{{\lambda _1}{\lambda _2}}{n}^{(0)}\left( k \right)} \right\},
	 \end{equation}
	 where 
	 \begin{equation}\label{eq75}
	  	{n^{(0)}}\left( k \right) = {\left\{ {\exp \left( \frac{{\omega \left( k \right)}}{T}\right)  - 1} \right\}^{ - 1}}
	 \end{equation}
	 is the equilibrium photon distribution function with the dispersion law $\omega \left( k \right) = ck$, and ${\tau _\mathrm{r}}\left( k \right)$ is the photon relaxation time due to their absorption and reemission by atoms:
	 \begin{align}
	  	\frac{1}{{\tau _\mathrm{r}^{\mathrm{ph}}\left( k \right)}} &= {\piup} \sum\limits_{\lambda  = 1}^2 \sum\limits_{\mathbf{p}} \sum\limits_{\alpha ,\beta } \delta \left( {{\varepsilon _\alpha }\left( {\mathbf{p}} \right) - {\varepsilon _\beta }\left( {{\mathbf{p}} + {\mathbf{k}}} \right) + \omega \left( {\mathbf{k}} \right)} \right) \nonumber\\
	  	&\times {F_{\beta ,\alpha ,\lambda }}\left( {{\mathbf{p}}, - {\mathbf{k}}} \right){F_{\alpha ,\beta ,\lambda }}\left( {{\mathbf{p}},{\mathbf{k}}} \right)\left\{ {{f_\alpha }\left( {\mathbf{p}} \right) - {f_\beta }\left( {{\mathbf{p}} + {\mathbf{k}}} \right)} \right\}   .\label{eq76}
	  \end{align}
	  
	 Appendix~\ref{appendixA} demonstrates how the positivity of the relaxation time $\tau _\mathrm{r}^{\mathrm{ph}}\left( k \right)$ can be verified, see \eqref{eqA22}, \eqref{eqA23}.
	 Taking into account the property of the polarization vectors [see \eqref{eq23}]
	 \begin{equation}\label{eq77}
	  	\sum\limits_{\lambda  = 1}^2 {{{\big( {{{\mathbf{e}}_\lambda }\left( {\mathbf{k}} \right)} \big)}_i}{{\big( {{{\mathbf{e}}_\lambda }\left( {\mathbf{k}} \right)} \big)}_j}}  = {\delta _{ij}} - \frac{{{k_i}{k_j}}}{{{k^2}}},
	 \end{equation}
	 as well as the definition \eqref{eq33} of the quantity ${F_{\alpha ,\beta ,\lambda }}\left( {{\mathbf{p}},{\mathbf{k}}} \right)$, the summation over polarizations (the index~`$\lambda $') can be removed from expression \eqref{eq76}:
	 \begin{align}
	  	&\sum\limits_{\lambda  = 1}^2 {{F_{\beta ,\alpha ,\lambda }}\left( {{\mathbf{p}}, - {\mathbf{k}}} \right){F_{\alpha ,\beta ,\lambda }}\left( {{\mathbf{p}},{\mathbf{k}}} \right)}  \nonumber\\
	  &	= \frac{{2\piup }}{{V\omega \left( k \right)}}\left\{ {{{\mathbf{J}}_{\beta ,\alpha }}\left( {{\mathbf{p}}, - {\mathbf{k}}} \right){{\mathbf{J}}_{\alpha ,\beta }}\left( {{\mathbf{p}},{\mathbf{k}}} \right) - \frac{{\left( {{\mathbf{k}}{{\mathbf{J}}_{\beta ,\alpha }}\left( {{\mathbf{p}}, - {\mathbf{k}}} \right)} \right)\left( {{\mathbf{k}}{{\mathbf{J}}_{\alpha ,\beta }}\left( {{\mathbf{p}},{\mathbf{k}}} \right)} \right)}}{{{k^2}}}} \right\},\label{eq78}
	 \end{align}
	 where the function  ${{\mathbf{J}}_{\alpha ,\beta }}\left( {{\mathbf{p}},{\mathbf{k}}} \right)$ is defined by formula \eqref{eq34}.
	  
	  The kinetic equation for the atoms, taking into account the expression for the collision integral $L_{{\alpha _1},{\alpha _2}}^{(2)}\left( {{p_1};f,n} \right) = L_{{\alpha _2},{\alpha _1}}^{(2)}\left( {{p_1};f,n} \right)$, simplified in accordance with \eqref{eq71}--\eqref{eq73}, can be written in the following form:
	  \begin{align}
	  	&\frac{\partial }{\partial t}{ f_{{\alpha _1}}}\left( {{p_1}} \right) = L_{{\alpha _1},{\alpha _1}}^{(2)}\left( {{p_1};f,n} \right)  \nonumber\\
	  	&= 2\piup \sum\limits_{\lambda ,\lambda ' = 1}^2 \sum\limits_{\mathbf{k}} \sum\limits_\alpha  \delta \left( {{\varepsilon _{{\alpha _1}}}\left( {{{\mathbf{p}}_1}} \right) - {\varepsilon _\alpha }\left( {{{\mathbf{p}}_1} + {\mathbf{k}}} \right) + \omega \left( k \right)} \right)\nonumber \\
	  	&\times{F_{\alpha ,{\alpha _1},\lambda }}\left( {{{\mathbf{p}}_1}, - {\mathbf{k}}} \right)\left\{ {{n_{\lambda \lambda '}}\left( k \right) - {n^{(0)}}\left( k \right){\delta _{\lambda \lambda '}}} \right\}{F_{{\alpha _1},\alpha ,\lambda '}}\left( {{{\mathbf{p}}_1},{\mathbf{k}}} \right)    			 \left\{ {{f_\alpha }\left( {{{\mathbf{p}}_1} + {\mathbf{k}}} \right) - {f_{{\alpha _1}}}\left( {{{\mathbf{p}}_1}} \right)} \right\}  \nonumber\\
	  	&+ 2\piup \sum\limits_{\lambda ,\lambda ' = 1}^2 \sum\limits_{\mathbf{k}} \sum\limits_\alpha  \delta \left( {{\varepsilon _\alpha }\left( {{{\mathbf{p}}_1} - {\mathbf{k}}} \right) - {\varepsilon _{{\alpha _1}}}\left( {{{\mathbf{p}}_1}} \right) + \omega \left( k \right)} \right) \nonumber\\
	  	&\times {F_{{\alpha _1},\alpha ,\lambda }}\left( {{{\mathbf{p}}_1} - {\mathbf{k}}, - {\mathbf{k}}} \right)\left\{ {{n_{\lambda \lambda '}}\left( k \right) - {n^{(0)}}\left( k \right){\delta _{\lambda \lambda '}}} \right\}{F_{\alpha ,{\alpha _1},\lambda '}}\left( {{{\mathbf{p}}_1} - {\mathbf{k}},{\mathbf{k}}} \right)     \left\{ {{f_\alpha }\left( {{{\mathbf{p}}_1} - {\mathbf{k}}} \right) - {f_{{\alpha _1}}}\left( {{{\mathbf{p}}_1}} \right)} \right\}. \label{eq79}
	  \end{align}  
	  
	  It should be noted that it is difficult to obtain the form of the expressions \eqref{eq74}--\eqref{eq76}, \eqref{eq79} directly from \eqref{eq69}, \eqref{eq70}.
	  In Appendix~\ref{appendixA}, we show how they can be reached in an easier way, along with calculating averages of the double commutators \eqref{eq60}, \eqref{eq61}.
	  
	  \section{Conclusions}
	  
	  Thus, expressions \eqref{eq44}--\eqref{eq48}, \eqref{eq52}, \eqref{eq53}, \eqref{eq57}, \eqref{eq64}--\eqref{eq67} define the general form of the coupled system of kinetic equations for hydrogen-like excited atoms of a quantum gas and the photons interacting with them.
	  As we have already emphasized, the general form of this system of kinetic equations is quite cumbersome to analyse and offers little insight from the perspective of physical interpretation.
	  
	  The kinetic equations \eqref{eq74}, \eqref{eq79}, taking into account formulas \eqref{eq75}--\eqref{eq78} within the assumptions \eqref{eq68}--\eqref{eq73}, are more illustrative and convenient for analysis.
	  They are a coupled system of evolution equations for a spatially homogeneous and isotropic medium composed of hydrogen-like atoms interacting with radiation (photons).
	  We emphasize that in the present work, only relaxation processes in the photonic subsystem associated with photon absorption and emission by atoms are taken into account; this is reflected in expression \eqref{eq76} for the corresponding relaxation time $\tau _\mathrm{r}^{\mathrm{ph}}\left( k \right)$.
	  Undoubtedly, other relaxation processes must also exist in the system, for instance, those associated with photon scattering by atoms and the interaction of atoms with each other.
	  We did not account for such processes in this work for the reason mentioned above. Specifically, the collision integrals corresponding to photon scattering by atoms and the interaction of atoms with each other arise in the second order of perturbation theory with respect to the interaction, see \eqref{eq17}, \eqref{eq29}.
	  Therefore, the relaxation times associated with these collision integrals differ [see \eqref{eq76}].
	  Thus, it turns out that the relaxation times associated with photon absorption and reemission processes are shorter than those associated with photon scattering by atoms and atom-atom scattering.
	  In other words, over time for
	  \begin{equation}\label{eq80}
	  	t \gg \tau _\mathrm{r}^{\mathrm{ph}}\left( k \right)
	  \end{equation}
	  the evolution of the system reaches a stage where it becomes necessary to account for the processes that were disregarded in the present paper.
	  However, due to its complexity (computational rather than conceptual), addressing this problem requires a separate effort.
	  However, certain arguments supporting the above considerations can be found in Appendix~\ref{appendixB}.
	  The present work should be viewed as a first, but necessary, step towards addressing the problem of relaxation processes in a system of quantum gases interacting with photons.
	  
	  A second avenue for further research extending this work is the study of elementary excitations in such a system (see \cite{6} in this context), namely, the possible dispersion laws for these excitations and their characteristic lifetimes.
	  This requires the use of general kinetic equations [see \eqref{eq44}--\eqref{eq48}, \eqref{eq52}, \eqref{eq53}, \eqref{eq57}, \eqref{eq64}--\eqref{eq67}], as they allow for the consideration of spatially inhomogeneous systems.
	  In this case, the expressions for the quantities $\mathcal{L}_{{\alpha _1},{\alpha _2}}^{(0)}\left( {{{\mathbf{p}}_1},{{\mathbf{p}}_2};f,n} \right) + \mathcal{L}_{{\alpha _1},{\alpha _2}}^{(1)}\left( {{{\mathbf{p}}_1},{{\mathbf{p}}_2};f,n} \right)$, $L_{{\alpha _1}{\alpha _2}}^{(1)}\left( {{{\mathbf{p}}_1},{{\mathbf{p}}_2};f} \right)$, $L_{{\lambda _1}{\lambda _2}}^{(1)}\left( {{{\mathbf{k}}_1},{{\mathbf{k}}_2};f,n} \right)$, defined by formulas  \eqref{eq49}, \eqref{eq53}, \eqref{eq57}, will also ``come into play''.
	  Of primary interest here is the dependence of the elementary excitation spectrum on the characteristics of the photonic subsystem.
	  	
	  \section*{Acknowledgements}
	
	  The authors M.~S.~Bulakhov, A.~S.~Peletminskii, Yu.~V.~Slyusarenko acknowledge support by the National Research Foundation of Ukraine, Project No. 2023.03/0073.
	
	  \appendix
	   
	  \section{Comparison of the contribution of interactions between the structural units of the system}\label{appendixB}
	  
	  In this appendix, as promised above, we compare the contributions of the interaction operators ${\mathcal{\hat V}_{1}}$,  ${\mathcal{\hat V}_{2}}$,  $\hat{V}$, see \eqref{eq29}, \eqref{eq32}, \eqref{eq38}.
	  Clearly, when comparing quantities that are quantum-mechanical operators (in this case, interaction potential operators), one can actually consider only the comparison of certain average values of these operators, expressed in commensurate quantities.
	  Let us immediately note that the estimates are made under the assumption that the gases of atoms and photons are above their respective degeneracy temperatures, that is, Bose--Einstein condensate fractions are obviously absent in the system.
	  
	  We begin by comparing ${\mathcal{\hat V}_{1}}$ and  ${\mathcal{\hat V}_{2}}$, that is, the two amplitudes of the photon-atom interaction operators.
	  In the literature, they are often conventionally denoted as $\hat{{\mathbf{p}}} \hat{{\mathbf{A}}}$ and $\hat{{\mathbf{A}}}^{2}$, respectively ($\hat{W}_{1}\sim \hat{{\mathbf{p}}} \hat{{\mathbf{A}}}$,  $\hat{W}_{2}\sim {\hat{\mathbf{A}}}^{2}$); this becomes clear when returning to the origins of formula \eqref{eq22} of this paper (see \cite{17}).
	  In that work, the authors started from the interaction Hamiltonian
	  \begin{equation}\label{eqB1}
	  	{\mathcal{\hat V}} = \hat{W}_{1}+\hat{W}_{2}
	  \end{equation}
	  \begin{equation*}
	  	{\hat{W}}_{1} \equiv - \sum\limits_{l = 1}^{2}\frac{e_{l}}{cm_{l}}\int{{\rd\mathbf{x}} \hat{\mathbf{A}}\left( {\mathbf{x}} \right){\hat{\boldsymbol{\piup}}}_{l}\left( {\mathbf{x}} \right)},\quad {\hat{W}}_{2} \equiv \frac{1}{2}\sum\limits_{l = 1}^{2}\frac{e_{l}^{2}}{m_{l}c^{2}}\int{{\rd\mathbf{x}}{\hat{\mathbf{A}}}^{2}\left( {\mathbf{x}} \right){\hat{n}}_{l}\left({ \mathbf{x}} \right)},
	  \end{equation*}
	  where ${\hat{\boldsymbol{\piup}}}_{l}\left( {\mathbf{x}} \right)$ is the mean momentum density operator for the $l$-th component of the system and ${\hat{n}}_{l}\left( {\mathbf{x}} \right)$ is the particle number density operator for the corresponding component.
	  The Coulomb gauge is chosen for the radiation field.
	  
	  Here it is worth recalling once again that, when constructing the creation and annihilation operators of bound states (hydrogen-like atoms --- bosons) with mass $M = m_{1} + m_{2}$ in \cite{17}, it is assumed that they are formed by oppositely charged fermions with charge $-e$ and  mass  ${m}_{1}$ (an electron) and charge $e$  and  mass ${m}_{2}$  (an ion core).
	  It is these physical characteristics that appear in the initial Hamiltonian \eqref{eqB1} of interaction between oppositely charged fermions and the radiation field.
	  Hamiltonian \eqref{eq22} in our present work, which can be written in the form \eqref{eq31}--\eqref{eq40}, contains only the terms ${\mathcal{\hat V}_{1}}$,  ${\mathcal{\hat V}_{2}}$, representing the contribution of two-fermion bound states (i.e., atoms --- bosons) to the interaction with photons.
	  These terms are derived following specific prescriptions and procedures detailed in \cite{17}, which we shall not reproduce here.
	  We only note that the contributions to the Hamiltonian  ${\mathcal{\hat V}_{1}}$, which characterizes the processes of absorption and emission of a single photon by an atom, arise solely due to the linear interaction with the field ${\hat{W}}_{1}$  [see \eqref{eq32}, \eqref{eqB1}].
	  Similarly, the contributions to the Hamiltonian ${\mathcal{\hat V}_{2}}$, which characterizes the processes of photon scattering by atoms without absorption or emission, are formed solely due to the quadratic interaction with the electromagnetic field ${\hat{W}}_{2}$  (see \eqref{eq38}, \eqref{eqB1}).
	  That is, the contributions from the interaction operators ${\mathcal{\hat V}_{1}}$ and   ${\hat{W}}_{1}$ must be of the same order in terms of the physical characteristics of the system and the characteristics of structural units.
	  Likewise, the contributions from the interactions ${\mathcal{\hat V}_{2}}$ and  ${\hat{W}}_{2}$ must also be of the same order in terms of the physical characteristics of the system and its structural units.
	  Therefore, by comparing the contributions of the interactions ${\hat{W}}_{1}$  and ${\hat{W}}_{2}$ in commensurate units, we are thereby able to compare the contributions of the interactions ${\mathcal{\hat V}_{1}}$  and  ${\mathcal{\hat V}_{2}}$ (see \eqref{eq32}, \eqref{eq39}) in commensurate units.
	  
	  To compare the contributions of the aforementioned interactions, it is best to refer, first and foremost, to the monograph \cite{29} (see also \cite{30}), which contains an entire chapter dedicated to the Pauli--Fierz--Kramers unitary transformation (essentially a gauge transformation from the interaction ${\mathcal{\hat V}_{1}} + {\mathcal{\hat V}_{2}}$ to a multipole form of the type $\mathbf{d} \cdot \mathbf{E}$).
	  Through analytical calculations, the authors prove why, in the optical range at low photon densities, the contribution of the term ${\mathcal{\hat V}_{2}} \sim {\hat{\mathbf{A}}}^{2}$ is negligibly small and can be neglected when describing kinetic processes.
	  In our present paper, we deal with a many-particle system --- a gas of photons and atoms --- bosons interacting with them.
	  The latter, as can be seen from the expressions for the Hamiltonians \eqref{eq29}, \eqref{eq32}, \eqref{eq38}, can also be in excited states.
	  Therefore, the interaction commonly referred to as $\hat{\mathbf{p}}\hat{\mathbf{A}}$ (as well as ${\hat{\mathbf{A}}}^{2}$) takes a somewhat different form in our case [see \eqref{eqB1}].
	  Nevertheless, we can still use the methodology of books \cite{29,30} when estimating the contributions of the interactions ${\hat{W}}_{1}$, ${\hat{W}}_{2}$, with minor modifications to those methods.
	  In this context, publications  \cite{31,32,33,34} may be useful as physical benchmarks for the estimates.
	  However, before proceeding directly to the estimation and comparison of the contributions from the aforementioned interactions, let us note the following circumstance.
	  As can be seen from \eqref{eqB1}, ${\hat{W}}_{1}$, ${\hat{W}}_{2}$ contain terms inversely proportional to $m_{1}$,  $m_{2}$.
	  Taking into account the inequality $m_{1} \ll m_{2}$  and the relation $\left| e_{1} \right| = \left| e_{2} \right|$ allows us to neglect the contribution of terms with the mass $m_{2}$ in the denominator when performing the estimates.
	  In other words, we will estimate
	  \begin{equation}\label{eqB2}
	  	{\hat{W}}_{1} \sim \frac{e}{cm_{1}}\int{{\rd\mathbf{x}}\hat{\mathbf{A}}\left( \mathbf{x} \right){\hat{\boldsymbol{\piup}}}_{1}\left( \mathbf{x} \right)},\quad {\hat{W}}_{2} \sim \frac{1}{2}\frac{e^{2}}{m_{1}c^{2}}\int{{\rd\mathbf{x}}{\hat{\mathbf{A}}}^{2}\left( \mathbf{x} \right){\hat{n}}_{1}\left( \mathbf{x} \right)},
	  \end{equation}
	  where the index~`1', as we recall, labels the electronic component.
	  
	  The idea of estimating and comparing the contributions of the aforementioned interactions consists in replacing the operators in these expressions with the average values of the corresponding quantities under certain physical conditions (see \cite{29,30,31,32,33,34}).
	  As for the momentum density operator ${\hat{\boldsymbol{\piup}}}_{1}\left( \mathbf{x} \right)$ and the electron density operator ${\hat{n}}_{1}\left( \mathbf{x} \right)$, we express their average values as follows:
	  \begin{equation}\label{eqB3}
	  	{\overline{\hat{n}}}_{1}\left( \mathbf{x} \right) \sim n_{1}, \quad
	  	\left| {{\overline{\hat{\boldsymbol{\piup}}}}_{1}\left( \mathbf{x} \right)} \right| \sim n_{1}p_{0},
	  \end{equation}
	  in which $n_{1}$ is the electron number density in the system, the quantity $p_{0}$ can be estimated as the momentum of a valence electron:
	  \begin{equation}\label{eqB4}
	  	p_{0} \sim \frac{\hbar}{a_{0}} = \alpha m_{1}c,\quad
	  	a_{0} = \frac{\hbar^{2}}{m_{1}e^{2}} = \frac{\hbar}{m_{1}c\alpha},
	  \end{equation}
	  where $a_{0}$ is the Bohr radius and $\alpha = {e^{2}/{\hbar c}} \sim {1/137}$ is the fine-structure constant.
	  It should be noted that we consider the system to be electrically neutral as a whole; therefore, the average particle number densities of the first and second species are equal to each other.
	  We estimate the mean-square value of the vector potential operator $\overline{{\hat{\mathbf{A}}}^{2}\left( \mathbf{x} \right)}$ via the average photon density in the system $n_{\mathrm{ph}}$, based on formula \eqref{eq23} and defining $\overline{\left| {\hat{\mathbf{A}}\left( \mathbf{x} \right)} \right|}$ as $\sqrt{\overline{{\hat{\mathbf{A}}}^{2}\left( \mathbf{x} \right)}}$
	  \begin{equation}\label{eqB5}
	  	\overline{{\hat{\mathbf{A}}}^{2}\left( \mathbf{x} \right)} = \frac{4\piup \hbar c^{2}}{\omega V}N_{\mathrm{ph}} = \frac{4\piup \hbar c^{2}}{\omega}n_{\mathrm{ph}}, \quad
	  	\overline{\left| {\hat{\mathbf{A}}\left( \mathbf{x} \right)} \right|} \equiv \sqrt{\overline{{\hat{\mathbf{A}}}^{2}\left( \mathbf{x} \right)}} = c\sqrt{\frac{4\piup \hbar n_{\mathrm{ph}}}{\omega}},
	  \end{equation}
	  where $ V$ is the volume of the system and $N_{\mathrm{ph}}$ is the average number of photons in the system.
	  Note that $n_{\mathrm{ph}}$ can be the photon number density of a certain frequency interval, or, for instance, refer to the number of photons of a specific transition frequency between atomic energy levels.
	  In that case, the estimates for the root-mean-square value of the vector potential operator \eqref{eqB5} apply only to the field associated with these photons, \cite{29,30,31,32,33,34}. 
	  
	  Thus, by combining all the estimates \eqref{eqB3}--\eqref{eqB5}, we arrive at the following expression for the estimate of $\overline{{\hat{W}}_{1}}$
	  \begin{equation}\label{eqB6}
	  	\frac{\overline{{\hat{W}}_{1}}}{V} \sim \frac{e \hbar}{{m}_{1} {a}_{0}}\sqrt{\frac{4\piup \hbar n_{\mathrm{ph}}}{\omega}}\frac{N_{1}}{V} = \alpha e c {n}_{1}\sqrt{\frac{4\piup \hbar n_{\mathrm{ph}}}{\omega}} = {\alpha}^{2}n_{1}\left( {{m}_{1} {c}^{2}} \right)\sqrt{4\piup \frac{{m}_{1} {c}^{2}}{\hbar\omega}\left( {a_{0}^{3} {n}_{\mathrm{ph}}} \right)}.
	  \end{equation}
	  Similarly, for the estimation of the second term from \eqref{eqB2}, we have:
	  \begin{equation}\label{eqB7}
	  	\frac{\overline{{\hat{W}}_{2}}}{V} \sim n_{1}\frac{{e}^{2}}{{m}_{1}}\frac{2\piup \hbar n_{\mathrm{ph}}}{\omega} = \alpha^{3}n_{1}\left( {m_{1}c^{2}} \right)2\piup \frac{{m}_{1} {c}^{2}}{\hbar\omega}\left( {a_{0}^{3}n_{\mathrm{ph}}} \right).
	  \end{equation}
	  When obtaining expressions \eqref{eqB6}, \eqref{eqB7}, one should take into account the relation ${e^{2}/a_{0}} = \alpha^{2} {m}_{1} {c}^{2}$.
	  In fact, the numerical factors in \eqref{eqB6}, \eqref{eqB7} can be omitted, since we estimate the contributions of the interactions only by order of magnitude.
	  Thus, comparing \eqref{eqB6}, \eqref{eqB7}, we arrive at the following relation:
	  \begin{equation}\label{eqB8}
	  	\frac{\overline{{\hat{W}}_{2}}}{\overline{{\hat{W}}_{1}}} \sim e {a}_{0}\sqrt{\frac{n_{\mathrm{ph}}}{\hbar\omega}} = \alpha\sqrt{\frac{m_{1}c^{2}}{\hbar\omega}\left( {a_{0}^{3}n_{\mathrm{ph}}} \right)}
	  \end{equation}
	  Note that the electron number density $n_{1}$ (or the density of the cores!) has dropped out of the comparison formula \eqref{eqB8}.
	  We have previously argued that by comparing the contributions of the interactions ${\hat{W}}_{1}$ and ${\hat{W}}_{2}$ in commensurate units, we thereby compare the contributions of the interactions ${\mathcal{\hat V}_{1}}$ and ${\mathcal{\hat V}_{2}}$  (see \eqref{eq32}, \eqref{eq39}) in commensurate units, thus arriving at the conclusion:
	  \begin{equation}\label{eqB9}
	  	\frac{\overline{\mathcal{\hat{V}}_{2}}}{\overline{\mathcal{\hat{V}}_{1}}} \sim \alpha\sqrt{\frac{m_{1}c^{2}}{\hbar\omega}\left( {a_{0}^{3}n_{\mathrm{ph}}} \right)}.
	  \end{equation}
	  It is easy to see that the quantity \eqref{eqB9} is extremely small under the conditions of experiments with quantum gases of alkali metal atoms, and not only due to the presence of the fine-structure constant $\alpha$ as a factor.
	  Indeed, for the rest energy of an electron, we have the value $m_{1} c^{2} = 8.187 {\times} 10^{- 7}$~ergs.
	  As for the photon energy, in experiments with sodium vapour $^{23}$Na, concerning the famous ``yellow''  $D_{2}$ line (transition $3 S_{1/2} \to 3 P_{3/2}$), we have a photon frequency $2\piup \omega = 5.09 {\times} 10^{13}$~Hz, which corresponds to an energy of $\hbar\omega \approx 3.37 {\times} 10^{- 12}$~erg  \cite{35, 36}. 
	  For the $D_{2}$ line of $^{87}$Rb (transition  $5 S_{1/2}\to 5 P_{3/2}$), the photon frequency is $2\piup \omega = 3.84 {\times} 10^{14}$~Hz and the energy is $\hbar\omega \approx 2.55 {\times} 10^{- 12}$~erg  \cite{37, 36}.
	  For experiments on the interaction of radiation with cold gases, typical photon densities can be taken as $n_{\mathrm{ph}} \sim 10^{10}{\div} 10^{13}$~cm$^{-3}$ at the density of alkali metal atoms (see \cite{1, 27,28,29,30}).
	  Taking into account the volume $a_{0}^{3}$ ($a_{0}^{3} \approx 1.48 {\times} 10^{-25}$~cm$^{3}$), we conclude that the quantity ${a}_{0}^{3} {n}_{\mathrm{ph}}$ is extremely small:
	  \begin{equation}\label{eqB10}
	  	a_{0}^{3} n_{\mathrm{ph}} \sim 10^{- 15} {\div} 10^{- 12}.
	  \end{equation}
	  At the same time, the value of the fraction ${m_{1} c^{2}}/{\hbar \omega}$ improves the situation, but does not fundamentally change it:
	  \begin{equation}\label{eqB11}
	  	\frac{m_{1} c^{2}}{\hbar \omega} \sim 10^{5}.
	  \end{equation}
	  Substituting \eqref{eqB10}, \eqref{eqB11} into the expression under the square root in \eqref{eqB9}, we obtain:
	  \begin{equation}\label{eqB12}
	  	\frac{\overline{\mathcal{\hat{V}}_{2}}}{\overline{\mathcal{\hat{V}}_{1}}} \sim \alpha  10^{- 5} {\div} \alpha  10^{- 3}.
	  \end{equation}
	  As seen from \eqref{eqB12}, the contributions from the interaction ${\mathcal{\hat{V}}_{2}}$ can be neglected compared to those from ${\mathcal{\hat{V}}_{1}}$, which was indeed done in this paper.
	  
	  Here, one could also mention modern experiments such as Cavity QED (Cavity Quantum Electrodynamics) \cite{38,39}, where the intracavity power can reach hundreds of watts within a focal volume of approximately $(10$~\textmu{}m$)^{3}=10^{- 27}$~cm$^{3}$ with photon pumping to a density of $n_{\mathrm{ph}} \sim 10^{16}{\div} 10^{18}$~cm$^{- 3}$.
	  However, it is easy to conclude that even in this case, the situation regarding \eqref{eqB12} does not change significantly. 
	  Furthermore, it appears that it is still difficult to establish the conditions required to realize the system considered in this paper within such experiments.
	  The point is that if the external pump laser is simply switched off, the photons inside even the best modern cavity will ``escape'' (or be absorbed by the mirrors) within the lifetime of the cavity, which typically ranges from a few microseconds to, at most, a few milliseconds.
	  
	  It should also be noted that the contributions of ${\mathcal{\hat V}_{1}}$ and  ${\mathcal{\hat V}_{2}}$ could be compared directly from formulas \eqref{eq32}, \eqref{eq38}, without using the ``auxiliary'' Hamiltonians (see \eqref{eqB1}).
	  This would lead to a result similar to \eqref{eqB9}, \eqref{eqB12}.
	  However, the calculations would be more cumbersome and lengthy, and the assumptions used would raise doubts, not all of which could be resolved by referring to the literature \cite{1, 27, 29, 30, 31, 32, 33, 34}.

	  Let us now compare the contributions of the interaction operators of atoms $\hat{V}$ in the ground and excited states [see \eqref{eq29}, \eqref{eq30}] and ${\mathcal{\hat V}_{1}}$ [see \eqref{eq32}].
	  As mentioned above, under the conditions of real-world experiments with ultracold alkali metal gases, atom-atom interactions \eqref{eq29}, \eqref{eq30} are typically characterized by $s$-wave scattering lengths \cite{1, 27}.
	  These references provide a detailed derivation of the contact interaction in terms of the Fermi pseudopotential and the $s$-scattering length $a_{s}$.
	  Let us also recall that work \mbox{\cite{11}}, where the interaction Hamiltonian \eqref{eq29} is obtained from first principles of quantum mechanics, shows how expressions \eqref{eq29}, \eqref{eq30} lead to the Hamiltonians of the dipole-dipole interaction and van der Waals forces, which are standard in the theory of low-temperature gases of alkali metal atoms.
	  Furthermore, work \cite{28} demonstrates how the interaction Hamiltonians obtained in \cite{11} relate to the pseudopotentials presented in \cite{1, 27}. 
	  
	  Here, we present the expressions for the operators of these pseudopotentials, as given in \cite{1, 27,28}.
	  The effective Hamiltonian ${\hat{V}}_{\mathrm{dd}}^{(\mathrm{eff})}$ for the case of dipole-dipole interaction is given by:
	  \begin{equation}\label{eqB13}
	  	{\hat{V}}_{\mathrm{dd}}^{(\mathrm{eff})} = U_{\alpha\beta;\gamma\delta}\int{{\rd\mathbf{x}}{\hat{\eta}}_{\alpha}^{+}\left( \mathbf{x} \right){\hat{\eta}}_{\beta}^{+}\left( \mathbf{x} \right){\hat{\eta}}_{\gamma}\left( \mathbf{x} \right){\hat{\eta}}_{\delta}\left( \mathbf{x} \right)}, \quad
	  	U_{\alpha\beta;\gamma\delta} = \frac{4\piup}{3}\mathbf{d}_{\alpha\delta}\mathbf{d}_{\beta\gamma},
	  \end{equation}
	  where $\mathbf{d}_{\alpha\beta}$ is the dipole moment tensor of the atom, see \eqref{eq37}.
	  In the case of interacting atoms in the ground state $\alpha_{0}$, the Hamiltonian  \eqref{eq29}  can be replaced by the following effective Hamiltonian:
	  \begin{equation}\label{eqB14}
	  	{\hat{V}}_{0}^{(\mathrm{eff})} = \frac{1}{2}U_{0}\int{{\rd\mathbf{x}}{\hat{\eta}}_{\alpha_{0}}^{+}\left( \mathbf{x} \right){\hat{\eta}}_{\alpha_{0}}^{+}\left( \mathbf{x} \right){\hat{\eta}}_{\alpha_{0}}\left( \mathbf{x} \right){\hat{\eta}}_{\alpha_{0}}\left( \mathbf{x} \right)},\quad
	  	U_{0} = \frac{4\piup\hbar^{2}a_{s}}{M},
	  \end{equation}
	  where $a_{s}$ is the $s$-wave scattering length and $M = m_{1} + m_{2}$ is the mass of an atom.
	  It should be noted that the constants $U_{\alpha\beta;\gamma\delta}$ and $U_{0}$ in formulas \eqref{eqB13} and \eqref{eqB14} take the given form only if one neglects quantum fluctuations associated with the presence of elementary excitations in the system \cite{1}.
	  
	  In accordance with the methodology applied above for evaluating the contributions of operators to processes by replacing them with their average values under certain conditions, we can write the following for $\overline{{\hat{V}}_{\mathrm{dd}}^{(\mathrm{eff})}}$
	  \begin{equation}\label{eqB15}
	  	\frac{\overline{{\hat{V}}_{\mathrm{dd}}^{(\mathrm{eff})}}}{V} = \sum\limits_{\alpha}U_{\alpha}n_{\alpha}n_{\alpha_{0}},
	  \end{equation}
	  where $n_{\alpha_{0}}$ is the number density of atoms in the ground state, $n_{\alpha}$ is the number density of atoms in an excited state characterized by the set of quantum numbers $\alpha$, and $U_{\alpha}$ is the coupling constant characterizing the effective Hamiltonian of the interaction between atoms with the set of quantum numbers $\alpha$  and atoms in the ground state $\alpha_{0}$, see \eqref{eqB14}.
	  For a two-level atom, when there is a ground-state level with the set of quantum numbers $\alpha_{0}$ and an excited state with the set of characteristics $\alpha_{1}$, considering only the order of magnitude, we can write the following from formula \eqref{eqB15}:
	  \begin{equation}
	  	\frac{\overline{{\hat{V}}_{\mathrm{dd}}^{(\mathrm{eff})}}}{V} \sim \frac{4\piup}{3}\left| \mathbf{d}_{\alpha_{0}\alpha_{1}} \right|^{2}n_{\alpha_{0}}n_{\alpha_{1}} \sim \frac{4\piup}{3}e^{2}a_{0}^{2}n_{\alpha_{0}}\left( {n - n_{\alpha_{0}}} \right),
	  \end{equation}
	  where $n = n_{\alpha_{0}} + n_{\alpha_{1}}$ is the total number of two-level atoms in the system.
	  For the average value of the interaction energy of atoms in the ground state $\overline{{\hat{V}}_{0}^{(\mathrm{eff})}}$, we have the following expression according to \eqref{eqB14}:
	  \begin{equation}\label{eqB16}
	  	\frac{\overline{{\hat{V}}_{0}^{(\mathrm{eff})}}}{V} \sim U_{0}\left( n_{\alpha_{0}} \right)^{2} = U_{0}\left( {n - n_{\alpha_{1}}} \right)^{2}.
	  \end{equation}
	  We shall assume that the average number density of excited atoms is proportional to the density of the average number of photons in the system $n_{\mathrm{ph}}$.
	  Indeed, if we consider that the energy required to excite an atom is the energy of a single photon $\hbar\omega$ (a two-level atom!), then the energy density $\varepsilon_{\alpha_{1}}$ spent on  the excitation of atoms is given by
	  \begin{equation}\label{eqB17}
	  	\varepsilon_{\alpha_{1}} = \hbar\omega n_{\alpha_{1}}.
	  \end{equation}
	  On the other hand, this represents a certain fraction $\xi$ of the energy of an electromagnetic field with strength $E$
	  \begin{equation}\label{eqB18}
	  	\varepsilon_{\alpha_{1}} = \xi\frac{E^{2}}{4\piup},
	  \end{equation}
	  which can be related to the presence of photons with a density $n_{\mathrm{ph}}$ in the system, responsible for the vector potential $\overline{\left| {\hat{\mathbf{A}}\left( \mathbf{x} \right)} \right|}$, via the formula \cite{28,29,30,31}:
	  \begin{equation}\label{eqB19}
	  	E = \frac{\omega}{c}A.
	  \end{equation}
	  Recalling further the relation \eqref{eqB5} between the vector potential and the density of the photonic component, we have
	  \begin{equation}\label{eqB20}
	  	E^{2} = \frac{\omega^{2}}{c^{2}}{\overline{\left| {\hat{\mathbf{A}}\left( \mathbf{x} \right)} \right|}}^{2} = 4\piup \hbar \omega n_{\mathrm{ph}},
	  \end{equation}
	  from which, by virtue of \eqref{eqB17}--\eqref{eqB20}, we arrive at the previously announced, nearly obvious conclusion:
	  \begin{equation}\label{eqB21}
	  	n_{\alpha_{1}} = \xi n_{\mathrm{ph}}.
	  \end{equation}
	  It can be shown that the coefficient $\xi$ is related to the absorption coefficient of electromagnetic waves by a medium (see, for example, \cite{28}):
	  \begin{equation}\label{eqB22}
	  	\xi = \re^{- \epsilon^{''} L k},
	  \end{equation}
 where $\epsilon^{\prime\prime}$ is the imaginary part of the dielectric permittivity of the medium,  $k$ is the modulus of the wave vector, and $L$ represents the linear dimensions of the medium.
	  Calculating the dielectric permittivity for a medium such as a quantum gas of alkali metal atoms is a separate and rather complex problem \cite{28}.
	  However, for our purposes, we only need the obvious fact that $0 \leq \xi \leq 1$.
	  This is sufficient for comparing the average values of the quantities $\overline{{\hat{V}}_{\mathrm{dd}}^{(\mathrm{eff})}}$, $\overline{{\hat{V}}_{0}^{(\mathrm{eff})}}$ with that of ${\mathcal{\hat V}_{1}}$.
	  Based on \eqref{eqB15}, \eqref{eqB16}, and taking into account \eqref{eqB21}, \eqref{eqB22}, we obtain the following expressions for $\overline{{\hat{V}}_{\mathrm{dd}}^{(\mathrm{eff})}}$, $\overline{{\hat{V}}_{0}^{(\mathrm{eff})}}$:
	  \begin{align}
	  	\frac{\overline{{\hat{V}}_{\mathrm{dd}}^{(\mathrm{eff})}}}{V} &\sim \frac{4\piup}{3}e^{2}\xi a_{0}^{2} n_{\mathrm{ph}}\left( {n - \xi n_{\mathrm{ph}}} \right) = \frac{4\piup}{3}\frac{e^{2}}{a_{0}}\left( {a_{0}^{3}n_{\mathrm{ph}}} \right)\xi\left( {n - \xi n_{\mathrm{ph}}} \right) = \frac{4\piup}{3}\alpha^{2}\left( {a_{0}^{3}n_{\mathrm{ph}}} \right)\left( {m_{1}c^{2}} \right)\xi\left( {n - \xi n_{\mathrm{ph}}} \right),\nonumber\\
	  	\frac{\overline{{\hat{V}}_{0}^{(\mathrm{eff})}}}{V} &\sim \frac{4\piup\hbar^{2}a_{s}}{M}\left( {n - \xi n_{\mathrm{ph}}} \right)^{2} = 4\piup\alpha^{2}\frac{m_{1}}{M}\left( {m_{1}c^{2}} \right)a_{0}^{2}a_{s}\left( {n - \xi n_{\mathrm{ph}}} \right)^{2}.\label{eqB23}
	  \end{align}
	  
	  Using the formulas \eqref{eqB6} further, we arrive at the following relations:
	  \begin{align*}
	  	\frac{\overline{{\hat{V}}_{\mathrm{dd}}^{(\mathrm{eff})}}}{\overline{{\hat{W}}_{1}}} \sim \sqrt{\left( {a_{0}^{3}n_{\mathrm{ph}}} \right)\frac{\hbar\omega}{m_{1}c^{2}}}\frac{\xi\left( {n - \xi n_{\mathrm{ph}}} \right)}{n_{1}}, \\
	  	\frac{\overline{{\hat{V}}_{0}^{(\mathrm{eff})}}}{\overline{{\hat{W}}_{1}}} \sim \frac{m_{1}}{M}\sqrt{\frac{\hbar\omega}{m_{1}c^{2}\left( {a_{0}^{3}n_{\mathrm{ph}}} \right)}}\frac{a_{s}}{a_{0}}\frac{a_{0}^{3}\left( {n - \xi n_{\mathrm{ph}}} \right)^{2}}{n_{1}}.	
	  \end{align*}
	  Or, recalling the arguments in favour of $\overline{{\hat{W}}_{1}} \sim \overline{\mathcal{\hat V}_{1}}$ (see above), we have the following estimates:
	  \begin{align}
	  	\frac{\overline{{\hat{V}}_{\mathrm{dd}}^{(\mathrm{eff})}}}{\overline{\mathcal{\hat{V}}_{1}}} \sim \sqrt{\left( {a_{0}^{3}n_{\mathrm{ph}}} \right)\frac{\hbar\omega}{m_{1}c^{2}}}\frac{\xi\left( {n - \xi n_{\mathrm{ph}}} \right)}{n_{1}},\nonumber\\
	  	\frac{\overline{{\hat{V}}_{0}^{(\mathrm{eff})}}}{\overline{\mathcal{\hat{V}}_{1}}} \sim \frac{m_{1}}{M}\sqrt{\frac{\hbar\omega}{m_{1}c^{2}\left( {a_{0}^{3}n_{\mathrm{ph}}} \right)}}\frac{a_{s}}{a_{0}}\left( {a_{0}^{3}n_{1}} \right)\left( \frac{ {n - \xi n_{\mathrm{ph}}} }{n_{1}} \right)^{2}.\label{eqB24}
	  \end{align}
	  For numerical estimates based on relations \eqref{eqB24}, let us once again refer to the parameter values presented following formula \eqref{eqB9}, citing \cite{37,36}, which, via \eqref{eqB10}, \eqref{eqB11}, led to the estimate \eqref{eqB12}.
	  We also note that the ratios of the electron mass to the mass of an atom for $^{23}$Na and  $^{87}$Rb are as follows:
	  \begin{equation}\label{eqB25}
	  	\frac{m_{1}}{M_{\mathrm{Na}}} \approx 2.39 {\times} 10^{- 5}, \quad \frac{m_{1}}{M_{\mathrm{Rb}}} \approx 6.31 {\times} 10^{- 6},
	  \end{equation} 
	  while the $s$-wave scattering lengths are estimated as follows: for the singlet state of sodium $a_{s} \approx 34 a_{0}$, and for its triplet state $a_{s} \approx 54 a_{0}$; for rubidium, the corresponding values are $a_{s} \approx 90a_{0}$ for the singlet state and $a_{s} \sim 100a_{0}$ for the triplet state (see, for example, \cite{1, 27}).
	  For the following estimates, we take the maximum value $a_{s} \sim 100 a_{0}$.
	  To this, we also add the values of the atomic number densities typical of experiments with low-temperature gases $n \sim 10^{12} {\div} 10^{15}$~cm$^{- 3}$, which can again be obtained from \cite{1, 27, 28} as well as from certain references cited therein.
	  Then, using the values provided above and taking into account formulas \eqref{eqB10}, \eqref{eqB11}, \eqref{eqB25}, we arrive at the following estimates:
	  \begin{equation}\label{eqB26}
	  	\frac{\overline{{\hat{V}}_{\mathrm{dd}}^{(\mathrm{eff})}}}{\overline{\mathcal{\hat{V}}_{1}}} \sim \left( {10^{- 10} {\div} 10^{- 8}} \right)\frac{\xi\left( {n - \xi n_{\mathrm{ph}}} \right)}{n_{1}},\quad
	  	\frac{\overline{{\hat{V}}_{0}^{(\mathrm{eff})}}}{\overline{\mathcal{\hat{V}}_{1}}} \sim \left( {10^{- 14} {\div} 10^{- 11}} \right)\left( \frac{{n - \xi n_{\mathrm{ph}}} }{n_{1}} \right)^{2}.
	  \end{equation}
	  The following considerations should also be added to these estimates.
	  Recall that $n_{1}$ is the  number density of ``electrons'' (or ``ion cores'') in the system, while $n$ is the number density of ``atoms''.
	  Note also that we are dealing with a low-temperature gas of bosons (though we assume that the Bose--Einstein condensation point has not been reached).
	  In this case, the fraction of free electrons and ion cores is small compared to that of their bound states --- the atoms \cite{40, 41}.
	  That is, in \eqref{eqB26}, one can assume that $n \sim n_{1}$.
	  Then, given that $0 \leq \xi \leq 1$, it follows from \eqref{eqB26} that the inequalities
	  \begin{equation}\label{eqB27}
	  	\frac{\overline{{\hat{V}}_{\mathrm{dd}}^{(\mathrm{eff})}}}{\overline{\mathcal{\hat{V}}_{1}}} \ll 1, \quad
	  	\frac{\overline{{\hat{V}}_{0}^{(\mathrm{eff})}}}{\overline{\mathcal{\hat{V}}_{1}}} \ll 1,
	  \end{equation} 
	  are satisfied by a wide margin, given the validity of the physical characteristics of the system used for the estimates in this Appendix.
	  
	  Naturally, certain objections may be raised against the approximations and assumptions used to obtain the estimates \eqref{eqB12}, \eqref{eqB27}, not least because some of the data used for these estimates, although drawn from actual experiments, pertain to stationary systems (often even non-equilibrium ones).
	  However, given the absence of such data for systems undergoing evolution, this is unavoidable.
	  Nevertheless, the estimates carried out here may indicate the existence of ranges for the system's physical characteristics within which the results obtained and presented in this paper can be realized during the evolution of the medium towards a certain stationary state.
	  
	  Let us also recall that, in this paper, the system temperature was assumed to be higher than the degeneracy temperatures of its components.
	  This allowed us to disregard the possibility of forming Bose--Einstein condensate fractions in the system.
	  Regarding the possibility of realizing a Bose-condensate state of photons in quantum gases, as well as the possible coexistence of a Bose-condensate of photons and a Bose-condensate of atoms see \cite{7,8}.
	  However, these works deal with equilibrium systems.
	  The problem of relaxation processes in ultracold gases of atoms interacting with photons in the presence of a Bose--Einstein condensate of atoms, of photons, or of both, remains to be solved.
	  Constructing a kinetic or hydrodynamic theory for a gas, even in the absence of photons, but in the presence of a Bose-condensate fraction, is a non-trivial task.
	  This can be verified by reading, for example, \cite{41,42}, where such problems (without photons!) are solved within the framework of the reduced description method.
	  However, some studies towards constructing non-equilibrium models of photon condensation are currently available, see~\cite{43}.

	  \section{Methods for calculating average values of commutators}\label{appendixA}
	  
	  As previously noted, to obtain expressions \eqref{eq64}, \eqref{eq67}, it is necessary to calculate the average values of commutators of the type
	  \begin{equation}\label{eqA1}
	  	\left[ {\hat \eta _{\alpha '}^ + \left( {{\mathbf{p'}}} \right){{\hat \eta }_{\beta '}}\left( {{\mathbf{p'}} + {\mathbf{k'}}} \right)\hat C_{\lambda '}^ + \left( {{\mathbf{k'}}} \right),\hat \eta _\beta ^ + \left( {{\mathbf{p}} + {{\mathbf{k}}_2}} \right){{\hat \eta }_\alpha }\left( {\mathbf{p}} \right){{\hat C}_{{\lambda _1}}}\left( {{{\mathbf{k}}_1}} \right)} \right]
	  \end{equation}
	  with the statistical operator ${\rho ^{(0)}}\left( {f,n} \right) = \rho _{\mathrm{part}}^{(0)}(f)\rho _{\mathrm{ph}}^{(0)}\left( n \right)$, see \eqref{eq43}--\eqref{eq44}, (\eqref{eq60}--\eqref{eq63}):
	  \begin{equation}\label{eqA2}
	  	\operatorname{Sp}{\rho ^{(0)}}\left( {f,n} \right)\left[ {\hat \eta _{\alpha '}^ + \left( {{\mathbf{p'}}} \right){{\hat \eta }_{\beta '}}\left( {{\mathbf{p'}} + {\mathbf{k'}}} \right)\hat C_{\lambda '}^ + \left( {{\mathbf{k'}}} \right),\hat \eta _\beta ^ + \left( {{\mathbf{p}} + {{\mathbf{k}}_2}} \right){{\hat \eta }_\alpha }\left( {\mathbf{p}} \right){{\hat C}_{{\lambda _1}}}\left( {{{\mathbf{k}}_1}} \right)} \right].
	  \end{equation}
	  
	  Let us demonstrate the method for calculating the average values of such commutators using the specific example of \eqref{eqA1}, \eqref{eqA2}.
	  To do this, we use the fact that the statistical operator of the system  ${\rho ^{(0)}}\left( {f,n} \right)$ factorizes into the product of the statistical operators of the atomic and photonic subsystems.
	  This implies that calculating averages involving the statistical operator $\rho _{\mathrm{ph}}^{(0)}\left( n \right)$ can be performed independently of calculating averages involving the statistical operator $\rho _{\mathrm{part}}^{(0)}\left( n \right)$.
	  First, we note that the averages of commutators of the type \eqref{eqA1} with $\rho _{\mathrm{ph}}^{(0)}\left( n \right)$ can be represented schematically in the following form
	  \begin{equation}\label{eqA3}
	  	\operatorname{Sp}\rho _{\mathrm{ph}}^{(0)}\left[ {\hat A\hat C_{\lambda '}^ + \left( {{\mathbf{k'}}} \right),\hat B{{\hat C}_\lambda }\left( {\mathbf{k}} \right)} \right],
	  \end{equation}
	  where the operators $\hat A$, $\hat B$ pertain to the atomic subsystem, commute with the photon creation and annihilation operators, but do not commute with each other.
	  Due to this circumstance, we can write the following:
	  \begin{align*}
	  	&\operatorname{Sp}\rho _{\mathrm{ph}}^{(0)}\left[ {\hat A\hat C_{\lambda '}^ + \left( {{\mathbf{k'}}} \right),\hat B{{\hat C}_{{\lambda _1}}}\left( {{{\mathbf{k}}_1}} \right)} \right] = \hat A\hat B \operatorname{Sp}\rho _{\mathrm{ph}}^{(0)}\hat C_{\lambda '}^ + \left( {{\mathbf{k'}}} \right){\hat C_{{\lambda _1}}}\left( {{{\mathbf{k}}_1}} \right) - \hat B\hat A\operatorname{Sp}\rho _{\mathrm{ph}}^{(0)}{\hat C_{{\lambda _1}}}\left( {{{\mathbf{k}}_1}} \right)\hat C_{\lambda '}^ + \left( {{\mathbf{k'}}} \right)  \\
	  &= \hat A\hat B{n_{{\lambda _1}\lambda '}}\left( {{{\mathbf{k}}_1},{\mathbf{k'}}} \right) - \hat B\hat A\left( {{\delta _{\lambda \lambda '}}\Delta \left( {{{\mathbf{k}}_1} - {\mathbf{k'}}} \right) + {n_{{\lambda _1}\lambda '}}\left( {{{\mathbf{k}}_1},{\mathbf{k'}}} \right)} \right) \\
	  &	= {n_{{\lambda _1}\lambda '}}\left( {{{\mathbf{k}}_1},{\mathbf{k'}}} \right)\left[ {\hat A,\hat B} \right] - \hat B\hat A{\delta _{\lambda \lambda '}}\Delta \left( {{{\mathbf{k}}_1} - {\mathbf{k'}}} \right),
	  \end{align*}
	  where ${n_{{\lambda _1}\lambda '}}\left( {{{\mathbf{k}}_1},{\mathbf{k'}}} \right)$ is the single-particle photon density matrix calculated in accordance with \eqref{eq42}.
	  Then, for further calculations involving the statistical operator of the entire system, it is necessary to evaluate $\operatorname{Sp}\rho _{\mathrm{part}}^{(0)}\dots$ for various combinations of the operators $\hat A$, $\hat B$
	  \begin{align}
	  	&\operatorname{Sp}{\rho ^{(0)}}\left( {f,n} \right)\left[ {\hat A\hat C_{\lambda '}^ + \left( {{\mathbf{k'}}} \right),\hat B{{\hat C}_{{\lambda _1}}}\left( {{{\mathbf{k}}_1}} \right)} \right]  \nonumber\\
	  	&={n_{{\lambda _1}\lambda '}}\left( {{{\mathbf{k}}_1},{\mathbf{k'}}} \right)\operatorname{Sp}\rho _{\mathrm{part}}^{(0)}\left[ {\hat A,\hat B} \right] - {\delta _{\lambda \lambda '}}\Delta \left( {{{\mathbf{k}}_1} - {\mathbf{k'}}} \right)\operatorname{Sp}\rho _{\mathrm{part}}^{(0)}\hat B\hat A,
	  	\label{eqA4}
	  \end{align} 
	  or 
	  \begin{align}
	  &	\operatorname{Sp}{\rho ^{(0)}}\left( {f,n} \right)\left[ {\hat A\hat C_{\lambda '}^ + \left( {{\mathbf{k'}}} \right),\hat B{{\hat C}_{{\lambda _1}}}\left( {{{\mathbf{k}}_1}} \right)} \right]  \nonumber\\
	  	&={n_{{\lambda _1}\lambda '}}\left( {{{\mathbf{k}}_1},{\mathbf{k'}}} \right)\operatorname{Sp}\rho _{\mathrm{part}}^{(0)}\hat A\hat B - \left( {{\delta _{\lambda \lambda '}}\Delta \left( {{{\mathbf{k}}_1} - {\mathbf{k'}}} \right) + {n_{{\lambda _1}\lambda '}}\left( {{{\mathbf{k}}_1},{\mathbf{k'}}} \right)} \right)\operatorname{Sp}\rho _{\mathrm{part}}^{(0)}\hat B\hat A. \label{eqA5}
	  \end{align}
	  As will be shown later, both of these expressions will be useful to us.
	  As can be seen from comparing expressions \eqref{eqA3} and \eqref{eqA2}, the operators $\hat A$, $\hat B$ are to be understood as the following operators associated with the atomic system:
	  \begin{equation}\label{eqA6}
	  	\hat A = \hat \eta _{\alpha '}^ + \left( {{\mathbf{p'}}} \right){\hat \eta _{\beta '}}\left( {{\mathbf{p'}} + {\mathbf{k'}}} \right),	\quad \hat B = \hat \eta _\beta ^ + \left( {{\mathbf{p}} + {{\mathbf{k}}_2}} \right){\hat \eta _\alpha }\left( {\mathbf{p}} \right),
	  \end{equation}
	  leading us to the following formulas:
	  \begin{align}
	  	\operatorname{Sp}\rho _{\mathrm{part}}^{(0)}\hat A\hat B &= \operatorname{Sp}\rho _{\mathrm{part}}^{(0)}\hat \eta _{\alpha '}^ + \left( {{\mathbf{p'}}} \right)
	  	{\hat \eta _{\beta '}}\left( {{\mathbf{p'}} + {\mathbf{k'}}} \right)\hat \eta _\beta ^ + \left( {{\mathbf{p}} + {{\mathbf{k}}_2}} \right){\hat \eta _\alpha }\left( {\mathbf{p}} \right) \nonumber\\
	  &= {f_{\beta '\alpha '}}\left( {{\mathbf{p'}} + {\mathbf{k'}},{\mathbf{p'}}} \right){f_{\alpha \beta }}\left( {{\mathbf{p}},{\mathbf{p}} + {{\mathbf{k}}_2}} \right) \nonumber\\
	  	&+ {f_{\alpha \alpha '}}\left( {{\mathbf{p}},{\mathbf{p'}}} \right)\left\{ {{\delta _{\beta \beta '}}\Delta \left( {{\mathbf{p'}} + {\mathbf{k'}} - {\mathbf{p}} - {{\mathbf{k}}_2}} \right) + {f_{\beta '\beta }}\left( {{\mathbf{p'}} + {\mathbf{k'}},{\mathbf{p}} + {{\mathbf{k}}_2}} \right)} \right\}, \label{eqA7}
	  \end{align}
	  \begin{align}
	  &	\operatorname{Sp}\rho _{\mathrm{part}}^{(0)}\hat B\hat A = \operatorname{Sp}\rho _{\mathrm{part}}^{(0)}\hat \eta _\beta ^ + \left( {{\mathbf{p}} + {{\mathbf{k}}_2}} \right){\hat \eta _\alpha }\left( {\mathbf{p}} \right)\hat \eta _{\alpha '}^ + \left( {{\mathbf{p'}}} \right){\hat \eta _{\beta '}}\left( {{\mathbf{p'}} + {\mathbf{k'}}} \right) \nonumber\\
	  	&= {f_{\beta '\alpha '}}\left( {{\mathbf{p'}} + {\mathbf{k'}},{\mathbf{p'}}} \right){f_{\alpha \beta }}\left( {{\mathbf{p}},{\mathbf{p}} + {{\mathbf{k}}_2}} \right) + {f_{\beta '\beta }}\left( {{\mathbf{p'}} + {\mathbf{k'}},{\mathbf{p}} + {{\mathbf{k}}_2}} \right)\left\{ {{\delta _{\alpha \alpha '}}\Delta \left( {{\mathbf{p}} - {\mathbf{p'}}} \right) + {f_{\alpha \alpha '}}\left( {{\mathbf{p}},{\mathbf{p'}}} \right)} \right\},\label{eqA8}
	  \end{align}
	  \begin{equation}\label{eqA10}
	  	\operatorname{Sp}\rho _{\mathrm{part}}^{(0)}\left[ {\hat A,\hat B} \right] = {f_{\alpha \alpha '}}\left( {{\mathbf{p}},{\mathbf{p'}}} \right){\delta _{\beta \beta '}}\Delta \left( {{\mathbf{p'}} + {\mathbf{k'}} - {\mathbf{p}} - {{\mathbf{k}}_2}} \right) - {\delta _{\alpha \alpha '}}\Delta \left( {{\mathbf{p}} - {\mathbf{p'}}} \right){f_{\beta '\beta }}\left( {{\mathbf{p'}} + {\mathbf{k'}},{\mathbf{p}} + {{\mathbf{k}}_2}} \right),
	  \end{equation}
	  where functions of the type ${f_{\alpha \alpha '}}\left( {{\mathbf{p}},{\mathbf{p'}}} \right)$ are single-particle density matrices for the atomic subsystem, determined in accordance with \eqref{eq41}.
	  In expressions \eqref{eqA7}, \eqref{eqA8}, questions may arise regarding the terms  ${f_{\beta '\alpha '}}\left( {{\mathbf{p'}} + {\mathbf{k'}},{\mathbf{p'}}} \right){f_{\alpha \beta }}\left( {{\mathbf{p}},{\mathbf{p}} + {{\mathbf{k}}_2}} \right)$ on the right-hand side.
	  However, the contribution of such terms to the expressions for the collision integrals is zero, because the processes described by the arguments of these density matrices are forbidden by the laws of conservation of momentum (see \eqref{eq32}, as well as \cite{18}).
	  Therefore, in the following, we will use for $\operatorname{Sp}\rho _{\mathrm{part}}^{(0)}\hat A\hat B$, $\operatorname{Sp}\rho _{\mathrm{part}}^{(0)}\hat B\hat A$ the formulas below:
	  \begin{equation}\label{eqA11}
	  	\operatorname{Sp}\rho _{\mathrm{part}}^{(0)}\hat A\hat B \Rightarrow {f_{\alpha \alpha '}}\left( {{\mathbf{p}},{\mathbf{p'}}} \right)\left\{ {{\delta _{\beta \beta '}}\Delta \left( {{\mathbf{p'}} + {\mathbf{k'}} - {\mathbf{p}} - {{\mathbf{k}}_2}} \right) + {f_{\beta '\beta }}\left( {{\mathbf{p'}} + {\mathbf{k'}},{\mathbf{p}} + {{\mathbf{k}}_2}} \right)} \right\},
	  \end{equation}
	  \begin{equation}\label{eqA12}
	  	\operatorname{Sp}\rho _{\mathrm{part}}^{(0)}\hat B\hat A \Rightarrow {f_{\beta '\beta }}\left( {{\mathbf{p'}} + {\mathbf{k'}},{\mathbf{p}} + {{\mathbf{k}}_2}} \right)\left\{ {{\delta _{\alpha \alpha '}}\Delta \left( {{\mathbf{p}} - {\mathbf{p'}}} \right) + {f_{\alpha \alpha '}}\left( {{\mathbf{p}},{\mathbf{p'}}} \right)} \right\},
	  \end{equation}
	  where the ``arrow $ \Rightarrow $'' signifies that the aforementioned terms have been neglected.
	  Note that the expression~\eqref{eqA10} for $\operatorname{Sp}\rho _{\mathrm{part}}^{(0)}\left[ {\hat A,\hat B} \right]$ remains unchanged.
	  Formulas analogous to \eqref{eqA3}--\eqref{eqA12} must be derived for the averages of all double commutators appearing in \eqref{eq60}, \eqref{eq61}; after this it becomes possible to arrive at the expressions \eqref{eq64}, \eqref{eq67} for the collision integrals in the most general case, namely, for a spatially inhomogeneous and anisotropic system of hydrogen-like atoms interacting with photons.
	  
	  Let us now recall that the greatest simplification of the expressions for the collision integrals \eqref{eq69}, \eqref{eq70} occurs when a spatially homogeneous and isotropic system approaches a state close to equilibrium, in which the single-particle density matrices of excited atoms must take the form \eqref{eq72}.
	  Let us consider expressions \eqref{eqA10}--\eqref{eqA12} for the spatially homogeneous and isotropic case, taking \eqref{eq72} into account:
	  \begin{equation}\label{eqA13}
	  	\operatorname{Sp}\rho _{\mathrm{part}}^{(0)}\hat A\hat B \Rightarrow \Delta \left( {{\mathbf{p}} - {\mathbf{p'}}} \right)\Delta \left( {{\mathbf{k'}} - {{\mathbf{k}}_2}} \right){\delta _{\beta \beta '}}{\delta _{\alpha \alpha '}}{f_\alpha }\left( {\mathbf{p}} \right)\left\{ {1 + {f_\beta }\left( {{\mathbf{p}} + {{\mathbf{k}}_2}} \right)} \right\},	
	  \end{equation}
	  \begin{equation}\label{eqA14}
	  	\operatorname{Sp}\rho _{\mathrm{part}}^{(0)}\hat B\hat A \Rightarrow \Delta \left( {{\mathbf{p}} - {\mathbf{p'}}} \right)\Delta \left( {{\mathbf{k'}} - {{\mathbf{k}}_2}} \right){\delta _{\beta \beta '}}{\delta _{\alpha \alpha '}}{f_\beta }\left( {{\mathbf{p}} + {{\mathbf{k}}_2}} \right)\left\{ {1 + {f_\alpha }\left( {\mathbf{p}} \right)} \right\},
	  \end{equation}
	  \begin{equation}\label{eqA15}
	  	\operatorname{Sp}\rho _{\mathrm{part}}^{(0)}\left[ {\hat A,\hat B} \right] = \Delta \left( {{\mathbf{p}} - {\mathbf{p'}}} \right)\Delta \left( {{\mathbf{k'}} - {{\mathbf{k}}_2}} \right){\delta _{\beta \beta '}}{\delta _{\alpha \alpha '}}\left\{ {{f_\alpha }\left( {\mathbf{p}} \right) - {f_\beta }\left( {{\mathbf{p}} + {{\mathbf{k}}_2}} \right)} \right\}.
	  \end{equation}
	  Next, it should be noted that in the expression for the collision integral $L_{{\lambda _1},{\lambda _2}}^{(2)}\left( {{k_1};f,n} \right)$ [see \eqref{eq69}, \eqref{eq70}], the delta function $\delta \left( {{\varepsilon _{\alpha '}}\left( {{\mathbf{p'}}} \right) - {\varepsilon _{\beta '}}\left( {{\mathbf{p'}} + {\mathbf{k'}}} \right) + \omega \left( {{\mathbf{k'}}} \right)} \right)$ appears alongside the average \eqref{eqA2} of the commutator chosen as an example.
	  Consequently, we can rewrite expressions \eqref{eqA13}--\eqref{eqA15} as follows:
	  \begin{align}
	  	&\delta \left( {{\varepsilon _{\alpha '}}\left( {{\mathbf{p'}}} \right) - {\varepsilon _{\beta '}}\left( {{\mathbf{p'}} + {\mathbf{k'}}} \right) + \omega \left( {{\mathbf{k'}}} \right)} \right)\operatorname{Sp}\rho _{\mathrm{part}}^{(0)}\hat A\hat B \nonumber\\
	  &	\Rightarrow \Delta \left( {{\mathbf{p}} - {\mathbf{p'}}} \right)\Delta \left( {{\mathbf{k'}} - {{\mathbf{k}}_2}} \right){\delta _{\beta \beta '}}{\delta _{\alpha \alpha '}}\delta \left( {{\varepsilon _\alpha }\left( {\mathbf{p}} \right) - {\varepsilon _\beta }\left( {{\mathbf{p}} + {{\mathbf{k}}_2}} \right) + \omega \left( {{{\mathbf{k}}_2}} \right)} \right)\nonumber\\
	 &\times {f_\alpha }\left( {\mathbf{p}} \right)\left\{ {1 + {f_\beta }\left( {{\mathbf{p}} + {{\mathbf{k}}_2}} \right)} \right\}, \label{eqA16}
	  \end{align} 
	  \begin{align}
	  	&\delta \left( {{\varepsilon _{\alpha '}}\left( {{\mathbf{p'}}} \right) - {\varepsilon _{\beta '}}\left( {{\mathbf{p'}} + {\mathbf{k'}}} \right) + \omega \left( {{\mathbf{k'}}} \right)} \right)\operatorname{Sp}\rho _{\mathrm{part}}^{(0)}\hat B\hat A \nonumber\\
	  	&\Rightarrow \Delta \left( {{\mathbf{p}} - {\mathbf{p'}}} \right)\Delta \left( {{\mathbf{k'}} - {{\mathbf{k}}_2}} \right){\delta _{\beta \beta '}}{\delta _{\alpha \alpha '}}\delta \left( {{\varepsilon _\alpha }\left( {\mathbf{p}} \right) - {\varepsilon _\beta }\left( {{\mathbf{p}} + {{\mathbf{k}}_2}} \right) + \omega \left( {{{\mathbf{k}}_2}} \right)} \right)\nonumber\\
	  	&\times{f_\beta }\left( {{\mathbf{p}} + {{\mathbf{k}}_2}} \right)\left\{ {1 + {f_\alpha }\left( {\mathbf{p}} \right)} \right\}, \label{eqA17}
	  \end{align} 
	  \begin{align}
	  	&\delta \left( {{\varepsilon _{\alpha '}}\left( {{\mathbf{p'}}} \right) - {\varepsilon _{\beta '}}\left( {{\mathbf{p'}} + {\mathbf{k'}}} \right) + \omega \left( {{\mathbf{k'}}} \right)} \right)\operatorname{Sp}\rho _{\mathrm{part}}^{(0)}\left[ {\hat A,\hat B} \right] \nonumber\\
	  &	= \Delta \left( {{\mathbf{p}} - {\mathbf{p'}}} \right)\Delta \left( {{\mathbf{k'}} - {{\mathbf{k}}_2}} \right){\delta _{\beta \beta '}}{\delta _{\alpha \alpha '}}\delta \left( {{\varepsilon _\alpha }\left( {\mathbf{p}} \right) - {\varepsilon _\beta }\left( {{\mathbf{p}} + {{\mathbf{k}}_2}} \right) + \omega \left( {{{\mathbf{k}}_2}} \right)} \right)\nonumber\\
	  &\times\left\{ {{f_\alpha }\left( {\mathbf{p}} \right) - {f_\beta }\left( {{\mathbf{p}} + {{\mathbf{k}}_2}} \right)} \right\}.  \label{eqA18}
	  \end{align}
	  
	  We further note that using the explicit form \eqref{eq72} of atomic distribution functions, we can verify the validity of the equalities,
	  \begin{align}
	  	&\delta \left( {{\varepsilon _\alpha }\left( {\mathbf{p}} \right) - {\varepsilon _\beta }\left( {{\mathbf{p}} + {{\mathbf{k}}_2}} \right) + \omega \left( {{{\mathbf{k}}_2}} \right)} \right){f_\alpha }\left( {\mathbf{p}} \right)\left\{ {1 + {f_\beta }\left( {{\mathbf{p}} + {{\mathbf{k}}_2}} \right)} \right\} \nonumber\\
	  	&= \delta \left( {{\varepsilon _\alpha }\left( {\mathbf{p}} \right) - {\varepsilon _\beta }\left( {{\mathbf{p}} + {{\mathbf{k}}_2}} \right) + \omega \left( {{{\mathbf{k}}_2}} \right)} \right)\exp \left( {\frac{{\omega \left( {{{\mathbf{k}}_2}} \right)}}{T}} \right){f_\beta }\left( {{\mathbf{p}} + {{\mathbf{k}}_2}} \right)\left\{ {1 + {f_\alpha }\left( {\mathbf{p}} \right)} \right\}, \label{eqA19}
	  \end{align}
	  from which it follows that
	  \begin{align}
	  	&\delta \left( {{\varepsilon _\alpha }\left( {\mathbf{p}} \right) - {\varepsilon _\beta }\left( {{\mathbf{p}} + {{\mathbf{k}}_2}} \right) + \omega \left( {{{\mathbf{k}}_2}} \right)} \right)\operatorname{Sp}\rho _{\mathrm{part}}^{(0)}\hat A\hat B \nonumber\\
	  &	= \delta \left( {{\varepsilon _\alpha }\left( {\mathbf{p}} \right) - {\varepsilon _\beta }\left( {{\mathbf{p}} + {{\mathbf{k}}_2}} \right) + \omega \left( {{{\mathbf{k}}_2}} \right)} \right)\exp \left( {\frac{{\omega \left( {{{\mathbf{k}}_2}} \right)}}{T}} \right)\operatorname{Sp}\rho _{\mathrm{part}}^{(0)}\hat B\hat A. \label{eqA20}
	  \end{align}
	  Then,
	  \begin{align*}
	  &	\delta \left( {{\varepsilon _\alpha }\left( {\mathbf{p}} \right) - {\varepsilon _\beta }\left( {{\mathbf{p}} + {{\mathbf{k}}_2}} \right) + \omega \left( {{{\mathbf{k}}_2}} \right)} \right)\left\{ {\operatorname{Sp}\rho _{\mathrm{part}}^{(0)}\hat A\hat B - \operatorname{Sp}\rho _{\mathrm{part}}^{(0)}\hat B\hat A} \right\} \\
	  &	= \delta \left( {{\varepsilon _\alpha }\left( {\mathbf{p}} \right) - {\varepsilon _\beta }\left( {{\mathbf{p}} + {{\mathbf{k}}_2}} \right) + \omega \left( {{{\mathbf{k}}_2}} \right)} \right)\operatorname{Sp}\rho _{\mathrm{part}}^{(0)}\hat B\hat A\left\{ {\exp \left( {\frac{{\omega \left( {{{\mathbf{k}}_2}} \right)}}{T}} \right) - 1} \right\},
	  \end{align*}
	  namely,
	  \begin{equation}\label{eqA21}
	  	\operatorname{Sp}\rho _{\mathrm{part}}^{(0)}\hat B\hat A = {\left\{ {\exp \left( {\frac{{\omega \left( {{{\mathbf{k}}_2}} \right)}}{T}} \right) - 1} \right\}^{ - 1}}\operatorname{Sp}\rho _{\mathrm{part}}^{(0)}\left[ {\hat A,\hat B} \right] = {n^{(0)}}\left( {{{\mathbf{k}}_2}} \right)\operatorname{Sp}\rho _{\mathrm{part}}^{(0)}\left[ {\hat A,\hat B} \right],
	  \end{equation} 
	  where $\operatorname{Sp}\rho _{\mathrm{part}}^{(0)}\left[ {\hat A,\hat B} \right]$ is given by expression \eqref{eqA15}, or, taking into account the importance of the delta function's presence, by expression \eqref{eqA18}.
	  Thus, the equilibrium photon distribution function ${n^{(0)}}\left( {{{\mathbf{k}}_2}} \right)$ appears in the collision integrals $L_{{\lambda _1},{\lambda _2}}^{(2)}\left( {{k_1};f,n} \right)$, $L_{{\alpha _1},{\alpha _1}}^{(2)}\left( {{p_1};f,n} \right)$, see  \eqref{eq75}.
	  
	  Formulas analogous to \eqref{eqA13}--\eqref{eqA21} must be derived for the averages of all double commutators appearing in \eqref{eq60}, \eqref{eq61}; after this it becomes possible to arrive at the expressions \eqref{eq74}, \eqref{eq79} for the collision integrals in the simplest case, that is, for a spatially homogeneous and isotropic system, when the subsystem of atoms is described by ordinary Bose distribution functions \eqref{eq72}.
	  
	  Using techniques analogous to \eqref{eqA19}, \eqref{eqA20}, one can show that the relaxation time $\tau _\mathrm{r}^{\mathrm{ph}}\left( k \right)$, defined by formula \eqref{eq76} (we repeat it here for convenience)
	  \begin{equation*}
	  	\frac{1}{{\tau _\mathrm{r}^{\mathrm{ph}}\left( k \right)}} = \sum\limits_{\lambda  = 1}^2 {\sum\limits_{\mathbf{p}} {\sum\limits_{\alpha ,\beta } {\delta \left( {{\varepsilon _\alpha }\left( {\mathbf{p}} \right) - {\varepsilon _\beta }\left( {{\mathbf{p}} + {\mathbf{k}}} \right) + \omega \left( {\mathbf{k}} \right)} \right){F_{\beta ,\alpha ,\lambda }}\left( {{\mathbf{p}}, - {\mathbf{k}}} \right){F_{\alpha ,\beta ,\lambda }}\left( {{\mathbf{p}},{\mathbf{k}}} \right)\left\{ {{f_\alpha }\left( {\mathbf{p}} \right) - {f_\beta }\left( {{\mathbf{p}} + {\mathbf{k}}} \right)} \right\}} } } ,
	  \end{equation*}
	  is positive.
	  To do this, one should note that, by virtue of \eqref{eq72}, the quantity 
	  \begin{equation}\label{eqA22}
	  	\delta \left( {{\varepsilon _\alpha }\left( {\mathbf{p}} \right) - {\varepsilon _\beta }\left( {{\mathbf{p}} + {\mathbf{k}}} \right) + \omega \left( {\mathbf{k}} \right)} \right)\left\{ {{f_\alpha }\left( {\mathbf{p}} \right) - {f_\beta }\left( {{\mathbf{p}} + {\mathbf{k}}} \right)} \right\},
	  \end{equation}
	  is positive, and in accordance with the properties of the tensor functions ${F_{\alpha ,\beta ,\lambda }}\left( {{\mathbf{p}},{\mathbf{k}}} \right)$ [see \eqref{eq33}--\eqref{eq35}] the following expression is valid
	  \begin{equation}\label{eqA23}
	  	{F_{\beta ,\alpha ,\lambda }}\left( {{\mathbf{p}}, - {\mathbf{k}}} \right){F_{\alpha ,\beta ,\lambda }}\left( {{\mathbf{p}},{\mathbf{k}}} \right) = {\left| {{F_{\alpha ,\beta ,\lambda }}\left( {{\mathbf{p}},{\mathbf{k}}} \right)} \right|^2}.
	  \end{equation}

	\bibliographystyle{cmpj}

\begin{thebibliography}{99}
	\bibitem{1}
	Pitaevskii~L.~P., Stringari~S., Bose-Einstein Condensation, Clarendon Press, Oxford, 2003.	
	\bibitem{2}
	Anderson~M.~H., Ensher~J.~R., Matthews~M.~R., Wieman~C.~E., Cornell~E.~A., Science, 1995, \textbf{269}, 198, \doi{10.1126/science.269.5221.198}.
	\bibitem{3}
	Davis~K.~B., Mewes~M.~O., Andrews~M.~R., van Druten~N.~J., Durfee~D.~S., Kurn~D.~M., Ketterle~W., Phys. Rev. Lett., 1995, \textbf{75}, 3969, \doi{10.1103/PhysRevLett.75.3969}.
	\bibitem{4}
	Klaers~J., Schmitt~J., Vewinger~F., Weitz~M., Nature, 2010, \textbf{468}, 545, \doi{10.1038/nature09567}.
	\bibitem{5}
	Klaers~J., Schmitt~J., Damm~T., Dung~D., Vewinger~F., Weitz~M., Proc. SPIE, 2013, \textbf{8600}, 86000L, \doi {10.1117/12.2001831}.
	\bibitem{6}
	Slyusarenko~Y.~V., Sliusarenko~O.~Y., J. Math. Phys., 2017, \textbf{58}, 1133021, \doi{10.1063/1.5010334}.
	\bibitem{7}	
	Kruchkov~A., Slyusarenko~Y., Phys. Rev. A, 2013, \textbf{88}, 013615, \doi{10.1103/PhysRevA.88.013615}.
	\bibitem{8}
	Boichenko~N., Slyusarenko~Y., Condens. Matter Phys., 2015, \textbf{18}, 43002, \doi{10.5488/CMP.18.43002}.
	\bibitem{9}
	Peletmiskii~A.~S., Slyusarenko~Yu.~V., Sotnikov~A.~G., Theory of Exotic States in Quantum Fermi and Bose Systems, Naukova Dumka, Kyiv, 2023 (in Ukrainian).
	\bibitem{10}
	Euler~H., Kockel~B., Naturwissenschaften, 1935, \textbf{23}, 246, \doi{10.1007/BF01493898}.
	\bibitem{11}
	Akhieser~A., Landau~L.,  Pomeranchook~I., Nature, 1936, \textbf{138}, 206, \doi{10.1038/138206a0}.
	\bibitem{12}
	Slyusarenko~Yu.~V., Ryzha~I.~A., Kirdin~A.~I., Low Temp. Phys., 2025, \textbf{51}, No.~8, 1079--1093 \doi{10.1063/10.0037237}.
	\bibitem{13}
	Altschul~B., Astropart. Phys., 2008, \textbf{29}, 290, \doi{10.1016/j.astropartphys.2008.02.006}.
	\bibitem{14}
	P\'erez Rojas~H., Rodr\'iguez Querts~E., Eur. Phys. J. C, 2014, \textbf{74}, 2899, \doi{10.1140/epjc/s10052-014-2899-y}.
	\bibitem{15}
	Saglam~Z., Sahin~G., J. Mod. Phys., 2015, \textbf{6}, 937, \doi{10.4236/jmp.2015.67098}.
	\bibitem{16}
	Firstenberg~O., Peyronel~T., Liang Q.-Y., Gorshkov~A.~V., Lukin~M.~D., Vuleti\'c~V., Nature, 2013, \textbf{502}, 71--75, \doi{10.1038/nature12512}.
	\bibitem{17}
	Peletminskii~S.~V., Slyusarenko~Y.~V., J. Math. Phys., 2005, \textbf{46}, 022301, \doi{10.1063/1.1812359}.
	\bibitem{18-1}
	Peletminskii~S.,Yatsenko~A., Sov. Phys. JETP, 1968, \textbf{26}, 773
	\bibitem{18}
	Akhiezer~A.~I., Peletminskii~S.~V., Methods of Statistical Physics, Pergamon, Oxford, 1981, \doi{10.1016/C2013-0-05932-4}.
	\bibitem{19}
	Zagorodny~A.~G., Slyusarenko~Yu.~V., Shulga~S.~N., Low Temp. Phys., 2018, \textbf{44}, 1049, \doi{10.1063/1.5055846}.
	\bibitem{20}
	Bogoliubov~N.~N., Problems of Dynamical Theory in Statistical Physics, Providence College, Providence, RI, 1959.
	\bibitem{21}
	Peletminsky~S.~V., Slusarenko~Yu.~V., Physica A, 1994, \textbf{210}, 165--204, \doi{10.1016/0378-4371(94)00065-4}.
	\bibitem{22}
	Nikolayenko~S.~O., Slyusarenko~Yu.~V., J. Math. Phys., 2009, \textbf{50}, 083305, \doi{10.1063/1.3204080}.
	\bibitem{23}
	Sliusarenko~O.~Yu., Chechkin~A.~V., Slyusarenko~Yu.~V., J. Math. Phys., 2015, \textbf{56}, 043302, \doi{10.1063/1.4918612}.
	\bibitem{24}
	Sliusarenko~O., Slyusarenko~Yu., J. Phys. A: Math. Theor., 2019, \textbf{52}, 445001, \doi{10.1088/1751-8121/ab3f45}. 
	\bibitem{25}
	Peletminskii~A.~S., Peletminskii~S.~V., Slyusarenko~Yu.~V., J. Phys. B: At. Mol. Opt. Phys., 2017, \textbf{50}, 145301, \doi{10.1088/1361-6455/aa75d6}.
	\bibitem{27}
	Pethick~C.~J., Smith~H., Bose-Einstein Condensation in Dilute Gases, Cambridge University Press, 2010, \doi{10.1017/CBO9780511755583}.
	\bibitem{28}
	Slyusarenko~Yu., Sotnikov~A., Phys. Rev. A, 2008, \textbf{78}, 053622, \doi{10.1103/PhysRevA.78.053622}.
	\bibitem{29}
	Cohen-Tannudji~C., Dupont-Roc~J., Grinberg~G., Photons and Atoms: Introduction to Quantum Electrodynamics, John Wiley \& Sons, New York, 1989, \doi{10.1002/9783527618422}.
	\bibitem{30}
	Graig~D.~P., Thirunamachandran~T., Molecular Quantum Electrodynamics, Dover Publication, Mineola, NY, 1998.
	\bibitem{31}
	Loudon~R., The Quantum Theory of Light, 3rd ed., Oxford University Press, Oxford, 2000.
	\bibitem{32}
	Scully~M.~O., Zubairy~M.~S., Quantum Optics, Cambridge University Press, Cambridge, 1997, \doi{10.1017/CBO9780511813993}.
	\bibitem{33}
	Gerry~C.~C., Knight~P.~L., Introductory Quantum Optics, Cambridge University Press, Cambridge, 2005.
	\bibitem{34}
	Demtr\"oder~W., Atoms, Molecules and Photons: An Introduction to Atomic-, Molecular-and Quantum Physics, Springer, Springer Nature / Springer Berlin Heidelberg, 2018, \doi{10.1007/978-3-662-55523-1}.
	\bibitem{35}
	Steck~D.~A., Sodium D Line Data, Los Alamos National Laboratory Technical Report, 2003, URL~\url{https://steck.us/alkalidata}.
	\bibitem{36}
	Kramida~A., Ralchenko~Yu., Reader~J., NIST ASD Team, NIST Atomic Spectra Database (version 5.12), National Institute of Standards and Technology, Gaithersburg, MD, 2024, \doi{10.18434/T4W30F}.
	\bibitem{37}
	Steck~D.~A., Rubidium 87 D Line Data, Los Alamos National Laboratory Technical Report No. LA-UR-01-2693, 2001, URL~\url{https://steck.us/alkalidata}.
	\bibitem{38}
	Haroche~S., Raimond~J.-M., Exploring the Quantum: Atoms, Cavities, and Photons, Oxford University Press, Oxford, 2006, \doi{10.1093/acprof:oso/9780198509141.001.0001}.
	\bibitem{39}
	Meystre~P., Atom Optics, Springer, New York, 2001, \doi{10.1007/978-1-4757-3526-0}.
	\bibitem{40}
	Slyusarenko~Y., Sotnikov~A., Low Temp. Phys., 2007, \textbf{33}, 30--36, \doi{10.1063/1.2409632}.
	\bibitem{41}
	Peletminskii~S.~V., Sokolovskii~A.~I., Shchelokov~V.~S., Theor. Math. Phys., 1977, \textbf{30}, 35--45, \doi{10.1007/BF01029358}.
	\bibitem{42}
	Lavrinenko~N.~M., Peletminskii~S.~V., Slyusarenko~Yu.~V., Sov. J. Low Temp. Phys., 1983, \textbf{9}, 412--416, \doi{10.1063/10.0030960}.
	\bibitem{43}
	Kirton~P., Keeling~J., Phys. Rev. Lett., 2013, \textbf{111}, 100404, \doi{10.1103/PhysRevLett.111.100404}.
\end{thebibliography}

%
%

\ukrainianpart

\title{До теорії релаксаційних процесів у низькотемпературних газах, взаємодійних із випромінюванням (фотонами)}
\author{М.~С.~Булахов\refaddr{label1},
	О.~С.~Пелетминський\refaddr{label1},
	П.~П.~Костробій\refaddr{label2},
	І.~А.~Рижа\refaddr{label2},
	Ю.~В.~Слюсаренко\refaddr{label1,label2,label3}}
\addresses{
	\addr{label1}  Інститут теоретичної фізики ім.~О.~І.~Ахієзера ННЦ ХФТІ, вул.~Академічна, 1, 61108, Харків, Україна,
	\addr{label2} Національний університет ``Львіська політехніка'', вул.~С.~Бандери, 12, 79013, Львів, Україна
	\addr{label3} Харківський національний університет ім. В.~Н.~Каразіна, пл.~Свободи, 4,  61022, Харків, Україна
}
%
%
%
\vspace{-1cm}

\makeukrtitle

\begin{abstract}
	\tolerance=3000%
	Виведено зв’язану систему кінетичних рівнянь для водневоподібних збуджених атомів квантового газу та фотонів, що взаємодiють iз ними. Для виведення використано метод скороченого опису незворотних процесів Боголюбова--Пелетминського. З метою більшої ілюстративності й зручності фізичного аналізу отриману систему рівнянь зведено до пов'язаної системи рівнянь еволюції просторово однорідного й ізотропного середовища, утвореного водневоподібними атомами, що взаємодіють із випромінюванням --- фотонами. Отримано вираз для часу релаксації фотонної підсистеми, який пов’язано з процесами погинання й перевипромінення фотонів атомами газу. Наведено міркування про вплив процесів розсіювання фотонів атомами й розсіювання атомів на атомах на часи релаксації в системі. Обговорено напрямки вивчення законів дисперсії елементарних збуджень, що можуть існувати у розглянутій системі. 
	\keywords квантові гази, атоми лужних металів, фотони, взаємодія збуджених атомів із фотонами, кінетичні рівняння для атомів і фотонів, релаксаційні процеси, час релаксації фотонної підсистеми
	
\end{abstract}

\end{document}